\documentclass[aps,prb,floatfix,twocolumn,10pt,superscriptaddress]{revtex4}
\usepackage{amssymb,amsfonts,dsfont}
\usepackage{bbold}
\usepackage{times} 
\usepackage{graphicx} 
\usepackage{bm} 
\usepackage{amsmath} 
\usepackage{accents} 
\usepackage{epic}
\usepackage{wrapfig}
\usepackage[dvipsnames]{xcolor}

\begin{document}
\title{Theory of the excitonic insulator phase in monolayer WTe$_2$}

\author{Claudia Cardoso}
\affiliation{Istituto Nanoscienze---CNR, S3, Via Campi 213a, 41125 Modena, Italy}
\author{Daniele Varsano}
\affiliation{Istituto Nanoscienze---CNR, S3, Via Campi 213a, 41125 Modena, Italy}
\author{S. Samaneh Ataei}
\affiliation{Dept of Physics, Kharazmi University,  15719-14911 Tehran, Iran}
\author{Elisa Molinari}
\affiliation{Dipartimento di Scienze Fisiche, Informatiche e Matematiche (FIM), Universit\`a degli Studi di Modena e Reggio Emilia, Modena, Italy}
\affiliation{Istituto Nanoscienze---CNR, S3, Via Campi 213a, 41125 Modena, Italy}
\author{Gianluca Delgado}
\affiliation{Dept of Physics, University of Washington, 98195-1560 Seattle, WA}
\author{Eric Lester}
\affiliation{Dept of Physics, University of Washington, 98195-1560 Seattle, WA}
\author{David H. Cobden}
\affiliation{Dept of Physics, University of Washington, 98195-1560 Seattle, WA}
\author{Massimo Rontani}
\email{massimo.rontani@cnr.it}
\affiliation{Istituto Nanoscienze---CNR, S3, Via Campi 213a, 41125 Modena, Italy}

\begin{abstract}
Monolayer WTe$_2$ promises to host the long-sought-after excitonic insulator (EI), a stable Bose-Einstein condensate of excitons---electron-hole pairs bound by Coulomb attraction. In contrast with candidate material systems that separate electrons and holes in different layers, here electrons and holes may overlap in space. Potentially, this allows for directly accessing the EI order parameter, namely the macroscopic interband quantum coherence. In this paper we report a self-consistent mean-field theory of the EI phase, which builds on the first-principles knowledge of the excitons and provides a physically transparent picture of the ground state. We depart from previous Hartree-Fock studies regarding: (i) the model of strong spin-orbit and exchange interactions, which we develop from first principles; and (ii) the occurrence of two independent, valley-resolved condensates, which gives rise to a peculiar EI band structure. These advances are critical to rule out previous claims of magnetic order, which depend on the intervalley interaction. We show that the finite momentum of the condensing excitons breaks the crystal translation symmetry but does not cause a charge density wave. The explanation is inherent to the single exciton, which exhibits pure, robust spin polarization, i.e., there is no charge fluctuation when the electron and hole overlap in space. The occurrence of a spin density wave remains undetermined at the mean field level, and is ruled out by exciton-exciton correlations, which we quantify through the biexciton binding energy. These correlations stabilize the EI time-reversal invariant ground state, whose crystal periodicity is broken by the macroscopic fluctuations of the spin current. Furthermore,
an acoustic mode exists that carries spin and is   
devoid of intrinsic pinning mechanisms: the out-of-phase oscillation of the two condensate components. This calls for further investigations of possible exciton spin superfluidity.    
\end{abstract}

\maketitle

\section{Introduction}

Excitons are boson-like, metastable composite particles, made of an electron ($e$)
and a hole ($h$) bound together by Coulomb attraction, which may be excited for example through light absorption, and can be long-lived if they are optically dark.\cite{Knox1963} Excitons are observed in crystals that poorly screen the long-range interaction, like semiconductors\cite{Yu2004} or low-dimensional systems.\cite{wang2018}
After the 1957 triumph of Bardeen-Cooper-Schrieffer (BCS) theory,\cite{BCS1957} modelling a superconductor as a macroscopic quantum coherent state of Cooper pairs, it was soon suggested\cite{Blatt1962,Moskalenko1962} that a similar state could be realized in a semiconductor, as a metastable Bose-Einstein condensate\cite{Stringari2003,Legget2006} of excitons.\cite{Butov2002a,Kasprzak2006,High2012,Anankine2017,Choksy2023}  

Mott took a step further, proposing\cite{Mott1961} that excitons will form spontaneously in a semimetal, in the absence of optical irradiation, whenever the screening length exceeds the Bohr radius of the exciton.
A similar instability could occur in a narrow-gap semiconductor, for binding energy larger than the gap.\cite{Knox1963}  
The resulting condensate would then be thermodynamically stable, the exciton density being determined by the balance between the condensation energy gain and the screening of the binding force. This permanent state is an `excitonic' insulator (EI),\cite{Keldysh1964,Cloizeaux1965,Kohn1967,Kohn1967b,Halperin1968} stabilized by the long-range part of Coulomb interaction---a paradigm shift with respect to the models of correlated insulators ruled by contact forces.\cite{Fulde2012}
 
The EI has been hotly pursued in one-\cite{Varsano-Rontani2017,Senger2018,Island2018,Hellgren2018b,Okamoto2018,Barborini2022,Sesti2022,Sesti2025} and two-dimensional\cite{DiSalvo1976,Bucher1991,Khveshchenko2001,Cercellier2007,Drut2009,Gamayun2009,Feldman2009,Rohwer2011,Freitag2012,Velasco2012,Bao2012,Rodin2013,Fogler2014,Sun2015,Kogar-Abbamonte_2017,Kono2017,Burg2018,Varsano2020,Wang2020,Ataei2021,Ma2021,Rickhaus2021,Bretscher2021,Shi2022,Sun2022,Jia2022,Gao2023,Pulci2023,Gao2024,Hossain2025,DAlessio2026} materials, where the reduced dimensionality\cite{Haug1990} and screening\cite{Cudazzo2011,Liang2015,Gao2017,DaJornada2020,Sesti2022,Champagne2023,Sesti2026} enhance exciton binding. This enhancement stabilizes the EI phase, increasing the critical temperature for EI formation \cite{Fogler2014}---without the need for a magnetic field as used in earlier studies.\cite{Spielman2000,Eisenstein2004,Nandi2012}
In this Article we focus on the prominent  
EI monolayer candidate, WTe$_2$,\cite{Sun2022,Jia2022} which exhibits a transport gap of 40 meV that has likely excitonic origin.\cite{Sun2022}  

In the EI phase the excitons---akin to Cooper pairs---collectively enforce a quasiparticle gap below the critical temperature.
Cooper pairs carry twice the electron charge, which gives rise to a dissipationless electric current and the Meissner effect. In contrast, excitons are electrically neutral and may carry spin, or electric dipole, which might lead to novel forms of superfluidity.\cite{Halperin1968,Portengen1996b,Eisenstein2004,Rontani2005a,Littlewood2008,Rontani2013,ZSun2021,ZSun2024} 
However, the macroscopic quantum coherence of the EI remains a
conjecture, as ubiquitous perturbations tend to pin the phase of the macroscopic wave function, preventing excitons from flowing without friction.\cite{Halperin1968,Kohn1970,Guseinov1973,Cooper2020} 

In the bulk, excitons possess a charge (or spin) polarization that builds into the condensate, breaking the crystal symmetry and making
the macroscopic wave function responsive to external probes of the density. The exciton superfluidity is disrupted if a lattice distortion accompanies the putative EI phase transition.\cite{DiSalvo1976,Kogar-Abbamonte_2017,Guster2018,Hedayat2019,Zhou2020, Kono2017,Kaiser2018,Nakano2018,Yan2019,Windgaetter2021,Bretscher2021,Rosenberg2026} 

Monolayer WTe$_2$ exhibits a unique behaviour.\cite{Sun2022,Jia2022}
Since the lowest-energy excitons have finite momentum, $\mathbf{w}$, an electronic charge density wave (CDW) is  anticipated. However, no charge modulation or lattice distortion has been observed,\cite{Sun2022,Delgado2026} except 
near sample edges where it could be confused with quasiparticle interference.\cite{Watson2025} To explain the
absence of charge order, it was proposed that the EI phase is magnetic, exhibiting spin instead of charge texture.\cite{Kwan2021,Sun2022,Wang2023,ParraMartinez2025} The degree of broken symmetry and macroscopic coherence of the EI ground state, if any, are unresolved.

The EI paradigm\cite{Kohn1967b} implies that, 
at the onset of condensation,
the order parameter is proportional to the exciton wave function, and
the gap equation is the Bethe-Salpeter equation (BSE) of motion of the exciton.
As one moves deeper into the EI phase (either by lowering the temperature, or by enforcing charge neutrality through electrostatic gating), the exciton wave function smoothly turns into
the macroscopic condensate amplitude, and the gap equation departs from the BSE form, due to Pauli blockade effects.

In the centrosymmetric monolayer WTe$_2$, excitons are at least
two-fold  
degenerate, with momenta
$\mathbf{w}$ and $\mathbf{-w}$, respectively.
These excitons
must adiabatically connect to linearly independent condensate components. Previous works were unable to reproduce this picture,\cite{Kwan2021,Jia2022,Wang2023,ParraMartinez2025}
as they introduced a {\it single} gap equation. At the instability threshold, this equation artificially mixes exciton momenta $\mathbf{w}$ and $\mathbf{-w}$, whereas the BSE conserves the momentum in the non-excitonic, normal phase.
Note that the single-equation approach, introduced 
by Halperin and Rice,\cite{Halperin1968} is justified only for valleys with harmonic band edges. However, the band edges
of the monolayer are strongly anaharmonic,
as clear from the first-principles band structure of
Fig.~\ref{Fig_bands}. 

Here we report a novel theory that deals with 
{\it two} condensate components. The latter mutually interact, as described by the self-consistent solution of two coupled gap equations,
and separately reduce to exciton wave functions, of distinct momenta $\mathbf{w}$ and $\mathbf{-w}$, for vanishing order parameter---as expected.

As a second key advance, the theory  
builds on first-principles results.
Previous treatments of the spin-orbit and exchange interactions, which critically affect excitons,  give results inconsistent with our ab-initio findings.\cite{Jia2022,Kwan2021,Wang2023,ParraMartinez2025} 

Importantly, we find that the theory does not predict the broken symmetry, apart from the breaking of interband gauge symmetry and crystal periodicity.
This is due to the simultaneous condensation of the excitons of momenta $\mathbf{w}$ and $\mathbf{-w}$, whose spin orientation remains arbitrary.  
We predict the ground state to be invariant under time reversal and devoid of magnetic structure.  
In fact, we estimate that the biexciton binding energy is at least twice the
intervalley exchange: The former stabilizes time-reversal symmetry (TRS), the latter promotes spin density wave (SDW) order. We show that, in the TRS ground state, the crystal periodicity is broken by the macroscopic fluctuations of the spin current, whose characteristic momenta correspond to those of the condensing excitons.

Eventually, we focus on the lowest-energy collective excitations of the EI, which correspond to phase oscillations of the macroscopic wave function.\cite{Kohn1967b,Halperin1968,Gruner2000,Golez2020,Sun2020,Xuan2026} At long wavelength, the phase mode results in a rigid shift of the condensate reference frame,\cite{AndersonBook} signaling, in principle, the  frictionless flow of the condensate. However, the lattice usually distorts by coupling with excitons, which gaps the putative acoustic mode and prevents excitons from flowing coherently.\cite{DiSalvo1976,Kogar-Abbamonte_2017,Hedayat2019,Zhou2020, Kono2017,Kaiser2018,Nakano2018,Yan2019,Windgaetter2021,Bretscher2021,Rosenberg2026} 

In monolayer WTe$_2$, the lattice distortion is ruled out, as no charge order is observed in experiments.\cite{Sun2022,Delgado2026} We find that some of the collective modes have acoustic dispersion, as they
are not gapped by the intrinsic terms of the Hamiltonian.
Therefore, we suggest that the monolayer might exhibit superfluid behavior, irrespective of the broken symmetry. For the TRS scenario, we find that the acoustic mode, which is the out-of-phase oscillation of the two condensate components, carries a spin current. This result points to exciton spin superfluidity.   

The structure of the paper is as follows. Section \ref{s:methodintro} is an overview of the method.
Section \ref{s:abinit} illustrates our methodology from first principles. Section \ref{s:two-band} focuses on the lowest $c$ and highest $v$ band and builds an envelope function model for SOC. Sections \ref{s:manybody} and \ref{s:BSE} introduce, respectively, the many-body and exciton problem. In particular, Section \ref{s:BSE} analyses in depth the exciton wave function obtained from first principles, models it within the envelope-function approximation, and provides a physical understanding of the giant exchange interaction and ensuing spin polarization. Section \ref{s:EI_primer} is a primer on the EI paradigm, illustrating its simplest possible description within a two-band model. Section \ref{s:EI_NatPhys} discusses the condensation of spinful excitons limited to one valley of monolayer WTe$_2$, and the associated SDW. Section \ref{s:EI_multi} is devoted to the complete theory at zero temperature, which accounts for both spin and valley degrees of freedom. This part reports the EI band structure, describes the macroscopic wave function of the exciton condensate, and discusses the relation with previous literature. Section \ref{s:T} addresses the effects of temperature and doping. 
Section \ref{s:SSB} contrasts the SDW order and the TRS ground state. The latter is stabilized by biexciton binding, which is evaluated in Section \ref{s:biexciton} through a simple variational ansatz. Section \ref{s:discussion} 
discusses the possibility of superfluid behavior. In particular, we show that
the TRS ground state is compatible with an out-of-phase acoustic mode related to exciton superfluidity (Subsection \ref{s:outofphase}), which is not gapped by residual terms of Coulomb interaction (Subsection \ref{s:pinning}). We analyze the signatures of spin superfluidity, in both the ground state and the out-of-phase mode,   
in Subsection \ref{s:spinsuperfluid}. Finally, we show that the in-phase mode is  detectable through THz optical absorption (Subsection \ref{s:in-phase}). 

The more technical material, necessary for derivations, is reported in the Appendices, as follows. Appendix \ref{a:V}: Coulomb matrix elements neglected in the self-consistent treatment. Appendix \ref{a:multi}: full derivation and solution of the Green function equations of motion. Appendix \ref{a:TRS}: explicit form of the time-reversal invariant ground state. Appendix \ref{a:pinn}: first-order perturbation theory treatment of the Hamiltonian terms that pin the phase of the macroscopic wave function. Appendix \ref{a:current}: derivation of gauge-invariant expressions for both charge and spin current operators.

\section{Method: Synopsis}\label{s:methodintro}

We start our investigation by deriving a minimal envelope-function model (Sec.~\ref{s:two-band}), which builds on density functional theory (Sec.~\ref{s:abinit}). The model provides insight into the important effect of spin orbit-coupling (SOC), which opens the indirect gap between conduction ($c$) and valence ($v$) bands (Fig.~\ref{Fig_bands}). Within this model,
the Bloch states are spanned by two sublattices, corresponding, respectively to the
Te and W atom sites. We show that the electron feels no spin-orbit field on the atom site, but SOC forces opposite spin polarizations on the two sublattices. This finding impacts the exciton properties, as the---short-range---exchange interaction turns out to be isotropic on each sublattice.

We next solve the BSE, within both enevelope-function and first-principles approaches (Secs.~\ref{s:manybody} and \ref{s:BSE}). We find that the hybridization of $c$ and $v$ bands, induced by the strong SOC, leads to a giant value of the exchange interaction. As a consequence, the lowest-energy exciton responsible for the instability is purely spin polarized, i.e., the softening exciton distorts the spin but not the charge. This result, alone, explains the lack of evidence of charge order in the EI phase.  
The decoupling of the spin and charge polarizations of the exciton is remarkable, as SOC usually mixes them.

We then introduce the self-consistent theory of the EI in a pedagogical manner, starting from a textbook two-band model (Sec.~\ref{s:EI_primer}) and progressively adding spin (Sec.~\ref{s:EI_NatPhys}) and valley 
(Sec.~\ref{s:EI_multi}) degrees of freedom.
The full theory provides the explicit form of the EI ground state wave function, which breaks the pristine translational symmetry. The EI band structure significantly departs from the DFT prediction, as it strongly renormalizes bot $c$ and $v$ bands. Reassuringly, the predicted dependence of the chemical potential with doping and temperature 
(Sec.~\ref{s:T}) compares well with the experiment, as we show in Fig.~3 of the Letter\cite{short2026} accompanying this Article.

We emphasize that our theory overlooks quantum fluctuations, which,
in two dimensions,
are expected to heavily renormalize the critical temperature
and lead to a Berezinskii-Kosterliz-Thouless type of phase transition.\cite{NegeleBook} 
However, we find
that some of the Goldstone modes are gapped by the intervalley exchange interaction, as discussed in Sec.~\ref{s:discussion}. At sufficiently low temperature, the ensuing
potential barrier suppresses the fluctuations, which are otherwise enhanced by the reduced dimensionality.

\section{Calculations from first principles}\label{s:abinit}

\subsection{Ground state properties}

We calculated the ground-state electronic structure using density functional theory (DFT) with a plane wave basis set, employing the Quantum Espresso package.\cite{Giannozzi2017} 
A kinetic energy cutoff of 80 Ry was set for the wave functions, and we used fully relativistic norm-conserving pseudopotentials\cite{Hamann2013} to account for the spin-orbit interaction.
To optimize the lattice parameters and atomic positions, we utilized the Perdew-Burke-Ernzerhof (PBE) exchange-correlation functional.\cite{Perdew1996} The final cell parameters obtained were $a$ = 3.52 Å, $b$ = 6.29 Å, and the dimension of the cell along the $z$ direction was set to 15~\AA.
For the band structure calculation, we employed a modified PBE0 pseudopotential, which incorporates a small fraction (2\%) of exact exchange, and predicts a narrow, but finite band gap (see below).

\subsection{Excitation energies and exciton wave functions}
We determined the excitation energies of excitons, as well as the dispersion of the lowest-energy exciton, employing many-body perturbation theory.\cite{hybertsen1986,strinati1988g,Onida2002} This was accomplished by solving the Bethe-Salpeter equation (BSE) using the Yambo code,\cite{Marini2009,sangalli2019many} taking into account SOC in a non-perturbative manner.\cite{Elliot2020} Starting with the electronic structure based on the PBE0 functional, we computed the static screening in the direct term within the random phase approximation, considering local field effects. For diagonalizing the Bethe-Salpeter Hamiltonian, we employed the Tamm-Dancoff approximation, and spurious interactions among layers were avoided through a truncated Coulomb cutoff technique.\cite{Rozzi2006}
We converged the excitation energies including two $v$ and two $c$ bands in the Bethe-Salpeter matrix. The irreducible Brillouin zone was sampled, using up to a  48 $\times$ 24 $\times$ 1 $\mathbf{k}$-point grid. Furthermore, we extrapolated the excitation energy of the lowest exciton at momentum $\mathbf{q}$ = 0 to the limit of a dense $\mathbf{k}$-point grid, as shown in Supplementary Figure 7 of Reference~\onlinecite{Sun2022}.

\begin{figure}[t]
 \includegraphics[width = 1\linewidth]{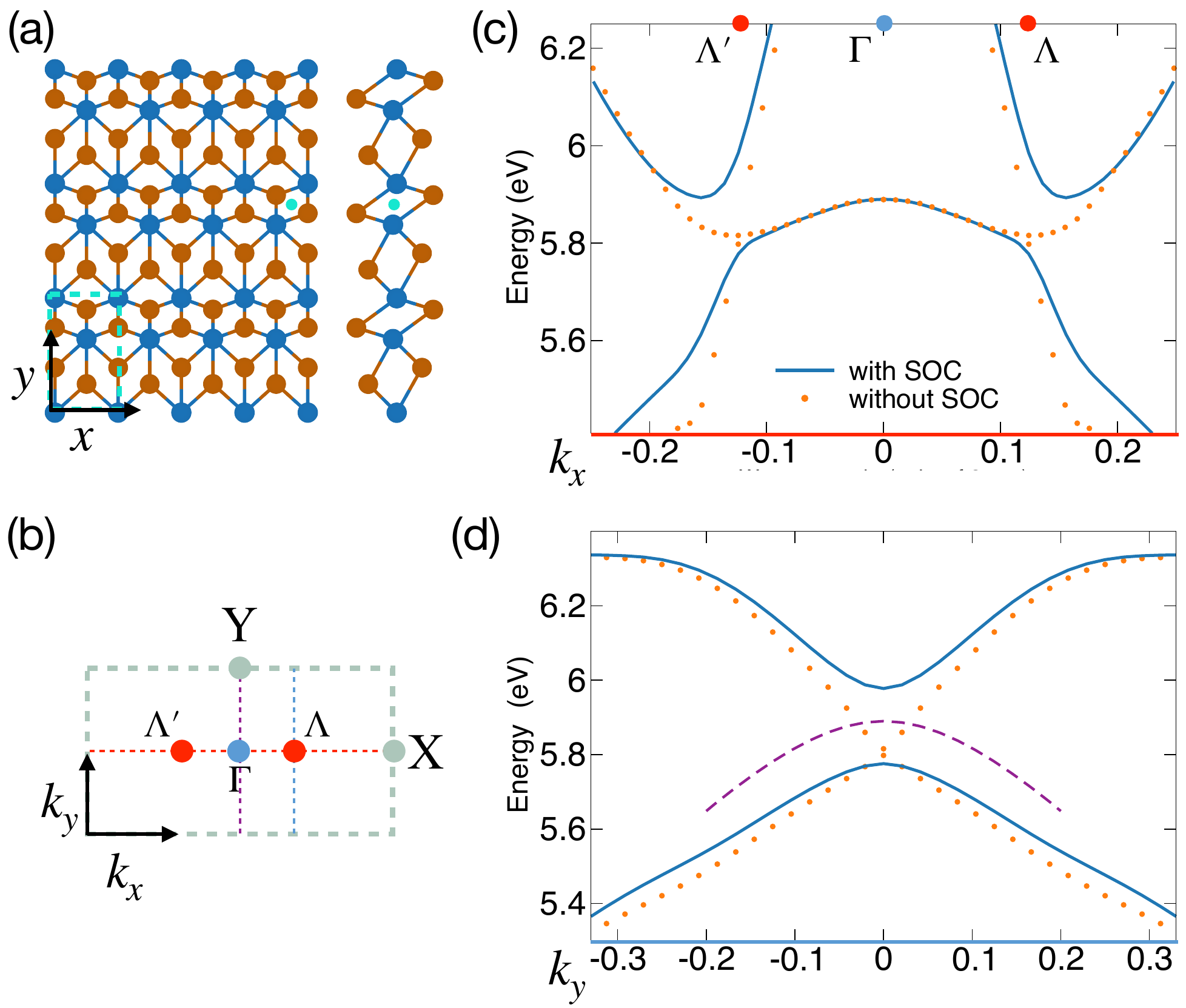}
\caption{Band structure of monolayer WTe$_2$ from DFT, in the absence of excitonic effects. (a) Model of the T$'$ crystal structure from top and side views. The blue (orange) colour labels W (Te) atoms. The $x$ axis is parallel to the W atom zigzag chain, and the cyan dot is a center of inversion. The dashed cyan rectangular frame is the unit cell, whose sides are the $a$ (along $x$) and $b$ (along $y$) lattice constants, respectively. (b) Sketch of the rectangular Brillouin zone. The red and blue dashed lines are the cuts along which bands are plotted in panels c and d, respectively. (c) DFT band structure along the $\Gamma$-$\Lambda$-X direction. Solid lines (dots) are obtained by including (neglecting) SOC. In the absence of SOC, $c$ and $v$ bands touch at Dirac points located at $\Lambda$ and $\Lambda '$, respectively.  (d) DFT band structure along a cut parallel to the $y$ axis and almost crossing $\Lambda$, with $k_x=$ 0.12416 $2\pi/a$. The violet dashed line is the $v$ band top crossing $\Gamma$. The $c$ band minimum is slightly displaced from the cut. Throughout this work, the units of $k_x$ and $k_y$ axes are $2\pi/a$ and $2\pi/b$, respectively.\label{Fig_bands}}
\end{figure}

\subsection{General features}

The stable form of monolayer WTe$_2$ is the T$'$ phase, whose nonsymmorphic symmetry is pivotal to the unusual topological and excitonic properties of the system. The point symmetry group, $C_{2h}$, includes  inversion, $I$ [the small cyan dot in Fig.~\ref{Fig_bands}(a) is the inversion center], and a screw displacement, $C_{2x}$. The screw operation $C_{2x}$ is a two-fold rotation around the axis $x$, parallel to the W atom zigzag chain, plus a half-period translation along the same axis. In the absence of SOC,
the system is a topological semimetal, with $e$ and $h$ pockets populating two tilted Dirac cones,\cite{Muechler2016} whose apexes are located respectively at $\Lambda$ and $\Lambda'$ [Fig.~\ref{Fig_bands}(b)]. The occurrence of the two Dirac points follows from the combined effect of screw axis symmetry and `band inversion',\cite{Muechler2016}
as apparent from our computed DFT band dispersion [dots in Figs.~\ref{Fig_bands}(c) and (d)]: $c$ and $v$ Dirac cones must touch regardless the exact location of the intersection point $\Lambda$ along the $\Gamma$--X line. The twin Dirac point at $\Lambda'$ is the inversion symmetry image of $\Lambda$.  

SOC opens a gap between $v$ and $c$ band
at $\Lambda$ [solid blue lines in Figs.~\ref{Fig_bands}(c) and (d)].
Since available DFT calculations predict either a semimetal\cite{qian2014quantum,Song2018} or a narrow-gap semiconductor,\cite{Tang2017,Cucchi2019,Zheng2016,Ok2019} here we tuned the fraction of exact exchange in the exchange-correlation potential to obtain an almost vanishing ($\sim 3$ meV) gap. 
This gap is indirect in reciprocal space and opens between the $v$ band top 
at $\Gamma$ and the $c$ valley bottom at $\Lambda$.

The bulk transport gap, measured at charge neutrality and low temperature, is at least 40 meV.\cite{Sun2022} As we showed in  Ref.~\onlinecite{Sun2022}, the gap is likely due to the condensation of strongly bound excitons having finite momentum, made of holes at $\Gamma$ and electrons at $\Lambda$. We expect the qualitative features of the excitonic phase not to depend on the semiconducting or semimetallic nature of the ``normal'' phase (i.e., the phase predicted by DFT in the absence of excitonic effects), as long as the magnitude of the pristine indirect gap / band overlap is smaller than the measured gap.\cite{Sun2022} 

Furthermore, Wu and coworkers, starting from a DFT semimetal ground state, recently showed \cite{wu_quasiparticle_2024} the tendency of the GW self-energy (within the self-consistent COHSEX approach) to remove the Fermi surface by opening a gap. 
We emphasize that the GW-corrected band structure by Wu {\it et al.}~compares well with the solid blue curve of Fig.~\ref{Fig_bands}(c).

\section{Two-band model}\label{s:two-band}

\begin{figure}[t]
 \includegraphics[scale=0.26,trim={0.0cm 0.0cm 0.0cm 0.0cm},clip]{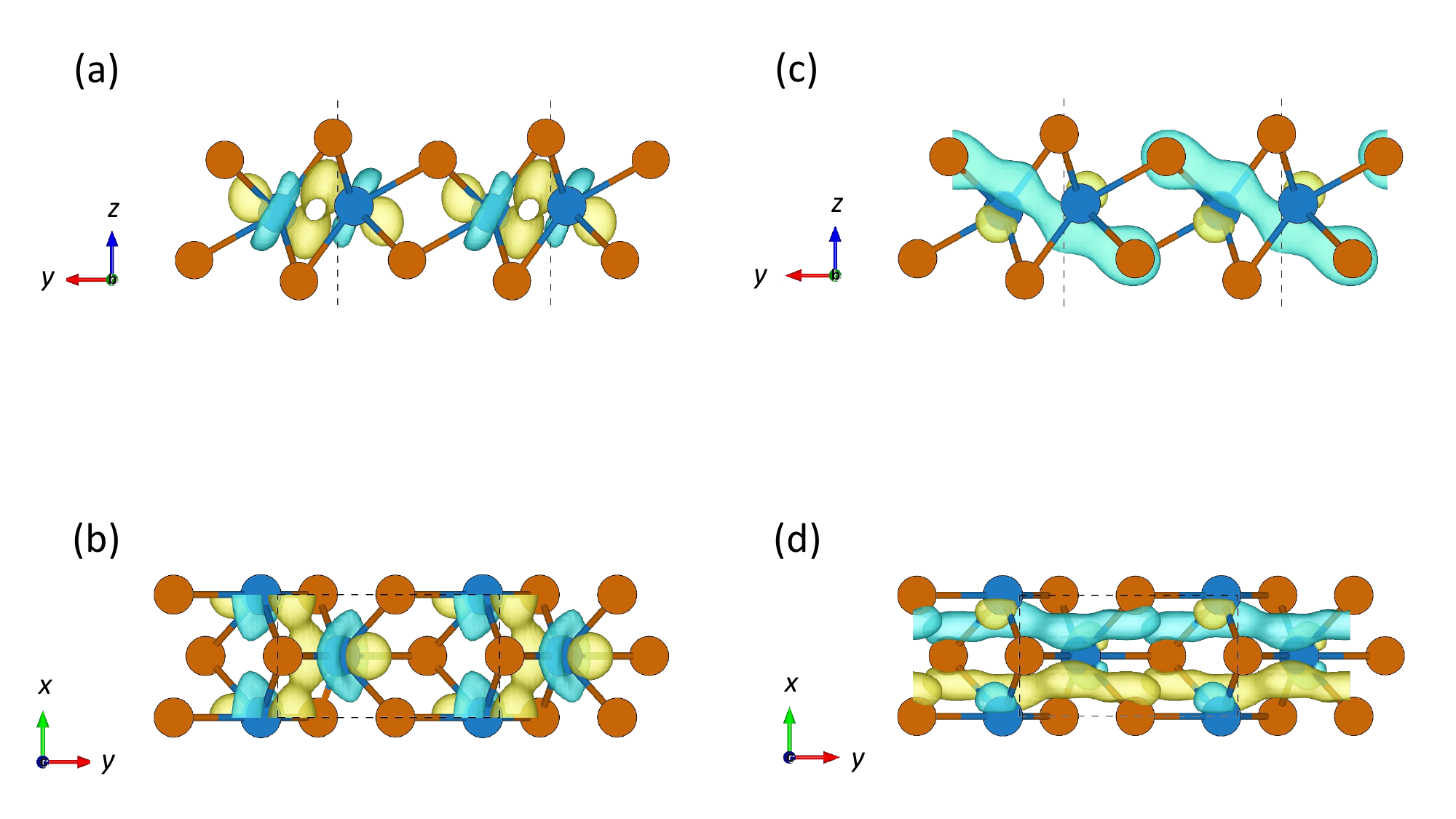} 
\caption{Wave functions of Bloch states at $\Gamma$ from DFT. The blue (orange) balls are W (Te) atoms, the dashed frame is the unit cell of DFT calculation, the center of inversion is located midway between W atoms. (a-b) Orbital wave function of the lowest $c$-band state, $\chi_{\text{W}}(\mathbf{r})$.
Panels a and b provide side and top views, respectively. The yellow (cyan) map colour signifies a positive (negative) amplitude. The state is even under both inversion, $I$, and screw displacement, $C_{2x}$. The latter is a $\pi$ rotation along the $x$ axis, followed by a translation of $a/2$ along the same axis. (c-d) Same as panels a and b for the highest $v$-band state, $\chi_{\text{Te}}(\mathbf{r})$. The wave function is even under inversion and odd under screw displacement.}\label{Fig_wfs}
\end{figure}

In the following sections \ref{s:EI_primer}, \ref{s:EI_NatPhys}, and \ref{s:EI_multi}, 
we build a self-consistent mean-field theory of the EI, using as input the DFT energy dispersion of the top $v$ and bottom $c$ band, as well as determining all the parameters of the model from first principles. Since the entanglement of spin and orbital degrees of freedom turns out to be essential, in the next subsection we develop a minimal two-band model of SOC, employing DFT Bloch states at $\Gamma$ as envelopes (Fig.~\ref{Fig_wfs}). 
We validate the overall approach in Sec.~\ref{sec:validation}, by comparing exciton energies and wave functions obtained respectively from first principles and the two-band model.                

\subsection{Spin-orbit Hamiltonian}\label{s:SO}
 
The purpose of this subsection is to determine the explicit form of spinorial Bloch states, which is non trivial in the presence of SOC.
Within the envelope function approximation, the spin-orbit Hamiltonian,
$\mathbf{H}_0(\mathbf{k})$, resolved in the crystal momentum $\mathbf{k}$ of Bloch states, is a 4 $\times$ 4 matrix in the space spanned by spin and orbital degrees of freedom. The two orbital components are respectively the $c$ and $v$ Bloch states at $\Gamma$, whose wave functions have been variously identified as having either opposite\cite{qian2014quantum,Garcia2020,Kwan2021,Jia2022,Wang2023,Papaj2024,ParraMartinez2025} or like\cite{Muechler2016,Zhao2021} parities under spatial inversion. Our DFT results are shown in Fig.~\ref{Fig_wfs} and confirm that $c$ and $v$ orbitals have the same parity and opposite orientation under screw displacement, in agreement with the analysis of Ref.~\onlinecite{Muechler2016}, based on Wannier function decomposition. In detail, the
$c$ state, $\chi_{\text{W}}(\mathbf{r})$, is an anti-bonding combination of $d_{x^2-y^2}$ orbitals that are localized mainly on the two W atoms of the unit cell, even under screw displacement $C_{2x}$ [Fig.~\ref{Fig_wfs}(a-b)], whereas the $v$ state, $\chi_{\text{Te}}(\mathbf{r})$, is a bonding superposition of $p_x$ orbitals localized on Te atoms, odd under $C_{2x}$ [Fig.~\ref{Fig_wfs}(c-d)]. We take both $\chi_{\text{W}}(\mathbf{r})$ and $\chi_{\text{Te}}(\mathbf{r})$
as real quantities, as we neglect the effect of SOC at $\Gamma$.

The space group symmetry dictates the form of $\mathbf{H}_0(\mathbf{k})$ as follows:
\begin{eqnarray}
 && \mathbf{H}_0(\mathbf{k}) \quad=\quad \frac{\varepsilon^0_{\text{W}}(\mathbf{k})
 + \varepsilon^0_{\text{Te}}(\mathbf{k})}{2}\mathbf{1}_{\tau} \otimes 
 \mathbf{1}_{\sigma} \quad + \nonumber \\
 && \frac{\varepsilon^0_{\text{W}}(\mathbf{k})
 - \varepsilon^0_{\text{Te}}(\mathbf{k})}{2}\boldsymbol{\tau}_{z} \otimes 
 \mathbf{1}_{\sigma} \quad + \quad \lambda_{\text{SO}}(\mathbf{k})\, 
 \boldsymbol{\tau}_{y} \otimes \boldsymbol{\sigma}_{y}.
 \label{eq:H0}
\end{eqnarray}
Here $\boldsymbol{\tau}_x$, $\boldsymbol{\tau}_y$, $\boldsymbol{\tau}_z$
and $\boldsymbol{\sigma}_x$, $\boldsymbol{\sigma}_y$, $\boldsymbol{\sigma}_z$ are 2 $\times$ 2 Pauli matrices in orbital and spin space, respectively, and the 2 $\times$ 2 unit matrices are
$\mathbf{1}_{\tau}$ and $\mathbf{1}_{\sigma}$. The diagonal matrix elements, $\varepsilon^0_{\text{W}}(\mathbf{k})$ and $\varepsilon^0_{\text{Te}}(\mathbf{k})$, are the DFT band energies computed in
the absence of SOC, which are inverted at $\Gamma$ and cross along the $\Gamma$X line at point $\Lambda$. The off-diagonal spin-orbit terms are proportional to $\lambda_{\text{SO}}(\mathbf{k})>0$ and depend on $\mathbf{k}$, generalizing our previous local model.\cite{Sun2022} For the sake of simplicity, we neglect the spin-orbit term proportional to $\boldsymbol{\sigma}_z$, which affects the edge conductance\cite{Zhao2021} but does not qualitatively alter our bulk results. The parameters $\varepsilon^0_{\text{W}}$,
$\varepsilon^0_{\text{Te}}$, $\lambda_{\text{SO}}$,
are functions of $\mathbf{k}$, and even with respect to both $k_x$ and $k_y$ and hence comply with $C_{2h}$ rectangular symmetry. It is apparent that
$\mathbf{H}_0(\mathbf{k})$ commutes with the inversion operator, $\mathbf{I}=\mathbf{1}_{\tau} \otimes 
 \mathbf{1}_{\sigma}$, the screw displacement, $\mathbf{C}_{2x}=i\exp{(ik_xa/2)}\boldsymbol{\tau}_z \otimes
 \boldsymbol{\sigma}_x$, and time reversal, $\boldsymbol{\Theta}=
 i \mathbf{1}_{\tau} \otimes \boldsymbol{\sigma}_{y} K$, with $K$ being the complex conjugation operator. Note that the full symmetry operators act on both the four-dimensional orbital/spin space and the $\mathbf{k}$ space, the latter being acted upon by $\mathbf{I}$ and $\boldsymbol{\Theta} $ as $\mathbf{k}\rightarrow -\mathbf{k}$ and by $ \mathbf{C}_{2x}$ as $(k_x,k_y) \rightarrow (k_x,-k_y)$.
 
The eigenvalues of $\mathbf{H}_0(\mathbf{k})$ are the $c$ and $v$ DFT energy bands computed in the presence of SOC, respectively, 
\begin{equation}
\varepsilon_c(\mathbf{k}) = (\varepsilon^0_{\text{W}}+\varepsilon^0_{\text{Te}})/2 +
\left[ (\varepsilon^0_{\text{W}}-\varepsilon^0_{\text{Te}})^2/4
+ \lambda^2_{\text{SO}} \right]^{1/2}
\end{equation}
and
\begin{equation}
\varepsilon_v(\mathbf{k}) = (\varepsilon^0_{\text{W}}+\varepsilon^0_{\text{Te}})/2 -
\left[ (\varepsilon^0_{\text{W}}-\varepsilon^0_{\text{Te}})^2/4
+ \lambda^2_{\text{SO}} \right]^{1/2}\quad,
\end{equation}
the $\mathbf{k}$-dependence  of the quantities on the right-hand side being implicit. As $\varepsilon_c$,
$\varepsilon_v$, $\varepsilon^0_{\text{W}}$, and $\varepsilon^0_{\text{Te}}$ are obtained from first principles,  
the numerical value of $\lambda_{\text{SO}}(\mathbf{k})$ is fixed throughout the whole Brillouin zone. Then, 
the model Hamiltonian \eqref{eq:H0} provides us with the explicit form of Bloch states, $\varphi_{\alpha,\mathbf{k},\zeta}(\mathbf{r},s_z)$. Here $\alpha=c,v$ is the band index, $s_z=\pm 1/2$ is the 
spin projection along $z$, and $\zeta$ labels the eigenvalue of the spin-orbit operator. Note that $\zeta$ is not a label for spin polarization, since spin and orbital degrees of freedom are entangled, as apparent from equations \eqref{eq:c} and \eqref{eq:v} below.    

As the system is centrosymmetric, Bloch states are two-fold degenerate, and labeled  by $\zeta$ for given $\mathbf{k}$ and $\alpha$. Moreover,  
the high-symmetry $\Gamma$X line is invariant under screw displacement. Therefore, on this line we choose the wave functions $\varphi_{\alpha,\mathbf{k},\zeta}$
as the irreducible spin representations of $\mathbf{C}_{2x}$, whose eigenvalues, $\zeta \exp{(ik_xa/2)}$, are proportional to complex conjugate roots, $\zeta=\pm i$ (note that in the Letter\cite{short2026} we use the label $\zeta/i$ to make notation more compact).
Since the eigenstates of $\mathbf{H}_0(\mathbf{k})$
are also eigenvectors of $\mathbf{C}_{2x}$ in the four dimensional orbital/spin space, we use the $\zeta$ representation throughout. 

Explicitly, the $c$ and $v$ Bloch states for $\zeta= i$ are respectively
\begin{eqnarray}
\varphi_{c,\mathbf{k},i}(\mathbf{r},s_z)&=&\Big[-\bar{u}(\mathbf{k})\;
\chi_{\text{W}}(\mathbf{r})\;\chi_{\sigma_x=1}(s_z)
 \nonumber \\&+& \bar{v}(\mathbf{k})\;
\chi_{\text{Te}}(\mathbf{r})\;\chi_{\sigma_x=-1}(s_z)
\Big]e^{i\mathbf{k}\cdot\mathbf{r}} \label{eq:c}
\end{eqnarray}
and
\begin{eqnarray}
\varphi_{v,\mathbf{k},i}(\mathbf{r},s_z)&=&\Big[\bar{v}(\mathbf{k})\;
\chi_{\text{W}}(\mathbf{r})\;\chi_{\sigma_x=1}(s_z)
 \nonumber \\&+& \bar{u}(\mathbf{k})\;
\chi_{\text{Te}}(\mathbf{r})\;\chi_{\sigma_x=-1}(s_z)
\Big]e^{i\mathbf{k}\cdot\mathbf{r}}. \label{eq:v}
\end{eqnarray}
The corresponding $\zeta= -i$ states are derived by applying both time-reversal and inversion transformations to the above wave functions,
namely
\begin{eqnarray}
\varphi_{c,\mathbf{k},-i}(\mathbf{r},s_z)&=&\Big[\bar{u}(\mathbf{k})\;
\chi_{\text{W}}(\mathbf{r})\;\chi_{\sigma_x=-1}(s_z)
 \nonumber \\&+& \bar{v}(\mathbf{k})\;
\chi_{\text{Te}}(\mathbf{r})\;\chi_{\sigma_x=1}(s_z)
\Big]e^{i\mathbf{k}\cdot\mathbf{r}} \label{eq:cdw}
\end{eqnarray}
and
\begin{eqnarray}
\varphi_{v,\mathbf{k},-i}(\mathbf{r},s_z)&=&\Big[-\bar{v}(\mathbf{k})\;
\chi_{\text{W}}(\mathbf{r})\;\chi_{\sigma_x=-1}(s_z)
 \nonumber \\&+& \bar{u}(\mathbf{k})\;
\chi_{\text{Te}}(\mathbf{r})\;\chi_{\sigma_x=1}(s_z)
\Big]e^{i\mathbf{k}\cdot\mathbf{r}}. \label{eq:vdw}
\end{eqnarray}
Here  $\chi_{\sigma_x=\pm 1}(s_z)$ is the two-component spinor polarized along $x$, 
\begin{equation}
    \chi_{\sigma_x=\pm 1}(s_z) \equiv \frac{1}{\sqrt{2}}
    \binom{\pm 1}{1}
\end{equation}
with 
\begin{equation}
\boldsymbol{\sigma}_x \, \chi_{\sigma_x=\pm 1}(s_z)\; =\;  \pm \chi_{\sigma_x=\pm 1}(s_z) .
\end{equation}
The coefficients $\bar{u}>0$ and $\bar{v}>0$ are derived from DFT energies:
\begin{equation}
\bar{u}^2(\mathbf{k}) = \frac{1}{2}\left[ 1 + \frac{\varepsilon^0_{\text{W}}(\mathbf{k}) - \varepsilon^0_{\text{Te}}(\mathbf{k})}{\varepsilon_c(\mathbf{k})
- \varepsilon_v(\mathbf{k})}\right],
\label{eq:ubardef}
\end{equation}
with $\bar{u}^2(\mathbf{k}) + \bar{v}^2(\mathbf{k}) = 1$.
Here, to deal with the energy bands touching at Dirac points $\Lambda\equiv(\pm k_{\Lambda},0)$, we adopt the convention $\varepsilon^0_{\text{W}}(\mathbf{k})> \varepsilon^0_{\text{Te}}(\textbf{k}) $ for 
$\left|k_x\right|<k_{\Lambda}$ and  $\varepsilon^0_{\text{W}}(\mathbf{k})< \varepsilon^0_{\text{Te}}(\textbf{k}) $ for $\left|k_x\right|>k_{\Lambda}$. This leads to a step-like discontinuity of
$\bar{u}(\mathbf{k})$ and $\bar{v}(\mathbf{k})$ along the cut $k_x=k_{\Lambda}$,
which is harmless. In fact,  
components $\bar{u}$ and $\bar{v}$ only occur in the overlap integrals of Bloch states, $(\varphi_{\alpha,\mathbf{k}},\varphi_{\beta,\mathbf{k'}})$, as defined in equations \eqref{eq:overlap1}--\eqref{eq:overlap2} below, which in turn always come in pairs of the kind $(\varphi_c,\varphi_v)(\varphi_v,\varphi_c)$ or $(\varphi_c,\varphi_c)(\varphi_v,\varphi_v)$, which leads to error compensation.   

Since $\bar{u}(\mathbf{k}=0)\approx 1$,
it follows from Eqs.~\eqref{eq:c} and \eqref{eq:v} that at $\Gamma$
the Bloch states 
$\varphi_{c,\Gamma,\zeta}$ and
$\varphi_{v,\Gamma,\zeta}$ are spin-polarized: the spin of the $c$ ($v$) electron is parallel (antiparallel)
to the $x$ axis for $\zeta=i$, and vice versa for $\zeta=-i$. As $\mathbf{k}$ departs from $\Gamma$,  electrons flip their spins as they hop from W to Te atom sites, which reduces 
the average spin polarization of $\varphi_{c,\mathbf{k},\zeta}$ and
$\varphi_{v,\mathbf{k},\zeta}$.\cite{Zhang2014b} Eventually, at $\Lambda$ the polarization of the spin vanishes, as
the lattice site probability amplitude does not depend on the atom species, $\bar{u}(\mathbf{k}\equiv \Lambda)= \bar{v}(\mathbf{k}\equiv \Lambda) = 1/\sqrt{2}$, with fully entangled orbital and spin degrees of freedom.

Importantly, the spin polarization is fixed
on each sublattice, for all $\mathbf{k}$'s and given $\zeta$. Since
each $\mathbf{k}$ state is two-fold degenerate, the spin direction of an electron wave packet on a given sublattice is a costant of motion, with an arbitrary orientation. The effect of SOC is to force opposite spin polarizations on the two sublattices, the electron feeling no spin-orbit field on the atomic site. A similar behaviour is found in the context of
altermagnetism.\cite{Zhang2014b,Smejkal2022,Krempasky2024,Zhu2024alter}

Whereas other spin representations are possible, like the eigenstates of  $\boldsymbol{\sigma}_y$,\cite{Varsano2020,Sun2022} the 
$\zeta$ representation is especially useful, as the
orbitals $\varphi_{\alpha,\mathbf{k},\zeta}$ are a natural basis to build the wave function of those excitons whose momentum lies on the $\Gamma X$ line.

\vspace{5mm}

\section{Many-body Hamiltonian}\label{s:manybody}

We will treat explicitly the Coulomb attraction between electrons and holes, while assuming that Hartree-Fock-like corrections to $\varepsilon_c(\mathbf{k})$ and $\varepsilon_v(\mathbf{k})$  are already included in DFT band energies. The total interacting Hamiltonian, $\hat{H}$, is:
\begin{equation}
 \hat{H} = \sum_{\mathbf{k},\zeta}\left[\varepsilon_c(\mathbf{k})
 \hat{c}^{\dagger}_{\mathbf{k},\zeta} \hat{c}_{\mathbf{k},\zeta}
 + \varepsilon_v(\mathbf{k})
 \hat{v}^{\dagger}_{\mathbf{k},\zeta} \hat{v}_{\mathbf{k},\zeta}
 \right] + \hat{W} + \hat{V}.  
 \label{eq:Htot}
\end{equation}
Here the Fermi operators $\hat{c}^{\dagger}_{\mathbf{k},\zeta}$ and 
$\hat{v}^{\dagger}_{\mathbf{k},\zeta}$ create an electron of momentum $\mathbf{k}$ 
and screw displacement eigenvalue $\zeta$ in the $c$ and $v$ Bloch states, respectively, when applied to the vacuum of Fock space, $\left|
\text{vac}\right>$. 

The two-body terms, $\hat{W}$ and $\hat{V}$,
are respectively the screened and unscreened interband Coulomb interaction within the `screened Hartree-Fock approximation'.\cite{Sham1966b,Halperin1968} 
This separation into screened and unscreened parts is only meaningful within an effective treatment of the two-body operator (like in the BSE\cite{Sham1966b} or the Hartree-Fock Hamiltonian) and should be regarded as symbolic.
A rigorous diagrammatic derivation of the BSE Hamiltonian, within the effective mass approximation, is given in Ref.~\onlinecite{Sham1966b}.
Here we neglect the  
possible double counting of correlation effects.\cite{Chang2024}
The screened interaction,
\begin{eqnarray}
\hat{W} &=&  \sum_{\mathbf{q}}W(\mathbf{q})\sum_{\mathbf{k},\zeta}
(\varphi_{c,\mathbf{k+q}},\varphi_{c,\mathbf{k}})\;
\hat{c}^{\dagger}_{\mathbf{k+q},\zeta}\hat{c}_{\mathbf{k},\zeta}
\nonumber\\ &\times&
\sum_{\mathbf{k'},\zeta'}
(\varphi_{v,\mathbf{k'-q}},\varphi_{v,\mathbf{k'}})\;
\hat{v}^{\dagger}_{\mathbf{k'-q},\zeta'}\hat{v}_{\mathbf{k'},\zeta'},
\label{eq:W}
\end{eqnarray}
depends on the dressed Coulomb force, $W(\mathbf{q})=V(\mathbf{q})/\epsilon(\mathbf{q})$, 
whose strength is reduced with respect to the bare potential,
$V(\mathbf{q})\sim 1/\left|\mathbf{q}\right|$, through the static dielectric function, $\epsilon(\mathbf{q})$. Importantly, in two dimensions the interaction $W$ remains unscreened at long wavelength,\cite{Cudazzo2011} i.e., $\epsilon(\mathbf{q})\rightarrow 1$ for $\mathbf{q} \rightarrow 0$,
strongly enhancing exciton binding with respect to the three-dimensional bulk.
In general, the binding is suppressed by the virtual
excitation of interband $e$-$h$ pairs, which is modeled through
the two-dimensional polarizability, $\alpha_{\text{2D}}$, according to
$\epsilon(\mathbf{q})=1 + 2\pi\, \alpha_{\text{2D}}
\left| \mathbf{q}\right|$. Here $1/\alpha_{\text{2D}}$ cutoffs the 
bare Coulomb interaction in momentum space, strongly affecting the actual binding.\cite{Cudazzo2011}
The bare term,
\begin{eqnarray}
\hat{V} &=&  \frac{1}{2}\sum_{\mathbf{q}}V(\mathbf{q})\sum_{\mathbf{k},\zeta}
(\varphi_{c,\mathbf{k+q}},\varphi_{v,\mathbf{k}})\;
\hat{c}^{\dagger}_{\mathbf{k+q},\zeta}\hat{v}_{\mathbf{k},\zeta}
\nonumber\\ &\times&
\sum_{\mathbf{k'},\zeta'}
(\varphi_{v,\mathbf{k'-q}},\varphi_{c,\mathbf{k'}})\;
\hat{v}^{\dagger}_{\mathbf{k'-q},\zeta'}\hat{c}_{\mathbf{k'},\zeta'} 
\quad +
\quad \text{h.c.},
\label{eq:V}
\end{eqnarray}
is ruled by the bare interaction, $V(\mathbf{q})$.

The strength of the two-body operators summed in $\hat{W}$ and $\hat{V}$ depends on the form factors $(\varphi_{\alpha,\mathbf{k}},\varphi_{\beta,\mathbf{k'}})$, with $\alpha=c,v$, which are the overlap integrals of Bloch states. The intra- and inter-band form factors, 
\begin{eqnarray}
(\varphi_{\alpha,\mathbf{k}},\varphi_{\alpha,\mathbf{k'}}) &=& 
\sum_{s_z}\!\int\!\! d\mathbf{r} \,e^{i(\mathbf{k-k'})\cdot\mathbf{r}}
\varphi^*_{\alpha,\mathbf{k},\zeta}(\mathbf{r},s_z)\,
\varphi_{\alpha,\mathbf{k'},\zeta}(\mathbf{r},s_z)\nonumber\\
&=& \bar{u}(\mathbf{k})\bar{u}(\mathbf{k'})+
\bar{v}(\mathbf{k})\bar{v}(\mathbf{k'}),\label{eq:overlap1}
\end{eqnarray}
and
\begin{equation}
(\varphi_{c,\mathbf{k}},\varphi_{v,\mathbf{k'}}) = 
-\bar{u}(\mathbf{k})\bar{v}(\mathbf{k'})+\bar{v}(\mathbf{k})
\bar{u}(\mathbf{k'}),
\label{eq:overlap2}
\end{equation}
do not depend on $\zeta$ and approach 1 and 0, respectively, for $\mathbf{k}\rightarrow \mathbf{k'}$. The overlap integrals of Bloch states having opposite $\zeta$ labels vanish, due to the orthogonality of spinors on each atom site.

Both $\hat{W}$ and $\hat{V}$ may be regarded as forces that first transfer one electron from a $v$ to a $c$ state and then move it back to the $v$ band. Indeed, the four Fermi operators occurring as addenda in \eqref{eq:W}  
and \eqref{eq:V} may always be rearranged into the sequence $(\hat{v}^{\dagger}\hat{c})(\hat{c}^{\dagger}\hat{v})$ via permutations. Then, the first pair of operators on the right hand side transfers an electron from $v$ to $c$, and the second one from $c$ to $v$. Such transfer
may possibly change
both momentum, $\mathbf{k}$, and symmetry under screw displacement, $\zeta$. It is clear that $\hat{W}$ may either flip or conserve the $\zeta$ index, whereas $\hat{V}$ is unable to flip $\zeta$. Therefore, $\hat{V}$
is an exchange force. We will demonstrate in Sec.~\ref{s:BSE} that such exchange force is substantial for excitons of finite momentum.

In addition to $\hat{W}$ and $\hat{V}$, there are other interband terms of Coulomb interaction, listed in Appendix \ref{a:V}. Both residual screened and bare terms are small and partly cancel out, reaching magnitudes of the order of $\hat{V}$ for large momentum transfer. In view of the self-consistent mean-field treatment of the excitonic insulator, all these terms may be neglected in the first instance. However, in principle they may lift the degeneracy of the excitonic insulator ground state and dictate the nature of the broken symmetry. We will argue that this is not the case in Section \ref{s:SSB}. Furthermore, these neglected terms may lock the phase of the condensate, and hence prevent excitons from exhibiting superfluid behaviour,\cite{Halperin1968,Guseinov1973} as we will discuss in Section \ref{s:discussion}.

\section{Two-band Bethe-Salpeter equation}\label{s:BSE}

\subsection{Exciton Hamiltonian}

Excitons are long-lived collective excitations of semiconductors and semimetals, made of an $e$ and a $h$ bound together by Coulomb attraction. Starting from a semiconducting ground state, $\left|0\right>=\prod_{\mathbf{k},\zeta}\hat{v}^{\dagger}_{\mathbf{k},\zeta}\left|\text{vac}\right>$,   
which has all $v$ states filled and $c$ states empty, an exciton of
total momentum $\mathbf{w}$ is a coherent superposition of $e$-$h$ pairs, $\hat{c}^{\dagger}_{\mathbf{k+w},\zeta}\hat{v}_{\mathbf{k},\zeta'}
\left|0\right>$, which are excited by transferring an electron from a $v$ to a $c$ state through a displacement by $\mathbf{w}$ in reciprocal space.  

Within the subspace spanned by single $e$-$h$ pair excitations, $\hat{c}^{\dagger}_{\mathbf{k+w},\zeta}\hat{v}_{\mathbf{k},\zeta'}
\left|0\right>$, the excitons are the exact eigenstates of the many-body Hamiltonian, $\hat{H}$. This becomes apparent after manipulating the interaction operators $\hat{W}$ and $\hat{V}$ by relabelling  dummy indexes in order to explicate the exciton momentum $\mathbf{w}$, i.e., $\hat{W}=\sum_{\mathbf{w}} \hat{W}(\mathbf{w}) $ and $\hat{V}=\sum_{\mathbf{w}} \hat{V}(\mathbf{w}) $. Explicitly, one has:   
\begin{eqnarray}
 \hat{W}(\mathbf{w}) &=& 
 -\:\sum_{\mathbf{k},\mathbf{k'}}
 W(\mathbf{k'}-\mathbf{k}) 
 (\varphi_{c,\mathbf{k'+w}},\varphi_{c,\mathbf{k+w}})\;
 (\varphi_{v,\mathbf{k}},\varphi_{v,\mathbf{k'}})\nonumber\\
 &\times&
 \sum_{\zeta,\zeta'}
 \hat{c}^{\dagger}_{\mathbf{k'+w},\zeta}
\hat{v}_{\mathbf{k'},\zeta'}\,
\hat{v}^{\dagger}_{\mathbf{k},\zeta'}
\hat{c}_{\mathbf{k+w},\zeta},
\label{eq:opW}
\end{eqnarray}
and
\begin{eqnarray}
 \hat{V}(\mathbf{w}) &=& V(\mathbf{w})
 \sum_{\mathbf{k},\mathbf{k'}}
 (\varphi_{c,\mathbf{k'+w}},\varphi_{v,\mathbf{k'}})\;
 (\varphi_{v,\mathbf{k}},\varphi_{c,\mathbf{k+w}})\nonumber\\
 &\times&
 \sum_{\zeta,\zeta'}
 \hat{c}^{\dagger}_{\mathbf{k'+w},\zeta}
\hat{v}_{\mathbf{k'},\zeta}\,
\hat{v}^{\dagger}_{\mathbf{k},\zeta'}
\hat{c}_{\mathbf{k+w},\zeta'}.
\label{eq:opV}
\end{eqnarray}
It is clear that off-diagonal elements of the Hamiltonian matrix, $H_{\mathbf{k'},\mathbf{k}}(\mathbf{w})
= \left<0 \right|\hat{v}^{\dagger}_{\mathbf{k'},\zeta'}
\hat{c}_{\mathbf{k'+w},\zeta}\hat{H}\,
\hat{c}^{\dagger}_{\mathbf{k+w},\zeta}\hat{v}_{\mathbf{k},\zeta'}
\left|0\right>
$, scatter the initial 
electron-hole pair, 
$\hat{c}^{\dagger}_{\mathbf{k+w},\zeta}\hat{v}_{\mathbf{k},\zeta'}
\left|0\right>$, into states
$\hat{c}^{\dagger}_{\mathbf{k'+w},\zeta}\hat{v}_{\mathbf{k'},\zeta'}
\left|0\right>$, i.e., the secular equation of the matrix may be regarded as the equation of motion of excitons, i.e., the BSE.

\subsection{Screw axis symmetry and exchange interaction}

The four-fold degeneracy of 
exciton states induced by the spin degree of freedom is lifted by both Coulomb and SOC. In the absence of SOC, it is the combination of Pauli exclusion principle and isotropy of spin space that dictates the exciton fine structure.\cite{Noziers1964,Pikus1971} 
This results into the exchange energy splitting between a singlet state with vanishing total spin, $S=0$, and three degenerate triplet states, with $S=1$ and different spin projections along an arbitrary axis, 
$S_z=-1,0,1$. The relativistic coupling of spin and orbital degrees of freedom typically removes the triplet degeneracy.\cite{Pikus1971} Since monolayer WTe$_2$ has low crystal symmetry and strong SOC,
one might naively expect one- or two-fold degenerate excitons. Surprisingly, screw-axis symmetric excitons keep splitting into triplet and singlet multiplets---an effect of the anticrossing of $c$ and $v$ bands close to $\Lambda$ points, as we show in the following. 

Consider the exciton $\left|\psi\right>$ has momentum $\mathbf{w}$ lying on the
$\Gamma\Lambda$X line. We aim to show that the lowest exciton state is three-fold degenerate (`triplet' multiplet) and separated from a fourth state (`singlet') by the exchange energy. 
We proceed by explicitly constructing the exciton wave functions. 
Of the three triplet states, two, $\left|\psi_{\Uparrow}\right>$ and
$\left|\psi_{\Downarrow}\right>$, are odd under $C_{2x}$, 
\begin{equation}
\left|\psi_{\Uparrow}\right> = \sum_{\mathbf{k}}\psi^-(\mathbf{k})\,
\hat{c}^{\dagger}_{\mathbf{k+w},i}\hat{v}_{\mathbf{k},-i}
\left|0\right>,
\label{eq:psiu}
\end{equation}
\begin{equation}
\left|\psi_{\Downarrow}\right> = \sum_{\mathbf{k}}\psi^-(\mathbf{k})\,
\hat{c}^{\dagger}_{\mathbf{k+w},-i}\hat{v}_{\mathbf{k},i}
\left|0\right>,
\label{eq:psid}
\end{equation}
and one, $\left|\psi_-\right>$, is even,
\begin{equation}
\left|\psi_-\right> = \frac{1}
{\sqrt{2}}\sum_{\mathbf{k}}\psi^-(\mathbf{k})\!\left[
\hat{c}^{\dagger}_{\mathbf{k+w},i}\hat{v}_{\mathbf{k},i}
-\hat{c}^{\dagger}_{\mathbf{k+w},-i}\hat{v}_{\mathbf{k},-i}
\right]\!\left|0\right>.
\label{eq:psim}
\end{equation}
Whereas the constructions \eqref{eq:psiu}, \eqref{eq:psid}, \eqref{eq:psim} are not unique, they span the whole triplet subspace.  
Here $\psi^-(\mathbf{k})$ is the exciton wave function in reciprocal space,
even under $C_{2x}$ rotation, $\psi^-(k_x,k_y)=\psi^-(k_x,-k_y)$, and normalized to unity, $\sum_{\mathbf{k}}\left|\psi^-(\mathbf{k})\right|^2=1$.
Importantly, the wave function $\psi^-$ is the same for all three triplet states. 
It obeys the 
BSE
\begin{eqnarray}
    &&\left[ \varepsilon_c(\mathbf{k+w}) - \varepsilon_v(\mathbf{k})\right]
 \psi^-(\mathbf{k})\nonumber\\
 &&-\sum_{\mathbf{k'}}W(\mathbf{k},\mathbf{k'};\mathbf{w})\,
 \psi^-(\mathbf{k'})\;=\;\varepsilon_{\psi}\,\psi^-(\mathbf{k}),
 \label{eq:BSE}
\end{eqnarray}
where $\varepsilon_{\psi}$ is the excitation energy and the interaction kernel is
\begin{equation}
W(\mathbf{k},\mathbf{k'};\mathbf{w}) \;=\;
W(\mathbf{k'}-\mathbf{k})\; 
 (\varphi_{c,\mathbf{k'+w}},\varphi_{c,\mathbf{k+w}})\;
 (\varphi_{v,\mathbf{k}},\varphi_{v,\mathbf{k'}}).
\end{equation}
As shown in Fig.~\ref{Fig_excwf} below, $\psi^-$ is nodeless in $\mathbf{k}$ space, hence we can take $\psi^-(\mathbf{k})=\left|\psi^-(\mathbf{k})\right|e^{-i\theta}$, with $\theta$ being an arbitrary phase.
The singlet state, $\left|\psi_+\right>$, even under $C_{2x}$, is
\begin{equation}
\left|\psi_+\right> = \frac{1}
{\sqrt{2}}\sum_{\mathbf{k}}\psi^+(\mathbf{k})\!\left[
\hat{c}^{\dagger}_{\mathbf{k+w},i}\hat{v}_{\mathbf{k},i}
+\hat{c}^{\dagger}_{\mathbf{k+w},-i}\hat{v}_{\mathbf{k},-i}
\right]\!\left|0\right>.
\label{eq:psip}
\end{equation}
Its exciton wave function, $\psi^+(\mathbf{k})$, obeys
the BSE derived from \eqref{eq:BSE} by adding  the exchange term
\begin{equation}
V(\mathbf{k},\mathbf{k'};\mathbf{w}) \;=\;
- V(\mathbf{w})\;
(\varphi_{c,\mathbf{k'+w}},\varphi_{v,\mathbf{k'}})\;
 (\varphi_{v,\mathbf{k}},\varphi_{c,\mathbf{k+w}}).
 \label{eq:exchangeK}
\end{equation}
to 
the kernel $W(\mathbf{k},\mathbf{k'};\mathbf{w})$.

Importantly, by taking $\hat{W}$ as the only two-body term in the BSE, the states
$\left|\psi_{\Uparrow}\right>$, 
$\left|\psi_{\Downarrow}\right>$, $\left|\psi_-\right>$, 
$\left|\psi_+\right>$ are degenerate, since $\hat{W}$ is insensitive to $\zeta$ and $\zeta'$ indexes of $e$-$h$ pairs, $\hat{c}^{\dagger}_{\mathbf{k+w},\zeta}\hat{v}_{\mathbf{k},\zeta'}
\left|0\right>$, as clear from \eqref{eq:opW}. On the the other hand, by adding the exchange operator \eqref{eq:opV} to $\hat{H}$, one verifies by direct substitution that $\hat{V}\left|\psi_-\right>=0$, 
$\hat{V}\left|\psi_{\Uparrow}\right>=0$, and
$\hat{V}\left|\psi_{\Downarrow}\right>=0$, whereas $\hat{V}\left|\psi_+\right>\neq 0$.
Therefore, the `triplet' multiplet is three-fold degenerate and has lower energy than the `singlet'.

\begin{figure}[thb]
  \includegraphics[width=0.35\textwidth]{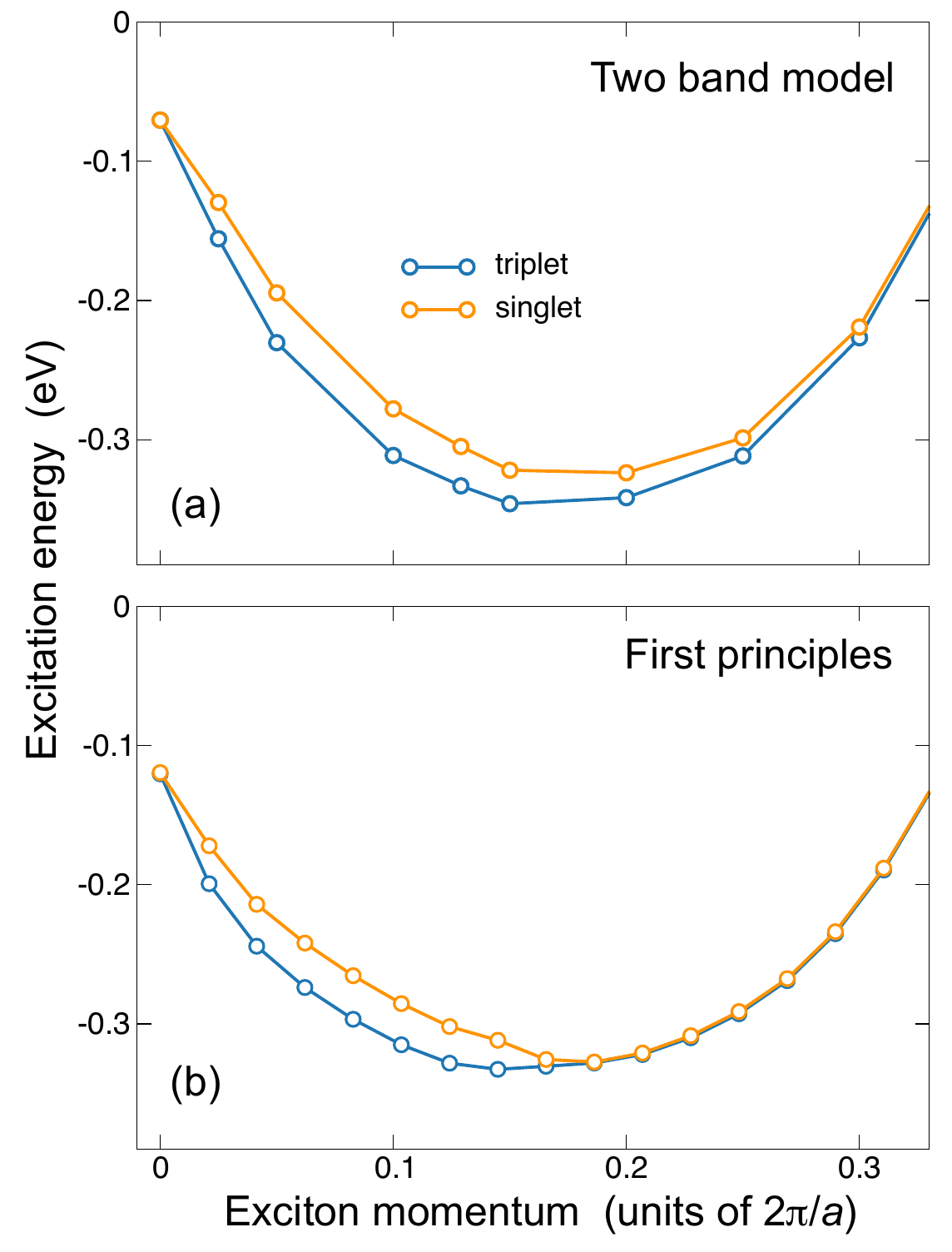}
\caption{Excitation energy of the lowest triplet (blue dots) and singlet (orange) exciton vs total momentum $\mathbf{w}$ parallel to $x$ axis. The negative energy value signals the instability of the trivial semiconductor against exciton condensation. (a) Two-band model. (b) Calculation from first principles. The estimated\cite{Sun2022} absolute error is 100 meV.\label{Fig_ST}}
\end{figure}

\subsection{Physical origin of the exchange force}

The above formal demonstration, which relies on the homomorphism between the little group of the $\Gamma$X line and the spin group, is agnostic about the origin and size of the exchange interaction. A more physical argument builds on the short-range nature of the exchange force, as the long-range (non-analytic) part is suppressed since:  
(i) $c$ and $v$ band edges are displaced in reciprocal space\cite{Pikus1971} (ii) the form factors vanish quadratically for $\mathbf{w}\rightarrow 0$, overcoming the $1/\left|\mathbf{w}\right|$ divergence of   $V(\mathbf{k},\mathbf{k'};\mathbf{w})$ (iii) the low symmetry of the space group prevents discriminating between transverse and longitudinal directions. In contrast, the long-range exchange force of bulk semiconductors is responsible for the longitudinal-transverse splitting for $\mathbf{w}\rightarrow 0$.   

Thus, the energy splitting of multiplets has to be ascribed to  
differences between exciton wave functions $\psi(\mathbf{r}_{\text{e}},s_{z\text{e}};\mathbf{r}_{\text{h}},s_{z\text{h}})$
arising on a short length scale, as the electron approaches the hole within the unit cell,
$\mathbf{r}_{\text{e}} \approx \mathbf{r}_{\text{h}}$. To proceed, we explicit the form of $\psi$ for $\mathbf{r}_{\text{e}} \approx \mathbf{r}_{\text{h}}$, by projecting exciton states \eqref{eq:psiu}, \eqref{eq:psid}, \eqref{eq:psim}, \eqref{eq:psip}, into real space through Bloch orbitals \eqref{eq:c} and \eqref{eq:v}. For example, for
$\psi_{\Uparrow}(\mathbf{r}_{\text{e}},s_{z\text{e}};\mathbf{r}_{\text{h}},s_{z\text{h}})$ one has
\begin{eqnarray}
&& \psi_{\Uparrow}(\mathbf{r}_{\text{e}},s_{z\text{e}};\mathbf{r}_{\text{h}},s_{z\text{h}}) = 
\sum_{\mathbf{k}}\psi^-(\mathbf{k})\,e^{i\mathbf{k}\cdot(\mathbf{r}_{\text{e}}
-\mathbf{r}_{\text{h}})}e^{i\mathbf{w}\cdot \mathbf{r}_{\text{e}}} 
\quad \times \nonumber \\
&& \Big[-\bar{u}(\mathbf{k+w})\;
\chi_{\text{W}}(\mathbf{r}_{\text{e}})\;\chi_{\sigma_x=1}(s_{z\text{e}})
 \nonumber \\
&& \; + \quad \bar{v}(\mathbf{k+w})\;
\chi_{\text{Te}}(\mathbf{r}_{\text{e}})\;\chi_{\sigma_x=-1}(s_{z\text{e}})
\Big]\quad\times
\nonumber \\
&& 
\;\; \Big[\bar{v}(\mathbf{k})\;
\chi^*_{\text{W}}(\mathbf{r}_{\text{h}})\;\chi_{\sigma_x=1}(s_{z\text{h}})
\quad  +   \nonumber \\
&&\quad
\bar{u}(\mathbf{k})\;
\chi^*_{\text{Te}}(\mathbf{r}_{\text{h}})\;\chi_{\sigma_x=-1}(s_{z\text{h}})
\Big].
\label{eq:psitot}
\end{eqnarray}
Here we defined the hole spin as the time reversed electron spin, 
$\chi_{\sigma_x=\pm 1}(s_{z\text{h}})=\mp \chi^*_{\sigma_x=\mp 1}(s_{z\text{e}})$.

\begin{figure}[thb]
  \includegraphics[width=0.45\textwidth]{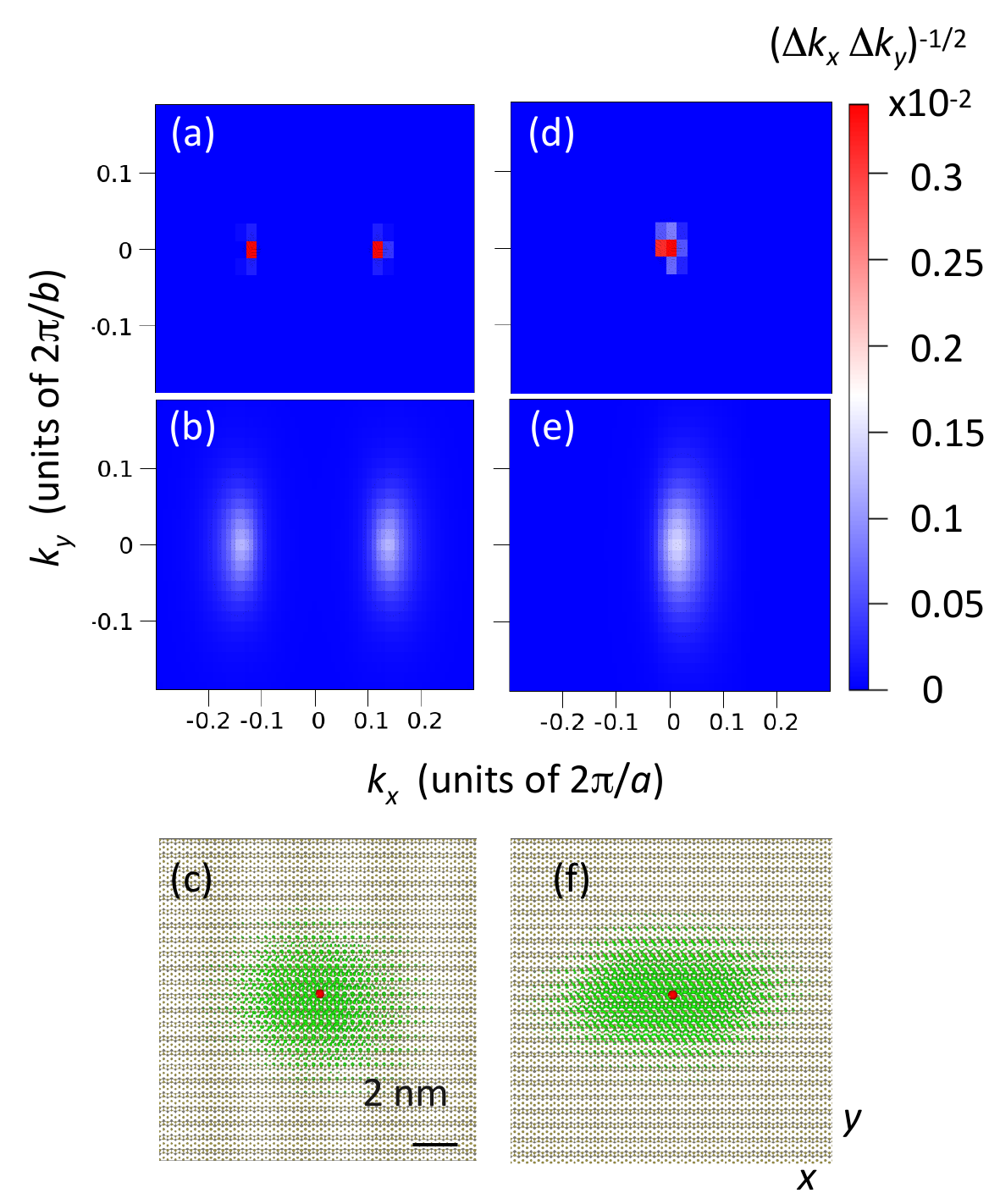} 
\caption{Exciton wave function resolved in both reciprocal (panels a,b,d,e) and real (panels c and f) space. The total momentum is $\mathbf{w}=0$ in panels a-c and $\mathbf{w}=(w_{\Lambda},0)$ in panels d-f, respectively, with $w_{\Lambda}\approx \Lambda$ matching the minimum of exciton dispersion. (a,d) Contour maps of wave function $\psi^-(\mathbf{k})$ from first principles, averaged over the lowest four exciton states. Here $\psi^-(\mathbf{k})$ is the probability amplitude of the $e$-$h$ pair excited by transferring an $e$ from the $v$ state with momentum $\mathbf{k}$ to the $c$ state with momentum $\mathbf{k}+\mathbf{w}$. The blue [dark grey] (red [light gray]) colour points to the minimum (maximum) value of $\psi^-$, plotted in units of $10^{-2}/(\Delta k_x\Delta k_y)^{1/2}$. For panel d we take $w_{\Lambda}=0.1582  (2\pi)/a$. (b,e) Contour map of triplet wave function $\psi^-(\mathbf{k})$ within the two-band model. For panel e we take $w_{\Lambda}=0.15 (2\pi)/a$. (c,f) Contour map of the probability weight (green [gray] colour) for finding an electron in real space, provided a hole is located at the red dot position. This weight distribution, which is obtained from first principles after averaging over the three degenerate triplet states, is approximately the square modulus of the exciton wave function within the frame of the relative $e$-$h$ motion.   \label{Fig_excwf}}
\end{figure}

The key observation is that, for 
$\mathbf{r}_{\text{e}} \approx \mathbf{r}_{\text{h}} = \mathbf{r}$,
cross products of Bloch orbitals in \eqref{eq:psitot}, like $\chi_{\text{W}}(\mathbf{r})\,
\chi^*_{\text{Te}}(\mathbf{r})$, are negligible with respect to diagonal
terms, $\left| \chi_{\text{W}}(\mathbf{r})\right|^2$ 
and $\left| \chi_{\text{Te}}(\mathbf{r})\right|^2$. Note that the appearance of the diagonal terms is linked to the orbital hybridization of $c$ and $v$ bands through SOC. 
It follows that
\begin{eqnarray}
&&\psi_{\Uparrow}(\mathbf{r},s_{z\text{e}};\mathbf{r},s_{z\text{h}}) \approx
-\,F_{\text{W}}(\mathbf{r}) \left| \chi_{\text{W}}(\mathbf{r})\right|^2\chi_{\sigma_x=1}(s_{z\text{e}})
 \,\chi_{\sigma_x=1}(s_{z\text{h}}) \nonumber \\  
 && \,  + \quad
 F_{\text{Te}}(\mathbf{r})\left| \chi_{\text{Te}}(\mathbf{r})\right|^2
\chi_{\sigma_x=-1}(s_{z\text{e}})\;\chi_{\sigma_x=-1}(s_{z\text{h}}),
\end{eqnarray}
with
\begin{equation}
F_{\text{Te}}(\mathbf{r}) = e^{i\mathbf{w}\cdot \mathbf{r}}
\sum_{\mathbf{k}}\psi^-(\mathbf{k})\,\bar{u}(\mathbf{k})\,
\bar{v}(\mathbf{k+w})
\label{eq:F_Te}
\end{equation}
and 
\begin{equation}
F_{\text{W}}(\mathbf{r}) = e^{i\mathbf{w}\cdot \mathbf{r}}
\sum_{\mathbf{k}}\psi^-(\mathbf{k})\,\bar{u}(\mathbf{k+w})\,
\bar{v}(\mathbf{k})
\label{eq:F_W}.
\end{equation}
Here, $F_{\text{Te}}$ and $F_{\text{W}}$ are contact envelope wave functions on Te and W
atom sites, respectively.
Similarly, one has
\begin{eqnarray}
&&\psi_{\Downarrow}(\mathbf{r},s_{z\text{e}};\mathbf{r},s_{z\text{h}}) \quad \approx
\nonumber \\
&&
F_{\text{W}}(\mathbf{r}) \left| \chi_{\text{W}}(\mathbf{r})\right|^2\chi_{\sigma_x=-1}(s_{z\text{e}})
\chi_{\sigma_x=-1}(s_{z\text{h}}) 
\nonumber \\ 
&& - \quad F_{\text{Te}}(\mathbf{r})\left| \chi_{\text{Te}}(\mathbf{r})\right|^2
\chi_{\sigma_x=1}(s_{z\text{e}})
\chi_{\sigma_x=1}(s_{z\text{h}}),
\end{eqnarray}
and
\begin{eqnarray}
&&\psi_{\mp}(\mathbf{r},s_{z\text{e}};\mathbf{r},s_{z\text{h}}) \approx
-\frac{F_{\text{W}}(\mathbf{r})}{\sqrt{2}}  \left| \chi_{\text{W}}(\mathbf{r})\right|^2 \quad 
\times \nonumber \\ 
&& 
\Big[\chi_{\sigma_x=1}(s_{z\text{e}})\,
\chi_{\sigma_x=-1}(s_{z\text{h}})
\pm 
\chi_{\sigma_x=-1}(s_{z\text{e}})\,
\chi_{\sigma_x=1}(s_{z\text{h}})\Big]\nonumber \\
&&
- \quad \frac{F_{\text{Te}}(\mathbf{r})}{\sqrt{2}}  \left| \chi_{\text{Te}}(\mathbf{r})\right|^2  
\Big[
\chi_{\sigma_x=-1}(s_{z\text{e}})\,\chi_{\sigma_x=1}(s_{z\text{h}})\nonumber \\
&& \pm \quad
\chi_{\sigma_x=1}(s_{z\text{e}})\,\chi_{\sigma_x=-1}(s_{z\text{h}})
\Big] .
\label{eq:Hund}
\end{eqnarray}
The dependence of $F$'s on $\psi$ is implied in \eqref{eq:Hund}. 

For electron and hole having like spin, $s_{z\text{e}}=s_{z\text{h}}=s_z$,
the exciton singlet state vanishes, $\psi_+(\mathbf{r},s_z;\mathbf{r},s_z)=0$, as obvious from \eqref{eq:Hund}. In contrast, triplet states maximize the overlap between electron and hole wave function, and hence gain electrostatic binding energy provided by Coulomb attraction---the exciton analogue of Hund's rule in atomic physics. The size of this exchange energy is dictated by the magnitude of the contact envelope functions, $F_{\text{W}}$ and
$F_{\text{Te}}$. 

Note the behavior of $\psi$ on the `contact' surface, $\mathbf{r}_{\text{e}} = \mathbf{r}_{\text{h}}=\mathbf{r}$. 
On each atomic site, the two-body wave function factors into an orbital part, whose envelope is either $F_{\text{W}}(\mathbf{r})$ or $F_{\text{Te}}(\mathbf{r})$, and a spin part, which depends on the total spin as well as its projection along $x$. This spin projection flips as one moves from W to Te sites. From the three-fold degeneracy it follows that the direction of the spin polarization on each sublattice is arbitrary,
whereas the polarizations are opposite on the two sublattices. The overall behavior of the exciton spin polarization is consistent with the peculiar features of SOC discussed in Sec.~\ref{s:SO}.  

The size of the exchange interaction is related to
the hybridization of $c$ and $v$ bands induced by SOC.
In order to see it, it is helpful to think of those excitons that form   
for $\lambda_{\text{SO}}(\mathbf{k})\rightarrow 0$, i.e., when the 
$c$ and $v$ bands cross and 
excitons are made of electrons and holes populating pure $\chi_{\text{W}}(\mathbf{r})$ and $\chi_{\text{Te}}(\mathbf{r})$
orbital states. The corresponding 
exciton contact wave function,  
$\psi(\mathbf{r},s_{z\text{e}};\mathbf{r},s_{z\text{h}})$, exhibits a simple factorization into spin and orbital part, being proportional to cross terms of the kind $\chi_{\text{W}}(\mathbf{r})\,
\chi^*_{\text{Te}}(\mathbf{r})$. These terms are much smaller than the diagonal terms $\left| \chi_{\text{W}}(\mathbf{r})\right|^2$ and 
$\left| \chi_{\text{Te}}(\mathbf{r})\right|^2$ that occur with SOC, the magnitude of the contact envelopes $F_{\text{W}}$ and
$F_{\text{Te}}$ increasing with $\lambda_{\text{SO}}$. 

The moduli of $F_{\text{W}}$ and
$F_{\text{Te}}$ depend on the exciton momentum, $\mathbf{w}$, as well. This is clear, since the magnitude of SOC is significant only for a finite momentum range around $\left|\mathbf{w}\right|\approx 0.15(2\pi)/a$,
as illustrated by Figure \ref{Fig_bands}(c). 
For example, for $F_{\text{Te}}$, the dependence on $\mathbf{w}$ arises from the weight of the product $\psi^-(\mathbf{k})\,\bar{u}(\mathbf{k})\,\bar{v}(\mathbf{k+w})$ occurring as addendum in \eqref{eq:F_Te}, where $\psi^-(\mathbf{k})$ is finite for $\mathbf{k\approx 0}$. The product is sizable only for $\mathbf{w}$ close to the conduction band bottom, whereas the coefficient $\bar{v}(\mathbf{w})$ vanishes for $\mathbf{w}\rightarrow 0$, according to \eqref{eq:ubardef}.
The reader may refer to the accompanying Letter\cite{short2026} for a complementary analysis of the size of the exchange interaction.

\subsection{Model vs first-principles results}\label{sec:validation}

The critical quantity in the BSE \eqref{eq:BSE} is the screened Coulomb
interaction,\cite{Cudazzo2011} $W(\text{\bf q}) =
V(\text{\bf q})/(1 + 2\pi\, \alpha_{\text{2D}}
\left| \text{\bf q}\right|)$. At long wavelength, 
$ W(\text{\bf q}) \approx V(\text{\bf q}) \sim 1/\left| \text{\bf q}\right|$ is unscreened in
two dimensions\cite{Cudazzo2011} and hence is  
the dominant contribution 
to the $e$-$h$ attraction. Since the prefactor of $1/\left| \text{\bf q}\right|$ 
is determined by the 
dimensions of the supercell used in the first-principles 
calculation,\cite{Rozzi2006} within the two-band model the only   
free parameter is the polarizability\cite{Cudazzo2011}, $\alpha_{\text{2D}}$. We adjust $\alpha_{\text{2D}}$ 
to match the model
and first-principles triplet exciton energies [blue dots in Fig.~\ref{Fig_ST}(a) and (b), respectively], 
over the whole range of $\mathbf{w}$. 
This fixes $\alpha_{\text{2D}}=8$ \AA, which corresponds to the bulk dielectric constant of 7.3 for a stack of WTe$_2$ monolayers.\cite{Cudazzo2011} The value of $\alpha_{\text{2D}}$ depends on Brillouin zone sampling, whose mesh here is $\Delta k_x=8.57\cdot 10^{-3}\;2\pi/a$ and $\Delta k_y=1.33\cdot 10^{-2}\;2\pi/b$. In order to reproduce the first-principles singlet-triplet energy splitting, $J$, shown in Fig.~\ref{Fig_ST}(b), we rescale the model exchange kernel \eqref{eq:exchangeK} by the ad hoc factor 0.2.

Figure \ref{Fig_ST} provides two key results. First, the semiconducting ground state is unstable against exciton condensation, since the energy required to excite the exciton---regardless of its momentum---is negative. Second, the size $J$ of the exchange energy over the range of $\mathbf{w}$ relevant to condensation is anomalously large, exceeding 20 meV. As a reference, the value estimated by Maialle {\it et al.}\cite{Maialle1993} for excitons in GaAs quantum wells is three orders of magnitude smaller (0.02 meV). 
The giant value of $J$ explains the experimental fact that no charge order is observed in bulk monolayer WTe$_2$.\cite{Sun2022,Delgado2026} In brief, the exciton carries pure spin polarization but no charge polarization, i.e., condensation does not lead to any charge displacement, as we will show explicitly in Sec.~\ref{s:EI_NatPhys}. On the other hand, the spin polarization of the exciton does not necessarily imply spin density wave order, as we will discuss in Sec.~\ref{s:SSB}.      

The consistency of first-principles and model calculations is confirmed by the agreement between their exciton wave functions, illustrated in Fig.~\ref{Fig_excwf}. The triplet wave function in reciprocal space, $\psi^-(\mathbf{k})$, as derived from the two-band BSE [Fig.~\ref{Fig_excwf}(b) for $\mathbf{w}=0$ and \ref{Fig_excwf}(e) for $\mathbf{w}\approx \Lambda$], nicely matches
its first-principles counterpart [Fig.~\ref{Fig_excwf}(a) and (d)], with minor discrepancies arising from the different sampling of   
$\mathbf{k}$ space. Here $\psi^-(\mathbf{k})$ is the probability amplitude for the $e$-$h$ pair excited by transferring an electron from the $v$ state with momentum $\mathbf{k}$ to the $c$ state with momentum $\mathbf{k}+\mathbf{w}$. The distribution of 
$\psi^-$ is elongated along the $k_y$ axis due to the effective mass anisotropy. Since $\psi^-(k_x,k_y)$, as a function of $k_x$, is concentrated around $\mathbf{k}\approx 0$ for $\mathbf{w}\approx \Lambda$, it follows from equations \eqref{eq:F_Te} and \eqref{eq:F_W} that the magnitude of $F_{\text{W}}(\mathbf{r})$ is negligible compared with $F_{\text{Te}}(\mathbf{r})$.    

Complementary information is obtained through Fourier transformation of $\psi^-$, as shown by the contour maps of Figs.~\ref{Fig_excwf}(c) and (f), which are the probability weight (green [gray] colour) for finding an $e$ in real space, when a $h$ is located at the red dot.

\section{The excitonic insulator paradigm}\label{s:EI_primer} 

Close to the semiconductor-semimetal boundary, the ground state undergoes a phase transition from the normal phase, $\left|0\right>$, which is either insulating or semimetallic, to the excitonic insulator, $\left|\Psi_{\text{EI}}\right>$. 
The purpose of this section is to highlight the essential features of $\left|\Psi_{\text{EI}}\right>$ within the simplest possible model, which consists of spinless $c$ and $v$ bands. In sections \ref{s:EI_NatPhys} and \ref{s:EI_multi}, respectively, we will add the spin and valley degrees of freedom in a consistent manner. 

Here, we take as the energy bands of monolayer WTe$_2$ the DFT values with SOC, $\varepsilon_c(\mathbf{k})$ and 
$\varepsilon_v(\mathbf{k})$, and assume that the excitons populate only the $\Lambda$ valley, with $\mathbf{w}\approx (\Lambda,0)$. 
In this section only, we ignore the hybridization of Bloch states caused by spin-orbit interaction, i.e., we approximate the field operators as
$\hat{\psi}_c(\mathbf{r})=\sum_{\mathbf{k}}
e^{i\mathbf{k}\cdot\mathbf{r}}\chi_{\text{W}}(\mathbf{r}) \,\hat{c}_{\mathbf{k}}$ and  
$\hat{\psi}_v(\mathbf{r})=\sum_{\mathbf{k}}
e^{i\mathbf{k}\cdot\mathbf{r}}\chi_{\text{Te}}(\mathbf{r})\,\hat{v}_{\mathbf{k}}$. Throughout this section and the next one, as a mnemonic, we adopt the superscript `0' to identify quantities of interest.

Within this minimal model,\cite{Kohn1967}  $\left|\Psi_{\text{EI}}^0\right>$ is formally analogous to the Bardeen-Cooper-Schrieffer (BCS) superconductor wave function,\cite{BCS1957} 
\begin{equation}
\left|\Psi_{\text{EI}}^0\right> = \prod_{\mathbf{k}} [u_{\mathbf{k}}^0 + v_{\mathbf{k}}^0e^{-i\theta}\,\hat{c}^+_{\mathbf{k+w}}\hat{v}_{\mathbf{k}} ]\left|0\right>,  
\label{eq:Psi_EI}
\end{equation}
provided the Cooper pairs of the metal, $\hat{c}^+_{\mathbf{k}\uparrow}\hat{c}_{\mathbf{-k}\downarrow}\left|\text{vac}\right>$, are replaced with the $e$-$h$ pair excitations of the normal state, $\hat{c}^+_{\mathbf{k+w}}\hat{v}_{\mathbf{k}}\left|0\right>$. Here 
$u_{\mathbf{k}}^0$ and $v_{\mathbf{k}}^0$ are positive coherence factors to be determined self-consistently, $(u^0_{\mathbf{k}})^2 + (v^0_{\mathbf{k}})^2=1$, the phase $\theta$ is arbitrary and independent of $\mathbf{k}$, and $\mathbf{w}$ is the momentum of the lowest-energy exciton.

\begin{figure}[t]
  \includegraphics[width=0.44\textwidth]{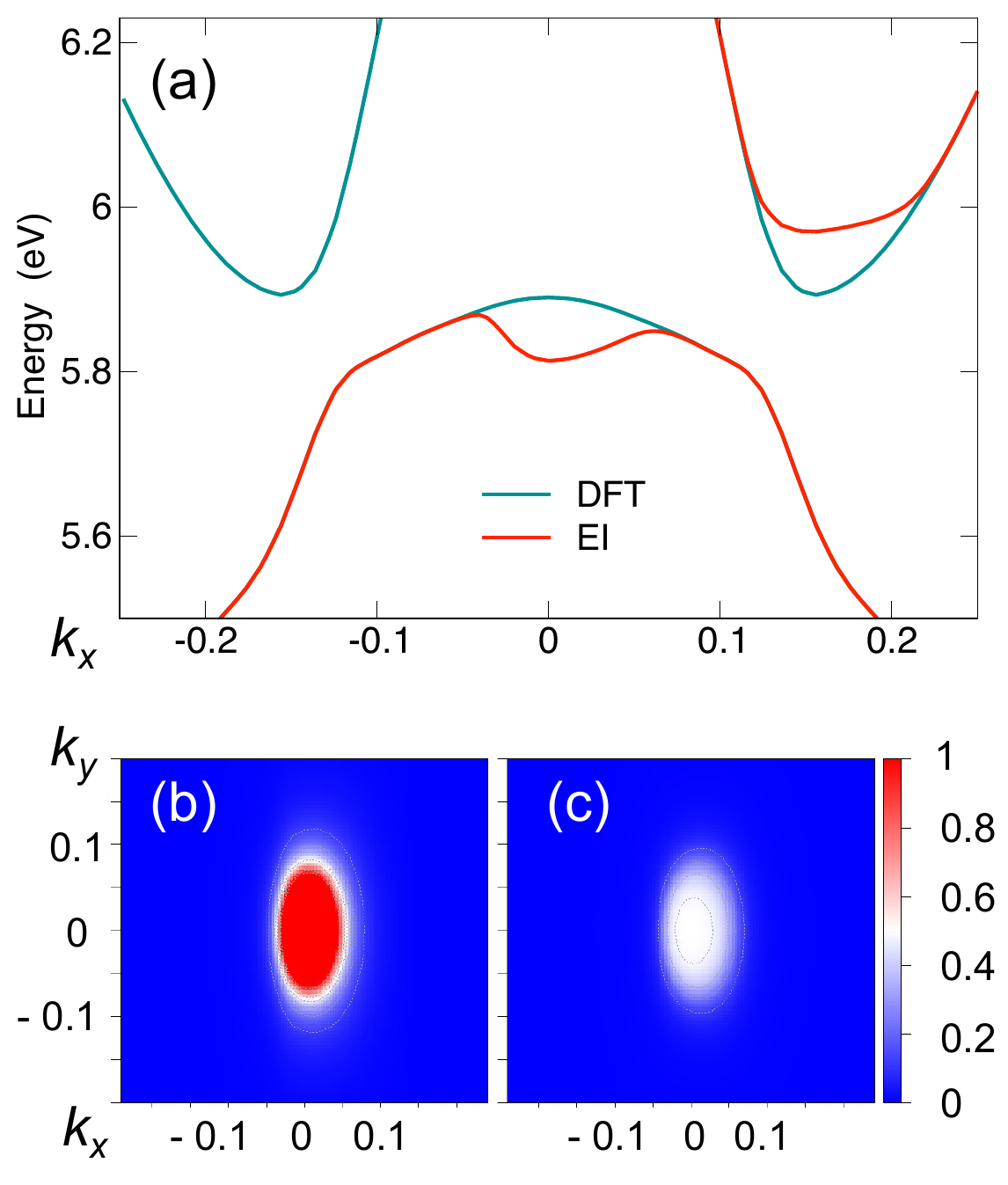}
\caption{Excitonic insulator within the two-band model. Condensing excitons have momentum $\mathbf{w}\approx \Lambda$. 
(a) Band structure of the EI (red curve) against DFT prediction (blue curve). Note the asymmetry of EI bands, due to the anharmonicity of the $c$  band edge. This artifact is removed by including excitons of both momenta $\mathbf{w}$
an $\mathbf{-w}$ in the theory. (b) Contour map of the exciton wave function, $\psi^-(\mathbf{k})$, for
the lowest state of momentum $\mathbf{w}=[0.156\,(2\pi/a),0]$
(arbitrary units). We take $\alpha_{\text{2D}}=45$ {\AA} and derive $\psi^-$ from the solution of the BSE \eqref{eq:BSE}. (c) Corresponding condensate wave function, $\phi^0(\mathbf{k})$, derived from the gap equation \eqref{eq:eqgap}. The upper bound of $\phi^0$ is $1/2$.}\label{Fig_EI_condensate}
\end{figure}

The number of $e$-$h$ pairs in state \eqref{eq:Psi_EI} is variable, but its
distribution is
strongly peaked around the average,
$N=\sum_{\mathbf{k}}(v^0_{\mathbf{k}})^2$, provided $N$ is macroscopic.\cite{deGennes1999} 
One may see that $\left|\Psi_{\text{EI}}^0\right>$ is a Bose-Einstein condensate (BEC) of excitons by projecting \eqref{eq:Psi_EI} into the subspace spanned by the $e$-$h$ pairs created at positions $(\mathbf{r}_{ei},\mathbf{r}_{hi})$, with $i=1,\ldots,N$. The projected state is
\begin{eqnarray} 
   && \left<0\right|\hat{\psi}^{\dagger}_v(\mathbf{r}_{\text{h1}})
    \hat{\psi}_c(\mathbf{r}_{\text{e1}})\,
    \hat{\psi}^{\dagger}_v(\mathbf{r}_{\text{h2}})
    \hat{\psi}_c(\mathbf{r}_{\text{e2}})\dots \nonumber \\
    &&\times \quad \ldots
    \hat{\psi}^{\dagger}_v(\mathbf{r}_{\text{h}N})
    \hat{\psi}_c(\mathbf{r}_{\text{e}N})\left|\Psi_{\text{EI}}^0\right>\quad =\nonumber \\
    && C \,{\cal{A}}\,\phi^0\!(\mathbf{r}_{\text{e1}},\mathbf{r}_{\text{h1}}) \,\phi^0\!(\mathbf{r}_{\text{e2}},\mathbf{r}_{\text{h2}})\, \ldots\,
     \phi^0\!(\mathbf{r}_{\text{e}N},\mathbf{r}_{\text{h}N}),
     \label{eq:condensate}
\end{eqnarray}
with ${\cal{A}}$ being the anti-symmetrization operator\cite{deGennes1999} and $C=\prod_{\mathbf{k}}u^0_{\mathbf{k}}$ a constant. 
The state \eqref{eq:condensate} may be regarded as the wave function of the $e$-$h$ pair, $\phi^0\!(\mathbf{r}_{e},\mathbf{r}_{h})$, macroscopically occupied by $N$ excitons, with   
\begin{equation}
\phi^0\!(\mathbf{r}_{\text{e}},\mathbf{r}_{\text{h}}) =
\sum_{\mathbf{k}} \frac{v^0_{\mathbf{k}}}{u^0_{\mathbf{k}}}\,e^{i\mathbf{k}\cdot(\mathbf{r}_{\text{e}}
-\mathbf{r}_{\text{h}})}e^{i\mathbf{w}\cdot \mathbf{r}_{\text{e}}}e^{-i\theta}\, \chi_{\text{W}}(\mathbf{r}_{\text{e}})
\,\chi^*_{\text{Te}}(\mathbf{r}_{\text{h}}).
\label{eq:phireal}
\end{equation}
In other words, $\phi^0$
is the wave function of the condensate in real space. In reciprocal space, we follow the usual convention for the phase and norm of $\phi^0\!(\mathbf{k})$ and define the macroscopic wave function as
\begin{equation}
\phi^0\!(\mathbf{k})=u_{\mathbf{k}}^0v_{\mathbf{k}}^0e^{-i\theta}=\frac{ \left[\Delta_{\mathbf{k}}^0\right]^*
}{2E_{\mathbf{k}}},
\end{equation}
which is plotted in Fig.~\ref{Fig_EI_condensate}(c) [$\phi^0\!(\mathbf{k})$ slightly departs from the Fourier transform of \eqref{eq:phireal}, $v^0_{\mathbf{k}}/u^0_{\mathbf{k}} $].
Here, $\Delta_{\mathbf{k}}^0$ is the excitonic `gap function', shown in Fig.~\ref{Fig_EI_bands}(c), which opens a gap whose size is twice the minimum value of  $E_{\mathbf{k}} =
\{[\varepsilon_c(\mathbf{k+w})-\varepsilon_v(\mathbf{k})]^2/4 + 
|\Delta_{\mathbf{k}}^0|^2\}^{1/2}$.

The EI energy bands [red curves in Fig.~\ref{Fig_EI_condensate}(a)], reconstructed by $e$-$h$ attraction, are populated by free charge carriers, which are the quasiparticles of the EI ground state. Namely, the free carriers may be thought of as the charges obtained from the ionization of the condensed, neutral excitons. The ionization energy of the exciton,  $\sim 2\left|\Delta_{\mathbf{k=0}}^0 \right|$, is responsible for the changes in the noninteracting band structure [blue curves in Fig.~\ref{Fig_EI_condensate}(a)], leading to 
the renormalized bands 
$ {\cal E}(\mathbf{k})=([\varepsilon_c(\mathbf{k+w})+\varepsilon_v(\mathbf{k})]/2 \pm E_{\mathbf{k}}$, the sign $\pm$ corresponding to $c$ and $v$ bands, respectively. 

The EI bands of Fig.~\ref{Fig_EI_condensate}(a) are strongly distorted, i.e., $ {\cal E}(\mathbf{k})\neq {\cal E}(\mathbf{-k})$, as a consequence of the anharmonicity of the $c$ band edge. This is an artifact of the two-band model, which overlooks the presence of degenerate excitons of momentum $\mathbf{-w}$ and breaks inversion symmetry. We will cure this pathology in Sec.~\ref{s:EI_multi}, by taking into account both $c$ valleys.    

As long as the number of $e$-$h$ pairs is conserved by the Hamiltonian, $\theta$ is arbitrary and spontaneously breaks the interband gauge symmetry, as
\begin{equation}
\left<\Psi_{\text{EI}}^0\right|\hat{c}^+_{\mathbf{k+w}}
\hat{v}_{\mathbf{k}}   \left|\Psi_{\text{EI}}^0\right> = \left|\phi^0(\mathbf{k})\right|e^{i\theta}.   
\label{eq:ordpar}  
\end{equation}
From \eqref{eq:ordpar} it is clear that $\phi^0(\mathbf{k})$ is the order parameter of the EI. For example, when $\mathbf{w}$ is incommensurate with the reciprocal lattice of the crystal, one has $\left<0\right|\hat{c}^+_{\mathbf{k+w}}
\hat{v}_{\mathbf{k}}
 \left|0\right>=0$ for the matrix element averaged over the normal ground state, whereas $\phi^0(\mathbf{k})$ does not vanish in the EI phase, as
$\left|\Psi_{\text{EI}}^0\right>$ breaks the periodicity of the lattice by forming a CDW.\cite{Kohn1967b} Consequently, the EI conduction band folds back to $\Gamma$ as the Brillouin zone shrinks.  

We stress that the wave functions of condensate, $\phi$, and exciton, $\psi$ generically differ, as illustrated in Figs.~\ref{Fig_EI_condensate}(b-c) for the
case $\mathbf{w}\approx (\Lambda,0)$. 
Whereas $\psi^-$ is ruled by
BSE \eqref{eq:BSE} and normalized to one [Fig.~\ref{Fig_EI_condensate}(b)],
$\phi^0$ obeys 
  the self-consistent `gap equation',  
\begin{equation}
2E_{\text{\bf k}}\,\phi^0(\mathbf{k} )-\sum_{\mathbf{k}'}
W(\mathbf{k},\mathbf{k}'; \mathbf{w})\,\phi^0(\mathbf{k}')\;=\;0,
\label{eq:eqgap}
\end{equation}
the norm of $\phi^0$ being the average number of excitons in the condensate
[Fig.~\ref{Fig_EI_condensate}(c)]. However,
the kernel, $W(\mathbf{k},\mathbf{k}'; \mathbf{w})$, in both equations \eqref{eq:BSE}  and \eqref{eq:eqgap} is the same. Note that $\phi^0$ in Fig.~\ref{Fig_EI_condensate} has a smoother profile than $\psi^-$ and reaches the maximum value of $1/2$ close to the origin in $\mathbf{k}$ space. This upper bound is due to Pauli blockade that limits to one the occupation of states, as condensation tends to saturate the population of lowest-energy $e$-$h$ pairs.   

\begin{figure}[t]
 \includegraphics[width=0.45\textwidth]{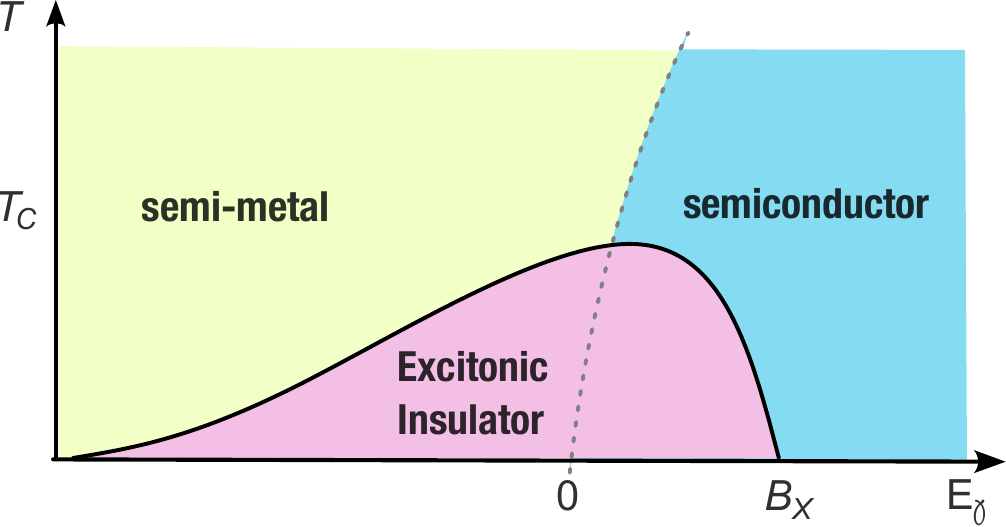} 
\caption{Sketch of the generic phase diagram of the excitonic insulator (EI) phase. The axes represent the band gap, $E_{\gamma}$, and the temperature, $T$. For $E_{\gamma}>0$ and $T=0$ the EI sets in for $E_{\gamma}\le E_{\text{X}}$, with $E_{\text{X}}$ being the exciton binding energy. For $E_{\gamma}<0$,
the magnitude $\left|E_{\gamma}\right|$ is the overlap of conduction and valence bands. The semimetal / semiconductor crossover (dashed line) occurs for $E_{\gamma}\sim 0$ (in the absence of excitonic effects). After Kozlov and Maksimov (1965).\cite{Kozlov1965}}\label{f:Kozlov}
\end{figure}

Pressure or strain may be applied externally to tune the gap of the normal phase, $E_{\gamma}$, through the semiconductor-semimetal crossover, as sketched
in Fig.~\ref{f:Kozlov}. 
Starting from the semiconducting side of the EI phase diagram (`BEC-like' limit), $E_{\gamma}>0$,
one expects $\phi$ to be proportional to $\psi$, with a rescaled exciton Bohr radius.\cite{Kozlov1965}
As the gap decreases and one moves towards the semimetal (the crossover is highlighted by a dashed line in Fig.~\ref{f:Kozlov}), $\phi$ smoothly departs from $\psi$, the gap changing sign at the semimetal threshold (the negative sign of $E_{\gamma}$ signifies band overlap). Deep into the `BCS-like' semimetallic limit, 
the excitons are strongly damped while $\phi(\mathbf{k})$ resembles the Fermi distribution function, as Pauli exclusion principle severely limits the available space phase.\cite{Keldysh1995} 
Importantly, at finite temperature and/or in the presence of a Fermi surface, \eqref{eq:eqgap} must be supplemented with Fermi occupation factors for $c$ and $v$ band states, while both chemical potential and dielectric function must be determined self-consistently (see Sec.~\ref{s:T}).  

The limit $\Delta^0_{\mathbf{k}}\rightarrow 0+$ is especially revealing. The gap equation \eqref{eq:eqgap} coincides with the BSE \eqref{eq:BSE} for excitons with $\varepsilon_{\psi}=0$, therefore
$\phi^0\!(\mathbf{k})=\eta\,\psi(\mathbf{k})$, with $\eta$ positive infinitesimal. The EI ground state is then
\begin{equation}
    \left|\Psi_{\text{EI}}^0\right> = \left|0\right> + \eta \left|\psi\right>,
    \label{eq:symmetrybreaking}
\end{equation}
in which $\left|\psi\right>$ is the `softening' exciton, responsible for the instability. Note that \eqref{eq:symmetrybreaking} can be regarded as a variational ansatz for the EI.\cite{Kohn1967b}

Compare now the charge density of the normal phase, $\left<0\right| \hat{\varrho}(\mathbf{r}) \left|0\right>$, to that of the EI, $\left<\Psi_{\text{EI}}^0\right| \hat{\varrho}(\mathbf{r}) \left|\Psi_{\text{EI}}^0\right>$. 
The density operator, 
\begin{equation}
    \hat{\varrho}(\mathbf{r}) = \hat{\psi}^{\dagger}_c(\mathbf{r})\hat{\psi}_c(\mathbf{r}) +
    \hat{\psi}^{\dagger}_v(\mathbf{r})\hat{\psi}_v(\mathbf{r})+ \left[\hat{\psi}^{\dagger}_c(\mathbf{r})\hat{\psi}_v(\mathbf{r})+ \text{h.c.}\right],
    \label{eq:rho}
\end{equation}
includes both intra and interband terms. For the normal phase, only the $v$ intraband term is relevant,
$\left<0\right| \hat{\varrho}(\mathbf{r}) \left|0\right>
= \sum_{\mathbf{k}} \left|\chi_{\text{Te}}(\mathbf{r})\right|^2 $. The EI phase adds an interband contribution,  
\begin{eqnarray}
&& \left<\Psi_{\text{EI}}^0\right| \hat{\varrho}(\mathbf{r}) \left|\Psi_{\text{EI}}^0\right>
- \left<0\right| \hat{\varrho}(\mathbf{r}) \left|0\right> \nonumber \\
&&\cong \quad 
\eta \left<0\right|\hat{\psi}^{\dagger}_v(\mathbf{r})
\hat{\psi}_c(\mathbf{r}) \left|\psi\right> + \text{c.c.} \nonumber \\
&&=\quad 2\eta \, \text{Re}\, \psi(\mathbf{r}_e=\mathbf{r},\mathbf{r}_h=\mathbf{r}),
\label{eq:rho_dist}
\end{eqnarray}
which, at first order in $\eta$, is proportional to the contact exciton wave function, $\psi(\mathbf{r},\mathbf{r})$.
This new term crucially breaks lattice periodicity. In fact, under the unit lattice translation, $\mathbf{r}\rightarrow \mathbf{r+R} $, $\left<0\right| \hat{\varrho}(\mathbf{r}) \left|0\right>$ is unchanged whereas $\psi(\mathbf{r},\mathbf{r})$ picks up the phase factor $e^{(i\mathbf{w}\cdot \mathbf{R})}$, hence $\left<\Psi_{\text{EI}}^0\right| \hat{\varrho}(\mathbf{r+R}) \left|\Psi_{\text{EI}}^0\right>\neq 
\left<\Psi_{\text{EI}}^0\right| \hat{\varrho}(\mathbf{r}) \left|\Psi_{\text{EI}}^0\right>
$ for $\mathbf{w}$ incommensurate with the lattice. More generally, there is at least one symmetry operation of the crystal space group under which $\psi$ is not invariant, which `distorts' the EI phase by breaking the pristine crystal symmetry (with the exception  of
$\psi$ being totalsymmetric).     

We emphasize that, in addition to the discrete symmetry of the crystal, excitons also break the continuous interband gauge symmetry, as apparent from \eqref{eq:ordpar}. The latter symmetry is associated with the conservation of the number of $e$-$h$ pairs, $N$, with $\theta$ being the canonical variable conjugate with $N$. 
The spontaneous breaking of a continuous symmetry results in the appearance of an acoustic collective (Goldstone) mode\cite{AndersonBook,NegeleBook} and possible superfluid behaviour,\cite{Halperin1968,Portengen1996b,Ataei2021} as we will discuss in Sec.~\ref{s:discussion} for the specific case of monolayer WTe$_2$.

\section{Spinful excitons in  one valley: \\ Spin density wave}\label{s:EI_NatPhys} 

We now consider
spinful excitons with $\mathbf{w}\approx(\Lambda,0)$ and SOC. For the sake of simplicity, 
we focus on the onset of the EI phase, namely treat the excitonic distortion to first order in the positive infinitesimal quantity $\eta$, i.e., $ \left|\Psi_{\text{EI}}^0\right> = \left|0\right> + \eta \left|\psi^-\right>$. Here $\left|\psi^- \right>$ is the wave function of the spin triplet exciton of Sec.~\ref{s:BSE} .
We postpone the general low-temperature theory of macroscopic condensation, which deals with both valley and spin indexes, to Sec.~\ref{s:EI_multi}.

The condensate wave function is proportional to 
$\left|\psi^- \right>$, which is in turn an arbitrary linear combination of the degenerate states $\left|\psi_{\Uparrow} \right>$, $\left|\psi_- \right>$, and $\left|\psi_{\Downarrow} \right>$.  The superposition fixes the ``spin polarization'' of the exciton, whose direction is given by the (real) unit vector $\mathbf{n}\equiv(n_x,n_y,n_z)$, with  
\begin{equation}\label{eq:shorthand}
\left|\psi^- \right> = n_z\left|\psi_- \right> + \frac{(n_x+in_y)}{\sqrt{2}}\left|\psi_{\Uparrow}\right> 
+ \frac{(n_x-in_y)}{\sqrt{2}}\left|\psi_{\Downarrow}\right> .  
\end{equation}
Note the loose meaning of $\mathbf{n}$ as spin polarization axis, being the shorthand for the superpositition of states \eqref{eq:shorthand}. The true spin polarization, which differs on Te and W atomic sites due to SOC [cf.~Bloch states \eqref{eq:c}--\eqref{eq:vdw}], may be recovered from the spin density $\varrho_{\sigma_{\ell}}(\mathbf{r})$ [cf.~\eqref{eq:truespindensity} below].

The natural generalization of the spinless order parameter \eqref{eq:ordpar} is\cite{Halperin1968}
\begin{eqnarray}
&& \left<\Psi_{\text{EI}}^0\right| \hat{c}^{\dagger}_{\mathbf{k+w},\zeta} \hat{v}_{\mathbf{k},\zeta'} \left|\Psi_{\text{EI}}^0\right> \quad=\quad \begin{pmatrix} n_z & n_x - in_y \cr 
                    n_x + in_y & -n_z \cr 
                    \end{pmatrix}_{\!\!\zeta\zeta'}\nonumber \\
                    &&\times \quad
\left|\phi^{0-}(\mathbf{k})\right|e^{i\theta}\quad=\quad [\mathbf{M(n)}]_{\zeta\zeta'}  
\left|\phi^{0-}(\mathbf{k})\right|e^{i\theta}.
\label{eq:ordparzeta} 
\end{eqnarray}
Here we assume $\phi^{0-}$ to have no nodes in $\mathbf{k}$ space, like $\psi^-(\mathbf{k})$ in Figs.~\ref{Fig_excwf}(d-e).  
The indexes $\zeta$, $\zeta'$ identify respectively row and column of the unitary $2\times 2$ matrix
$\mathbf{M}$, which is
independent from $\mathbf{k}$ and encodes the spin orientation through 
the Pauli matrices, as
\begin{equation}\label{eq:M}
\mathbf{M(n)} = n_x\,\boldsymbol{\sigma}_x + n_y\,\boldsymbol{\sigma}_y
+ n_z\,\boldsymbol{\sigma}_z .
\end{equation}

Since 
\begin{displaymath}
\left<\Psi_{\text{EI}}^0\right| \hat{c}^+_{\mathbf{k+w},\zeta} \hat{v}_{\mathbf{k},\zeta'} \left|\Psi_{\text{EI}}^0\right> \cong \eta \left<\psi^- \right| \hat{c}^+_{\mathbf{k+w},\zeta} \hat{v}_{\mathbf{k},\zeta'}
\left | 0 \right>, 
\end{displaymath}
it is immediate to check, using \eqref{eq:psiu}, \eqref{eq:psid}, and \eqref{eq:psim},
that condensate and exciton share the same spinorial structure. In particular, the order parameter \eqref{eq:ordparzeta} is factorized as the product of 
a {\it unique} orbital wave function, 
$\left|\phi^{0-}(\mathbf{k})\right|e^{-i\theta}
= \eta \,\psi^-(\mathbf{k})/\sqrt{2}$,
times a geometrical factor for the spin polarization direction $\mathbf{n}$, given by 
the matrix $\mathbf{M}$.
In coordinate space,
the macroscopic wave function is obtained
after projection through the
spinful field operators (SOC is now included)
\begin{eqnarray}
    \hat{\psi}_c(\mathbf{r},s_z) & = & \sum_{\mathbf{k},\zeta}\varphi_{c,\mathbf{k},\zeta}(\mathbf{r},s_z)\,
    \hat{c}_{\mathbf{k},\zeta},\nonumber \\
    \hat{\psi}_v(\mathbf{r},s_z) & = & \sum_{\mathbf{k},\zeta}\varphi_{v,\mathbf{k},\zeta}(\mathbf{r},s_z)\,
    \hat{v}_{\mathbf{k},\zeta},
\end{eqnarray}
as
\begin{eqnarray}\label{eq:macro_single}
&& \left<\Psi_{\text{EI}}^0\right|  
\hat{\psi}^{\dagger}_c(\mathbf{r},s_z)\,
\hat{\psi}_v(\mathbf{r}',s_z')
\left|\Psi_{\text{EI}}^0\right>  = 
e^{i\theta}\sum_{\mathbf{k}}  
\left|\phi^{0-}(\mathbf{k})\right| \quad \times \nonumber \\
&& \sum_{\zeta,\zeta'}\;[\mathbf{M(n)}]_{\zeta\zeta'}\;
\varphi^*_{c,\mathbf{k+w},\zeta}(\mathbf{r},s_z)\,
\varphi_{v,\mathbf{k},\zeta'}(\mathbf{r}',s_z').
\end{eqnarray}
Note that spin and orbital degrees of freedom are entangled at the length scale of the unit cell, as the spin has opposite direction on the two sublattices,
as apparent from the microscopic forms
\eqref{eq:c} and \eqref{eq:v} of spinorial Bloch states $\varphi$.

In order to assess the charge distribution in the EI ground state,
we may easily evaluate the interband contribution to $\hat{\varrho}(\mathbf{r})$, as this is simply proportional to the contact exciton wave function at
first order in $\eta$.  
For example, for $\mathbf{n} = (0,0,1)$,
one finds\begin{equation}
\left<\Psi_{\text{EI}}^0\right| \hat{\psi}^{\dagger}_v(\mathbf{r},s_z') \hat{\psi}_c(\mathbf{r},s_z)  \left|\Psi_{\text{EI}}^0\right> \cong \eta\,\psi_-(\mathbf{r},s_z,\mathbf{r},s_z').
\end{equation}
The charge distortion in the EI phase is then obtained by tracing out the spin degree of freedom $s_z$,  
\begin{eqnarray}
&& \left<\Psi_{\text{EI}}^0\right| \hat{\varrho}(\mathbf{r}) \left|\Psi_{\text{EI}}^0\right>
- \left<0\right| \hat{\varrho}(\mathbf{r}) \left|0\right> \nonumber \\
&& \cong \quad 2\eta \,\sum_{s_z} \text{Re}\, \psi_-(\mathbf{r},s_z;\mathbf{r},s_z),
\label{eq:rho_dist_zeta}
\end{eqnarray}
which generalizes the spinless formula \eqref{eq:rho_dist}. 
After recalling the explicit form \eqref{eq:Hund} of $\psi_-$, reverting hole spin into electron spin, 
\begin{eqnarray}
&&\psi_-(\mathbf{r},s_z;\mathbf{r},s_z') \approx
-\frac{F_{\text{W}}(\mathbf{r})}{\sqrt{2}}  \left| \chi_{\text{W}}(\mathbf{r})\right|^2 \Big[\chi_{\sigma_x=1}(s_z)\,
\chi^*_{\sigma_x=1}(s_z')\nonumber \\
&&- \quad  
\chi_{\sigma_x=-1}(s_z)\,
\chi^*_{\sigma_x=-1}(s_z')\Big]
\; - \;\frac{F_{\text{Te}}(\mathbf{r})}{\sqrt{2}}  \left| \chi_{\text{Te}}(\mathbf{r})\right|^2  \quad \times\nonumber \\
&& \Big[
-\chi_{\sigma_x=-1}(s_z)\,\chi^*_{\sigma_x=-1}(s_z') + 
\chi_{\sigma_x=1}(s_z)\,\chi^*_{\sigma_x=1}(s_z')
\Big] ,
\label{eq:Hund_zeta}
\end{eqnarray}
and summing over $s_z=s_z'$,
we find at once that the charge is unperturbed, 
\begin{equation}
\left<\Psi_{\text{EI}}^0\right| \hat{\varrho}(\mathbf{r}) \left|\Psi_{\text{EI}}^0\right>
- \left<0\right| \hat{\varrho}(\mathbf{r}) \left|0\right> \cong 0.   
\label{eq:nocharge}
\end{equation}
In fact, the contributions that come from opposite spin polarizations for each sublattice in \eqref{eq:Hund_zeta} cancel out. This result holds for any spin polarization $\mathbf{n}$, as it may be easily checked, whereas corrections to \eqref{eq:nocharge}, proportional to off-diagonal terms 
like $\chi_{\text{W}}(\mathbf{r})\,
\chi^*_{\text{Te}}(\mathbf{r})$, are small. 
This key result is consistent
with the present experimental evidence that no change of the charge distribution is observed with lowering temperature, as one enters the EI phase.\cite{Sun2022}

Inspection of \eqref{eq:Hund_zeta} suggests that the excitonic distortion is a SDW of wave vector $\mathbf{w}$, whereas $\left|0\right>$ exhibits no spin modulation. For generic $\mathbf{n}$, the spatial density 
of the spin projected along the $\ell$ axis, $\varrho_{\sigma_{\ell}}(\mathbf{r})$ with $\ell = x,y,z$, is  
\begin{eqnarray}
&& \varrho_{\sigma_{\ell}}(\mathbf{r}) \quad = \quad 
\left<\Psi_{\text{EI}}^0\right| \hat{\varrho}_{\sigma_{\ell}}(\mathbf{r}) \left|\Psi_{\text{EI}}^0\right>
\quad \cong
\nonumber \\
&&\sum_{s_z,s_z'} \left<\Psi_{\text{EI}}^0\right| 
\hat{\psi}^{\dagger}_v(\mathbf{r},s_z') 
\left[\boldsymbol{\sigma}_{\ell}\right]_{s_z',s_z}\!\!
\hat{\psi}_c(\mathbf{r},s_z) 
\left|\Psi_{\text{EI}}^0\right> \; +
\nonumber \\
&& \sum_{s_z,s_z'} \left<\Psi_{\text{EI}}^0\right| 
\hat{\psi}^{\dagger}_c(\mathbf{r},s_z') 
\left[\boldsymbol{\sigma}_{\ell}\right]_{s_z',s_z}\!\!
\hat{\psi}_v(\mathbf{r},s_z) 
\left|\Psi_{\text{EI}}^0\right>
\nonumber \\
&&=\quad 2\eta \,\sum_{s_z,s_z'} \text{Re}\!\left\{ \psi(\mathbf{r},s_z;\mathbf{r},s_z')
\left[\boldsymbol{\sigma}_{\ell}\right]_{s_z',s_z}\right\}.
\label{eq:rho_dist_zeta2}
\end{eqnarray}
It is easy to check, using \eqref{eq:F_Te}, \eqref{eq:F_W}, \eqref{eq:Hund_zeta} and analogous expressions for the other degenerate exciton states, that the spin density, resolved for the polarization along the $\ell$th axis, is given by the vector
\begin{eqnarray}\label{eq:truespindensity}
&& \left[ \varrho_{\sigma_{x}}(\mathbf{r})\,,\, \varrho_{\sigma_{y}}(\mathbf{r})\,,\,
\varrho_{\sigma_{z}}(\mathbf{r}) \right] \; = \;
 -2\sqrt{2} \,\eta\, \cos{(\mathbf{w\cdot r} -\theta)}\nonumber \\
&& \times \quad \left[ n_z F_x(\mathbf{r})\,, \,n_y F_y(\mathbf{r}) \,, \,n_x F_z(\mathbf{r}) \right].
\end{eqnarray}
Here a unique envelope, a standing wave of period $2\pi/ \left|\mathbf{w}\right| $ and spatial modulation  
along the $x$ axis, affects the fast-varying components of the spin density polarized along the cartesian axes:
\begin{equation}\label{eq:F_x}
F_x(\mathbf{r}) = \left| F_{\text{W}}\right|\cdot \left| \chi_{\text{W}}(\mathbf{r})\right|^2 +
\left| F_{\text{Te}}\right|\cdot \left| \chi_{\text{Te}}(\mathbf{r})\right|^2 ,
\end{equation}
\begin{equation}\label{eq:F_y}
F_y(\mathbf{r}) = \sqrt{2} \left| F_{\text{W}}\right|\cdot \left| \chi_{\text{W}}(\mathbf{r})\right|^2 -
\sqrt{2} \left| F_{\text{Te}}\right|\cdot \left| \chi_{\text{Te}}(\mathbf{r})\right|^2 ,
\end{equation}
\begin{equation}\label{eq:F_z}
F_z(\mathbf{r}) = \sqrt{2} \left| F_{\text{W}}\right|\cdot \left| \chi_{\text{W}}(\mathbf{r})\right|^2 +
\sqrt{2} \left| F_{\text{Te}}\right|\cdot \left| \chi_{\text{Te}}(\mathbf{r})\right|^2 .
\end{equation}
Since $\left| F_{\text{Te}}\right|\gg \left| F_{\text{W}}\right| $, the SDW is mostly visible 
on Te atom sites. We postpone the discussion of the possible  SDW order to Sec.~\ref{s:SSB}, after accounting for the interaction between the two valleys $\Lambda$ and $\Lambda'$. 

\section{Full theory: \\ Spinful excitons in two valleys}\label{s:EI_multi}

The excitons of momentum $\mathbf{w}\approx  (\Lambda,0)$ and $-\mathbf{w}$ are degenerate, 
due to inversion symmetry, and hence both condense. We showed in section \ref{s:EI_NatPhys} that the translation symmetry is broken but no CDW is expected, since lowest-energy excitons are spin but not charge polarized. We further demonstrate in Appendix \ref{a:multi} that the energy of the EI ground state does not depend on the relative orientation of the spins of the exciton condensates in the two valleys, in spite of strong intervalley interaction. This remarkable result has two important consequences. 
First, the occurence of a SDW remains undetermined, since the SDWs associated with the two valleys may interfere either constructively or destructively, as we will discuss in Section \ref{s:SSB}. Second, the EI ground state exhibits a multiple continuous degeneracy, which is spanned by both the phases of the macroscopic wave functions, $\theta_{\mathbf{\pm w}}$, and the directions of the exciton spin polarizations, $\mathbf{n_{\pm w}}$ (the subscript $\mathbf{{\pm w}}$ labels the valley). Therefore, we expect several Goldstone modes to occur in the excitation spectrum, as we discuss in Section \ref{s:discussion}.

\subsection{Method}\label{s:method}

The key features of the macroscopic wave functions are the same as those of the corresponding exciton seeds. Namely, the condensate wave function, resolved for valley
$\mathbf{\pm w}$, is factorized as an
orbital part, $\phi^-_{\mathbf{\pm w}}(\mathbf{k})$, which only depends on $\mathbf{k}$, times a spin part, given by the geometrical factor $\left[\mathbf{M}(\mathbf{n_{\pm w}})\right]_{\zeta\zeta'}$, a 2 $\times$ 2 unitary matrix with respect to $\zeta$ index. In particular, we expect $\phi^-_{\mathbf{\pm w}}$ to compare with the single-condensate wave function $\phi^-(\mathbf{k})$, and hence to exhibit a maximum close to 
$\mathbf{k}\approx 0$ [cf.~Fig.~\ref{Fig_EI_condensate}(b)].  

The calculation of $\phi^-_{\mathbf{\pm w}}$ requires careful treatment, in view of the anharmonicity of the $c$ band edge, which prevents us from adopting the solution by Halperin and Rice (Sec.~IV of Ref.~\onlinecite{Halperin1968}). This simplified solution, which was previously\cite{Kwan2021} applied to 
monolayer WTe$_2$ and is ilustrated in Fig.~\ref{Fig_HalperinRice}, reduces the system of gap equations for two $c$ and one $v$ band to a single gap equation [cf.~equation \eqref{eq:eqgap}]. Here we extend the multivalley framework of Ref.~\onlinecite{Monney2009}, which was developed for spinless electrons in TiSe$_2$ and later improved by us\cite{Ataei2021} by adding non locality to treat pressurized MoS$_2$, to the case of strong SOC and anharmonic band edges. In the following we describe the key results of the theory, deferring their full derivation to Appendix \ref{a:multi}.

The two independent amplitude components, $\phi^-_{\mathbf{w}}(\mathbf{k})$ and $\phi^-_{\mathbf{-w}}(\mathbf{k})$, are determined by the iterative solution of the set of equations \eqref{eq:SCMF1}--\eqref{eq:SCMF5} below.  
The ground state, written in terms of Fermi operators for Bloch states, reads as
\begin{eqnarray}
&&\left|\Psi_{\text{EI}}\right> = \prod_{\mathbf{k},\zeta} \Big\{u_{\mathbf{k}} + v^{\mathbf{w}}_{\mathbf{k}}\,e^{-i\theta_{\mathbf{w}}}
\sum_{\zeta'}\left[\mathbf{M(n_{w})}\right]_{\zeta\zeta'}
\,
\hat{c}^+_{\mathbf{k+w},\zeta'}\hat{v}_{\mathbf{k},\zeta} 
\nonumber \\
&&+\quad v^{\mathbf{-w}}_{\mathbf{k}}\,
e^{-i\theta_{\mathbf{-w}}}
\sum_{\zeta'}\left[\mathbf{M(n_{-w})}\right]_{\zeta\zeta'}
\,
\hat{c}^+_{\mathbf{k-w},\zeta'}\hat{v}_{\mathbf{k},\zeta}
\Big\}\left|0\right>. 
\label{eq:Psi_EI_multi}
\end{eqnarray}
The positive coherence factors, $u_{\mathbf{k}}\ge 0$, $v^{\mathbf{\pm w}}_{\mathbf{k}}\ge 0$, are normalized as $u^2_{\mathbf{k}}
+ [v^{\mathbf{w}}_{\mathbf{k}}]^2 
+ [v^{\mathbf{-w}}_{\mathbf{k}}]^2
= 1$, and related to the two macroscopic wave function amplitudes through 
\begin{equation}
\phi^-_{\mathbf{\pm w}}(\mathbf{k})= u_{\mathbf{k}}
\,v^{\mathbf{\pm w}}_{\mathbf{k}}e^{-i\theta_{\mathbf{\pm w}}}.
\label{eq:SCMF1}
\end{equation}
Note that the arbitrary phases $\theta_{\mathbf{ w}}$ and $\theta_{\mathbf{- w}}$ generically differ.
The coherence factors are in turn related to gap functions and energy bands, 
by means of the expressions
\begin{equation}
    u^2_{\mathbf{k}} = 
    \frac{\left|{\cal{E}}_v(\mathbf{k})-\varepsilon_c(\mathbf{k+w})\right|
    \left|{\cal{E}}_v(\mathbf{k})-\varepsilon_c(\mathbf{k-w})\right|
    }{
    \left|{\cal{E}}_v(\mathbf{k})- {\cal{E}}_{c1}(\mathbf{k}) \right|
    \left|{\cal{E}}_v(\mathbf{k})- {\cal{E}}_{c2}(\mathbf{k}) \right|
    } 
    \label{eq:SCMF2}
\end{equation}
and
\begin{equation}
    \left[v^{\mathbf{\pm w}}_{\mathbf{k}}\right]^2 = 
    \frac{\left|\left[{\cal{E}}_v(\mathbf{k})-\varepsilon_v(\mathbf{k})\right]
    \left[{\cal{E}}_v(\mathbf{k})-\varepsilon_c(\mathbf{k\mp w})\right]-
    \left|\Delta_{\mathbf{\mp w}}(\mathbf{k})\right|^2\right|
    }{
    \left|{\cal{E}}_v(\mathbf{k})- {\cal{E}}_{c1}(\mathbf{k}) \right|
    \left|{\cal{E}}_v(\mathbf{k})- {\cal{E}}_{c2}(\mathbf{k}) \right|
    }   .
    \label{eq:SCMF3}
\end{equation}
Here ${\cal{E}}_v(\mathbf{k})$ and ${\cal{E}}_{c1}(\mathbf{k})$, ${\cal{E}}_{c2}(\mathbf{k})$ are
respectively the $v$ 
and the two $c$ bands of the EI, each band being doubly degenerate, and $\Delta_{\mathbf{\pm w}}(\mathbf{k})$ are the (valley-resolved) gap functions. The EI bands, for given $\mathbf{k}$, are derived as the roots of the third-order equation
\begin{eqnarray}
&& z^3 - \left[ \varepsilon_c(\mathbf{k+w})+\varepsilon_c(\mathbf{k-w})+\varepsilon_v(\mathbf{k})\right]z^2
\quad+\nonumber \\
&&\Big[ \varepsilon_c(\mathbf{k+w})\, \varepsilon_c(\mathbf{k-w})
+ \varepsilon_c(\mathbf{k+w}) \, \varepsilon_v(\mathbf{k})\quad
+ \nonumber \\
&&\varepsilon_c(\mathbf{k-w})\, \varepsilon_v(\mathbf{k}) 
-\left|\Delta_{\mathbf{w}}(\mathbf{k})\right|^2 -\left|\Delta_{\mathbf{-w}}(\mathbf{k})\right|^2
\Big]z  \quad + \nonumber \\
&& \left|\Delta_{\mathbf{w}}(\mathbf{k})\right|^2 \varepsilon_c(\mathbf{k-w})
 + \left|\Delta_{\mathbf{-w}}(\mathbf{k})\right|^2 \varepsilon_c(\mathbf{k+w})\quad - \nonumber \\
 && \varepsilon_v(\mathbf{k})\, \varepsilon_c(\mathbf{k+w})\, \varepsilon_c(\mathbf{k-w})
\quad=\quad 0\;.
\label{eq:SCMF4}
\end{eqnarray}
Finally, the gap function $\Delta_{\mathbf{\pm w}}(\mathbf{k})$ is related self-consistently to the macroscopic wave function,
according to
\begin{equation}
\Delta_{\mathbf{\pm w}}(\mathbf{k})=\sum_{\mathbf{k'}}W(\mathbf{k-k'})\left[\phi^-_{\mathbf{\pm w}}(\mathbf{k'})\right]^*,
\label{eq:SCMF5}
\end{equation}
in which we ignore the small corrections due to the overlap matrix elements between Bloch states. We emphasize that the equations \eqref{eq:SCMF1}--\eqref{eq:SCMF5} are independent from the screw axis operation index $\zeta$. 

The set of equations \eqref{eq:SCMF1}--\eqref{eq:SCMF5} is solved numerically through an iterative
cycle. Since the normal insulating phase is centrosymmetric, we take $\left|\Delta_{\mathbf{-w}}(\mathbf{k})\right|=\left|\Delta_{\mathbf{w}}(\mathbf{-k})\right|$ 
throughout the cycle, as this choice leaves equation \eqref{eq:SCMF4} invariant under the inversion $\mathbf{k}
\rightarrow \mathbf{-k}$. 
The self-consistent cycle starts by choosing the seeds in the two valleys, i.e.,
$\Delta_{\mathbf{w}}^{\text{seed}}(\mathbf{k})\sim [\varepsilon_c(\mathbf{k+w}) - \varepsilon_v(\mathbf{k}) - E_{\text{gap}}^0 -
\varepsilon_{\psi}]
\left|\psi^-(\mathbf{k})\right|$ 
and $\left|\Delta_{\mathbf{-w}}^{\text{seed}}(\mathbf{k})\right|
=\left|\Delta_{\mathbf{w}}^{\text{seed}}(\mathbf{-k})\right|
$. The seed inputs are the indirect gap of the normal insulating phase,
$E_{\text{gap}}^0$, and energy and
wave function of the exciton computed from the BSE, 
respectively
$\varepsilon_{\psi}$ and $\psi^-(\mathbf{k})$. This allows for filling in all coefficients of the third-order 
equation \eqref{eq:SCMF4},
whose roots are the renormalized EI bands. Practically, the roots are found as the eigenvalues of a 3 $\times$ 3 Hermitean matrix, as further detailed in Sec.~\ref{s:T}. These are in turn plugged into
\eqref{eq:SCMF2} and \eqref{eq:SCMF3}, leading to the evaluation of $\phi$ through equation \eqref{eq:SCMF1}.
Finally, the estimate of $\Delta_{\mathbf{\pm w}}(\mathbf{k})$ is updated through \eqref{eq:SCMF5}. This computational cycle is iterated 
until convergence is reached.

\subsection{Band structure and gap function}\label{s:bandstructure}

\begin{figure}[t]
  \includegraphics[width=0.46\textwidth]{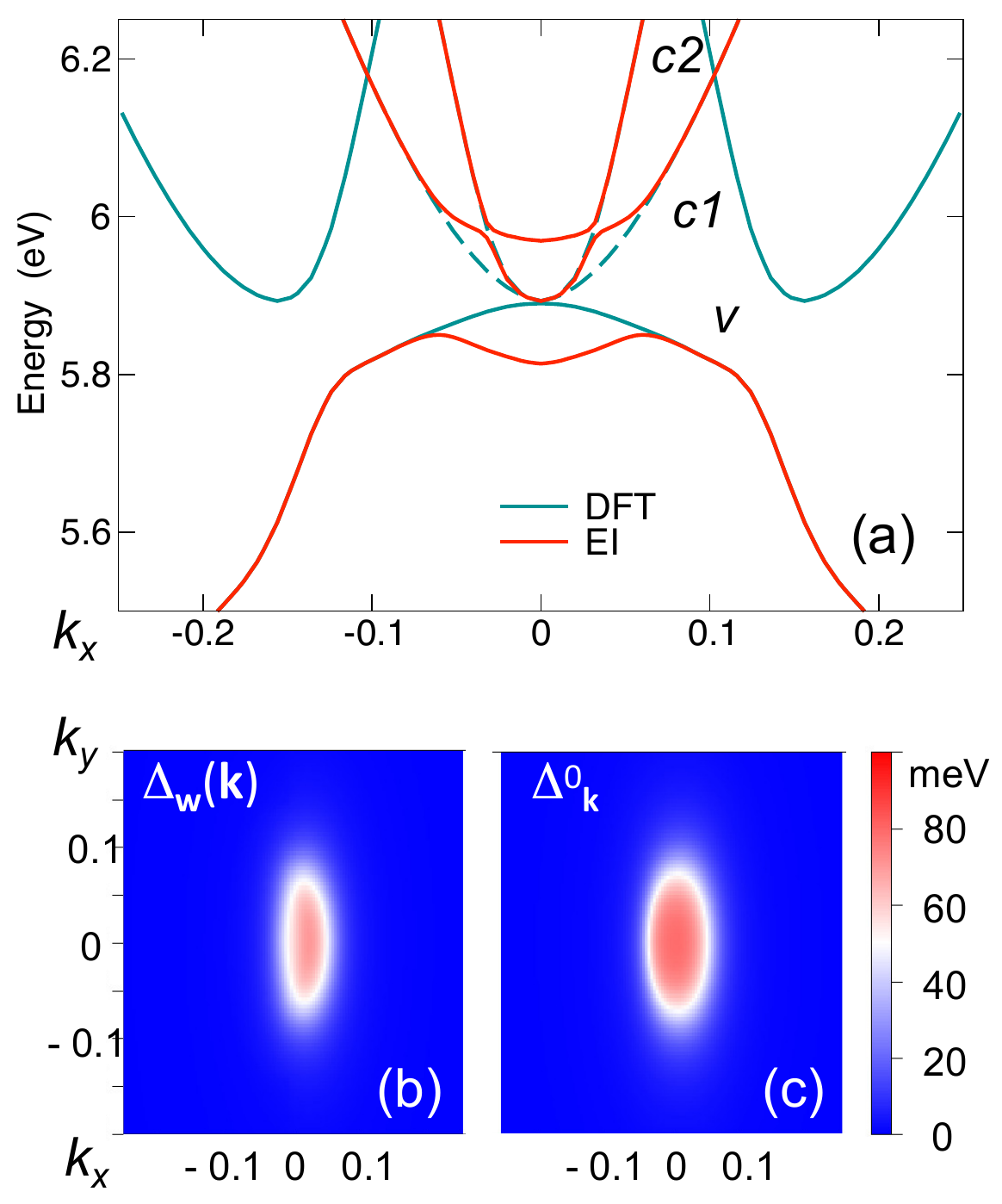} 
\caption{Excitonic insulator after accounting for spin and valley degrees of freedom. (a) Band structure of the EI ground state (solid red curves). The solid blue curves are DFT energy bands for the normal phase (the dashed blue curves are replicas folded at $\Gamma$ for the sake of comparison).  
EI bands are labelled $v$, $c1$, $c2$, in order of increasing energy.
We set the polarizability to
$\alpha_{\text{2D}}=45$ \AA, which provides an indirect gap of 43 meV comparable to experiments. (b) Contour plot of gap function $\Delta_{\mathbf{w}}(\mathbf{k})$, resolved for exciton momentum $\mathbf{w}$. (c) Contour plot of gap function $\Delta_{\mathbf{k}}^0$ within the two-band model.
}\label{Fig_EI_bands}
\end{figure}

Figure \ref{Fig_EI_bands}(a) compares the band structures of the excitonic and normal insulators along the $\Gamma$X cut of the Brillouin zone (solid red and blue curves, respectively). For the sake of convenience, replicas of DFT conduction bands are folded to $\Gamma$ (blue dashed curves), as the Brillouin zone shrinks from $[-\pi/a,\pi/a]$ to $[-w/2,w/2]$, given that condensed
excitons of momentum $\mathbf{\pm w}$ break 
the crystal periodicity.
An indirect gap opens between the bottom of the lowest $c1$ band at zone center and the $v$ band at $\left|k_x\right|\approx 0.07 (2\pi)/a$, as valence states at $\Gamma$ are pushed down by the condensation energy. Similarly, the upper $c2$ band is pushed up. The $c1$ band bottom is reminescent of the DFT band edge, with strong deviations arising around $k_x=\pm 0.05 (2\pi)/a$, as  $c1$ and $c2$ bands anticross. All EI bands are two-fold degenerate.

Importantly, the EI band structure is now symmetric under the $\mathbf{k}\rightarrow \mathbf{-k}$ inversion, in contrast with the two-band model of Fig.~\ref{Fig_EI_condensate}(a). This symmetry follows for the inclusion of the two valley components of the gap function, $\Delta_{\mathbf{\pm w}}(\mathbf{k})$, which mutually interact through the system of equations \eqref{eq:SCMF1}--\eqref{eq:SCMF5}. Consequently, the gap function in a single valley [Fig.~\ref{Fig_EI_bands}(b)] is distorted with respect to its two-band-model counterpart, which is much more  symmetric [Fig.~\ref{Fig_EI_bands}(c)].

\begin{figure}[t]
 \includegraphics[width=0.45\textwidth]{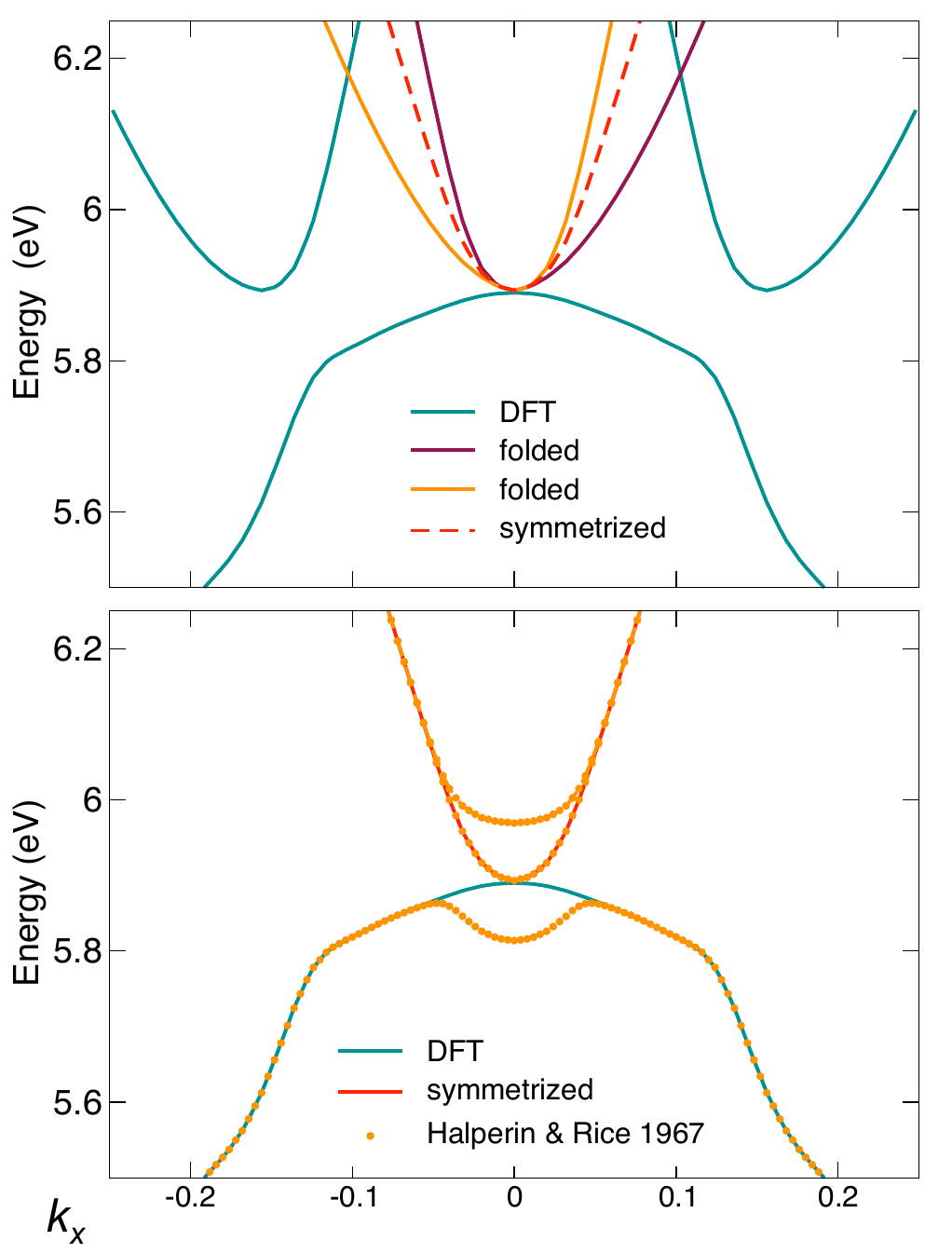} 
\caption{Excitonic insulator band structure for harmonic conduction band edges, according to Halperin and Rice.\cite{Halperin1968} (a) DFT energy bands (solid blue curves). The solid brown and orange curves are replicas folded at $\Gamma$. The red dashed curve is the symmetrized $c$ band, $\varepsilon_c^{\text{sym}}(\mathbf{k+w})$, folded at $\Gamma$. (b) EI band structure (orange dots).   
EI bands    are obtained by setting the polarizability to
$\alpha_{\text{2D}}=45$ \AA, which provides an indirect gap of 43 meV comparable to experiments.}\label{Fig_HalperinRice}
\end{figure}

In order to rationalize the EI band structure, it is useful
to compare with the simple solution by Halperin and Rice (Sec.~13 of Ref.~\onlinecite{Halperin1968}).
As Halperin and Rice deal with symmetric $c$ band edges, 
we symmetrize the $c$ bands as
$\varepsilon_c^{\text{sym}}(\mathbf{k+w}) = \varepsilon_c^{\text{sym}}(\mathbf{k-w})
= \left[ \varepsilon_c(\mathbf{k+w})+ \varepsilon_c(\mathbf{k-w})\right]/2$.
This symmetrized band, folded at $\Gamma$, is shown as a red dashed curve in Fig.~\ref{Fig_HalperinRice}(a).
This construction provides the band bottom with harmonic shape, 
i.e.,
$\varepsilon_c^{\text{sym}}(\mathbf{k+w}) = \varepsilon_c^{\text{sym}}(\mathbf{-k+w})$.
It follows that
$\Delta_{\mathbf{w}}^{\text{sym}}(\mathbf{k})=\Delta_{\mathbf{-w}}^{\text{sym}}(\mathbf{k})=\Delta_{\mathbf{w}}^{\text{sym}}(\mathbf{-k})$, as well as that one root of equation \eqref{eq:SCMF4} is
the noninteracting band, ${\cal{E}}_{c1}^{\text{sym}}(\mathbf{k})=\varepsilon_c^{\text{sym}}(\mathbf{k+w})$, whereas the other two
roots are the $v$ and $c$ bands of  
the two-band model of Section \ref{s:EI_primer}, 
${\cal{E}}_{v,c2}^{\text{sym}}(\mathbf{k})=
\left[\varepsilon_c^{\text{sym}}(\mathbf{k+w})+\varepsilon_v(\mathbf{k})\right]/2 \mp E_{\mathbf{k}}$,
with the replacement 
$\Delta^0_{\mathbf{k}}\rightarrow \sqrt{2}\, \Delta_{\mathbf{k}}^{\text{sym}}$. The resulting EI band structure, which is plotted in Fig.~\ref{Fig_HalperinRice}(b),
is consistent with several features of Fig.~\ref{Fig_EI_bands}(a). 

This leads us to a transparent physical picture of the bands of the EI, which are the energies of quasiparticles (electrons and holes) travelling freely through the crystal. The quasiparticles either originate from the ionization of excitons in the condensate
(bands $v$ and $c2$), or remain unaffected by condensation (band $c1$).  
This behavior may be easily understood in the Halperin and Rice model, since a possible realization of the EI ground state is obtained by condensing excitons in one valley only, say $\mathbf{w}$. Such configuration is degenerate with the state with excitons condensing in both valleys $\mathbf{w}$ and $\mathbf{-w}$.\cite{Halperin1968} Focusing on the former ground state realization, the energy necessary to add an electron in valley  $\mathbf{w}$ is increased by the
energy cost for ionizing the $e$-$h$ pair---the binding energy of the condensate. This is responsible for the repulsion of $v$ and $c2$ bands. On the other hand,  
the addition energy for valley $\mathbf{-w}$ experiences no $e$-$h$ attraction and hence equals the noninteracting value $c1$.     

\subsection{Relation to previous mean-field approaches}

The method illustrated above departs from previous mean-field treatments\cite{Jia2022,Kwan2021,Wang2023,ParraMartinez2025} of the EI phase in monolayer WTe$_2$ in regard to two critical issues. 

Previous literature\cite{Jia2022,Kwan2021,Wang2023,ParraMartinez2025} skipped the one-exciton problem and tackled directly the self-consistent solution of the many-body system. There was no assurance that, at the onset of the EI phase, the many-body  
problem would reduce to the solution of the BSE, as expected.\cite{Kohn1967b}
In contrast, here we defer the mean-field calculation of the EI ground state until we analyze from first principles the exciton properties. 
This provides us with the
physical understanding of the state responsible for the instability, and in turn allows us to explicitly write the exciton wave function. This we accomplish within the envelope function approximation, by exploiting the screw-axis symmetry to disclose the spin-triplet nature of the exciton, previously overlooked. Then, we are able to embody the correct exchange symmetry in the macroscopic wave function, through the geometrical factor $\mathbf{M(n)}$. Remarkably, the exchange interaction has giant magnitude, due to the anticrossing of $c$ and $v$ bands caused by SOC. This effect alone explains the absence of CDW order. In contrast, previous works invoked the residual interactions affecting the exciton condensate.\cite{Kwan2021,Wang2023,ParraMartinez2025} Furthermore, both the orbital content of Bloch states and the form of SOC previously used\cite{Jia2022,Kwan2021,Wang2023,ParraMartinez2025} are inconsistent with our first-principles evidence (Sec.~\ref{s:SO}).  

Second, previous works\cite{Jia2022,Kwan2021,Wang2023,ParraMartinez2025} solved a {\it single} gap equation for {\it one} macroscopic wave function, resolved in $\mathbf{k}$ space. Here we
deal with {\it two} independent quantities, $\phi^-_{\mathbf{w}}(\mathbf{k})$ and $\phi^-_{\mathbf{-w}}(\mathbf{k})$, and hence two gap functions [the two flavors of equation \eqref{eq:SCMF5}]. The one-equation approach was motivated in Ref.~\onlinecite{Kwan2021} by the seminal solution\cite{Halperin1968} of Halperin and Rice, who reduced the problem for two $c$ valleys and one $v$ band to the excitonic renormalization of two bands only, the third one acting as a noninteracting spectator. As shown in Subsec.~\ref{s:bandstructure}, this simplification is not viable in monolayer WTe$_2$, due to the strong anharmonicity of $c$ band edges, which leads to the renormalization of {\it all} bands. In our treatment, the coupling between the two gap equations \eqref{eq:SCMF5} is indirect, and proceeds through the mutual interaction between $\phi^-_{\mathbf{w}}(\mathbf{k})$ and $\phi^-_{\mathbf{-w}}(\mathbf{k})$, which is established by solving the Green function equations of motion (Sec.~\ref{s:method} and App.~\ref{a:multi}). Such machinery allows us to regain the expected\cite{Kohn1967b} physical behavior at the onset of the EI phase, as it follows.

For infinitesimal values $\eta$ of the gap function, $\Delta(\mathbf{k})\sim \eta$, we expect the condensate wave function to match the exciton state, $\phi(\mathbf{k})\sim \eta \,\psi(\mathbf{k})$, and the gap equation to turn into the BSE for the softening exciton [i.e., the excitation energy of $\psi(\mathbf{k})$ vanishes].\cite{Kohn1967b} This is seen at once for the two-band model, as the gap equation \eqref{eq:eqgap} simplifies, with  
$E_{\mathbf{k}} \approx 
\left|\varepsilon_c(\mathbf{k+w})-\varepsilon_v(\mathbf{k})\right|/2$ at first order in $\eta$. For the two gap equations
\eqref{eq:SCMF5} of the full theory, recall the form \eqref{eq:phi_final}
of the macroscopic wave function,
\begin{displaymath}
\left[\phi^-_{\mathbf{\pm w}}(\mathbf{k})\right]^* = 
\frac{\Delta_{\mathbf{\pm w}}(\mathbf{k})\left[\varepsilon_c(\mathbf{k\mp w}) - {\cal{E}}_v(\mathbf{k}) \right]}
{\left[ {\cal{E}}_{c1}(\mathbf{k})-{\cal{E}}_v(\mathbf{k})  \right]
\left[  {\cal{E}}_{c2}(\mathbf{k})-{\cal{E}}_v(\mathbf{k})     \right]
},
\end{displaymath}
which entangles the two valleys together. 
Now observe that, at the onset of the EI phase, ${\cal{E}}_{v}(\mathbf{k})\approx \varepsilon_v(\mathbf{k})$
and ${\cal{E}}_{c1}(\mathbf{k})\approx \varepsilon_c(\mathbf{k - w})$, 
${\cal{E}}_{c2}(\mathbf{k})\approx \varepsilon_c(\mathbf{k + w})$ (or vice versa). In such limit, the combination of \eqref{eq:SCMF5} and \eqref{eq:phi_final} provides:
\begin{equation}
\phi^-_{\mathbf{\pm w}}(\mathbf{k})=\sum_{\mathbf{k'}}W(\mathbf{k-k'})\,\phi^-_{\mathbf{\pm w}}(\mathbf{k'}),
\label{eq:BCSlimit}
\end{equation}
with 
\begin{equation}
\left[\phi^-_{\mathbf{\pm w}}(\mathbf{k})\right]^*\approx 
\frac{\Delta_{\mathbf{\pm w}}(\mathbf{k})}
{\varepsilon_c(\mathbf{k\pm w}) - \varepsilon_v(\mathbf{k}) }.
\end{equation}
As anticipated, equation \eqref{eq:BCSlimit} is now the disantangled BSE for the softening exciton, having either momentum $\mathbf{w}$ or $\mathbf{-w}$. 
In contrast, the implementation of a single gap equation in the presence of two valleys\cite{Jia2022,Kwan2021,Wang2023,ParraMartinez2025} necessarily leads to momentum contamination, as excitons of both momenta $\mathbf{w}$ and $\mathbf{-w}$ mix [the kernel $W$ in \eqref{eq:BCSlimit} is supposed not to scatter $e$-$h$ pairs of different total momenta]. This artificially breaks the translational symmetry of the normal phase.

\section{Effects of temperature and doping}\label{s:T}

In this section we account for the effects of temperature and doping, by means of introducing a one-body, self-consistent mean-field Hamiltonian, $\hat{H}_{\text{EI}}$. The effective operator $\hat{H}_{\text{EI}}$ acts on the free charge carriers (quasiparticles) populating the EI energy bands, which are reconstructed by $e$-$h$ attraction. This approach is fully equivalent to the formulation based on Green function formalism (Sec.~\ref{s:method} and App.~\ref{a:multi}), but easier to implement numerically.   

It is easy to check that the mean-field Hamiltonian takes the form
\begin{eqnarray}\label{eq:HMF}
&&\hat{H}_{\text{EI}}\quad=\quad\sum_{\mathbf{k},\zeta}\Bigg[\varepsilon_c(\mathbf{k+w})\,
\hat{c}^+_{\mathbf{k+w},\zeta}\hat{c}_{\mathbf{k+w},\zeta} \quad + \nonumber \\
&& \varepsilon_c(\mathbf{k-w})\,
\hat{c}^+_{\mathbf{k-w},\zeta}\hat{c}_{\mathbf{k-w},\zeta}
\quad+\quad \varepsilon_v(\mathbf{k})\,
\hat{v}^+_{\mathbf{k},\zeta}\hat{v}_{\mathbf{k},\zeta}\Bigg]\nonumber\\
&&+\quad \sum_{\mathbf{k},\zeta\zeta'}\Bigg[\Delta^*_{\mathbf{w}}(\mathbf{k})
\,\left[\mathbf{M(n_{w})}\right]_{\zeta\zeta'}\,\hat{c}^+_{\mathbf{k+w},\zeta}\hat{v}_{\mathbf{k},\zeta'}
 \quad +\nonumber \\
&&\Delta^*_{\mathbf{-w}}(\mathbf{k})
\,\left[\mathbf{M(n_{-w})}\right]_{\zeta\zeta'}\,\hat{c}^+_{\mathbf{k-w},\zeta}
\hat{v}_{\mathbf{k},\zeta'}\Bigg] \quad +\quad \text{h.c.}
\end{eqnarray}
As the EI ground state energy does not depend on $\mathbf{n_{\pm w}}$,
for the sake of convenience we fix $\mathbf{n_{w}}=-\mathbf{n_{-w}}\equiv(0,0,1)$ in the following. 
This choice is especially useful for practical calculation, since it decouples the two screw axis symmetry values, $\zeta=\pm i$.
Furthermore, for definiteness we choose the gauge $\theta_{\mathbf{-w}}=-\theta_{\mathbf{w}}$,
which makes the ground state invariant under time reversal.
It follows that, for given $\mathbf{k}$ and $\zeta$ (say $\zeta=+i$), the mean-field Hamiltonian reduces to a 3 $\times$ 3 Hermitean matrix,
\begin{equation}\label{eq:H_MF}
\begin{bmatrix}
    \varepsilon_c(\mathbf{k+w}) & 0 & \Delta^*_{\mathbf{w}}(\mathbf{k}) \\
    0 & \varepsilon_c(\mathbf{k-w}) & - \Delta^*_{\mathbf{-w}}(\mathbf{k}) \\
    \Delta_{\mathbf{w}}(\mathbf{k}) &  - \Delta_{\mathbf{-w}}(\mathbf{k}) & \varepsilon_v(\mathbf{k}) 
\end{bmatrix},
\end{equation}
with the gap function,
\begin{equation}\label{eq:gapsimple}
\Delta_{\mathbf{w}}(\mathbf{k})=\sum_{\mathbf{k'}}W(\mathbf{k-k'})\ll 
\hat{c}^+_{\mathbf{k'+w},i}\hat{v}_{\mathbf{k'},i}
\gg,
\end{equation}
obeying the constraint $\Delta_{\mathbf{-w}}(\mathbf{k})=\Delta^*_{\mathbf{w}}(\mathbf{-k})$.

We deal with the double quantum and termal average, symbolized by $\ll \ldots \gg$ in \eqref{eq:gapsimple}, as it follows.\cite{DAlessio2026} The eigenvectors and eigenvalues of \eqref{eq:H_MF} are respectively the quasiparticle (Bogoliubov) operators, $\hat{\gamma}^{\dagger}_{\alpha,i}(\mathbf{k})$, that create an electron in the reconstructed bands $\alpha=v$, $c1$, $c2$ of the EI, and the EI band energies, ${\cal E}_{\alpha}(\mathbf{k})$. 
The operators $\hat{\gamma}^{\dagger}$ are obtained through a unitary transformation $U(\mathbf{k})$ of the original basis $\hat{a}_j^{\dagger}(\mathbf{k})$ [with $\hat{a}_1^{\dagger}= \hat{c}^+_{\mathbf{k+w},i}$, $\hat{a}_2^{\dagger}= \hat{c}^+_{\mathbf{k-w},i}$,
$\hat{a}_3^{\dagger}= \hat{v}^+_{\mathbf{k},i}$],
\begin{equation}
   \hat{\gamma}^{\dagger}_{\alpha,i}(\mathbf{k}) = \sum_{j=1}^3 U_{\alpha j}(\mathbf{k})\, \hat{a}_j^{\dagger}(\mathbf{k}),
\end{equation}
the coefficients $U_{\alpha j}(\mathbf{k})$ being computed by means of diagonalizing
\eqref{eq:H_MF} through a standard linear algebra routine.
Within this language, the  undoped EI ground state reads as 
\begin{equation}
\left|\Psi_{\text{EI}}\right>=\prod_{\mathbf{k},\zeta}\hat{\gamma}^{\dagger}_{v,\zeta}(\mathbf{k})\left|\text{vac}\right>.
\label{eq:Slater}
\end{equation}
The gap function $\Delta$ is evaluated through \eqref{eq:gapsimple} by inverting the $U$ rotation,
\begin{eqnarray}
&&\ll \hat{c}^+_{\mathbf{k+w},i}\hat{v}_{\mathbf{k},i}\gg  \quad\equiv\quad   \ll  \hat{a}_1^{\dagger}
\hat{a}_3 \gg \quad =\nonumber \\ 
&& \sum_{\alpha\alpha'}U^*_{\alpha 1}(\mathbf{k})U_{\alpha'3}(\mathbf{k})\ll \hat{\gamma}^{\dagger}_{\alpha,i}(\mathbf{k})\hat{\gamma}_{\alpha',i}(\mathbf{k})\gg.
\end{eqnarray}\label{eq:gapT}
Eventually, the quantum statistical average is assessed through the obvious ansatz
\begin{equation}\label{eq:inverted}
    \ll \hat{\gamma}^{\dagger}_{\alpha,i}(\mathbf{k})\hat{\gamma}_{\alpha',i}(\mathbf{k})\gg
    \quad = \quad \delta_{\alpha\alpha'}\,f[ {\cal{E}}_{\alpha}(\mathbf{k})].
\end{equation}
Here $f({\cal{E}})= 1/\left\{1+\exp[\beta ({\cal{E}}-\mu)]\right\}$ is the Fermi distribution function, $\beta=1/k_BT$, $k_B$ is the Boltzmann constant, $T$ the temperature, and $\mu$ the chemical potential. 
Equation \eqref{eq:inverted} states that the EI quasiparticles are noninteracting electrons occupying the renormalized energy bands, ${\cal{E}}_{\alpha}(\mathbf{k})$, at thermal equilibrium. 

The band occupancy is fixed by the value of the chemical potential, $\mu$, which must be determined through an additional condition. This is given by the total charge balance at thermodynamic equilibrium. The areal density of the total charge,
$n_g$, is typically of the order of $10^{12}$ cm$^{-2}$ and is experimentally controlled through electrostatic gating.\cite{Sun2022} The charge balance is
\begin{equation}\label{eq:mu}
n_g = \int_{-\infty}^{\infty}\!\!\!d\omega\left\{\,\,{\cal N}_c(\omega)f(\omega)-{\cal N }_v(\omega)\left[1-f(\omega)\right]\,\,\right\}.
\end{equation}
Here ${\cal N}_c$ and ${\cal N}_v$ are the density of states of the renormalized $c$ and $v$ bands, respectively,
\begin{equation}\label{eq:Nc}
    {\cal N}_c(\omega) = \frac{2}{\cal A}\sum_{\mathbf{k}} \left[ \,\delta(\omega-{\cal E}_{c1}(\mathbf{k})) \; + \; \delta(\omega-{\cal E}_{c2}(\mathbf{k})) \, \right]
\end{equation}
and
\begin{equation}\label{eq:Nv}
    {\cal N}_v(\omega) = \frac{2}{\cal A}\sum_{\mathbf{k}} \delta(\omega-{\cal E}_{v}(\mathbf{k})),  
\end{equation}
with ${\cal A}$ being the monolayer area. Numerically, the densities \eqref{eq:Nc} and \eqref{eq:Nv} are assessed as sums over Gaussians. Equation \eqref{eq:mu}, for given external charge $n_g$, is an implicit definiton of $\mu$, which is evaluated iteratively, as an additional step of the self-consistent cycle described in 
Sec.~\ref{s:EI_multi}, after the computation of roots ${\cal E}$. 

In principle, also the screened potential $W$ should be evaluated iteratively, 
as the screening behaviour widely changes in the presence of free charge carriers.\cite{Kozlov1965}
This task,
which uses at each step of the self-consistent cycle $\mu$ as an input,
adds significant complexity and is beyond the scope of our work. In fact, in the experimentally determined phase diagram,\cite{Sun2022,Delgado2026} the EI phase corresponds to a small doping region with insulating behaviour. Therefore, in the calculation of $\mu(T,n_g)$ reported in Fig.~3(a) of the Letter\cite{short2026} we treat $W$ as a long-ranged interaction throughout the self-consistent cycle. 

\begin{figure}[t]
 \includegraphics[width=0.48\textwidth]{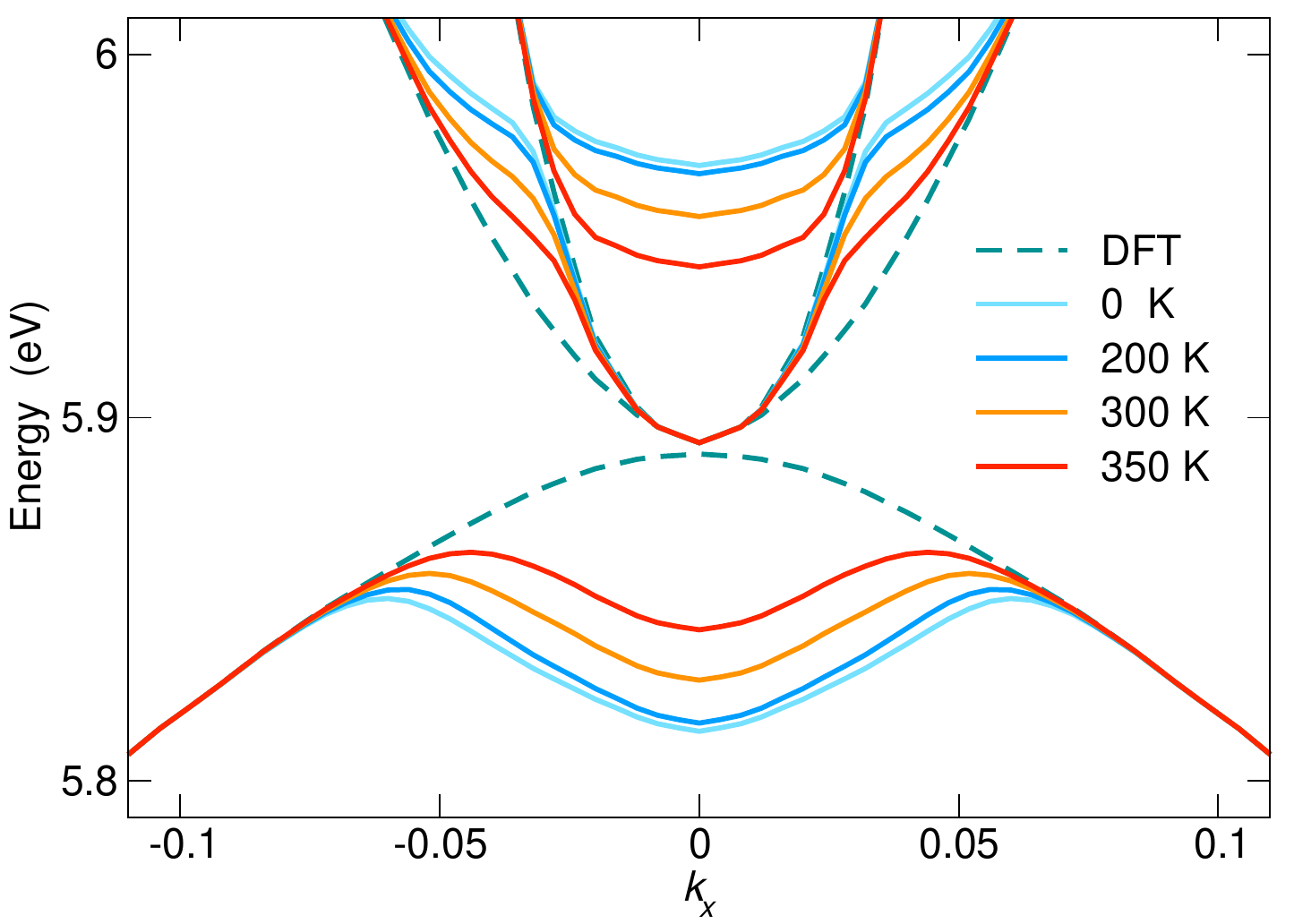} 
\caption{Temperature dependence of the EI band structure. The EI critical temperature is between 350 and 400 K. The dashed curves are DFT energy bands ($c$ bands are folded at $\Gamma$).     
EI bands are obtained by setting the polarizability to
$\alpha_{\text{2D}}=45$ \AA, which provides an indirect gap of 43 meV comparable to experiments.}\label{Fig_EI_vs_T}
\end{figure}

Figure \ref{Fig_EI_vs_T} illustrates the temperature dependence of the 
EI band structure. Here, to compare with the measured\cite{Sun2022} transport gap of $\approx 40$ meV, we set $\alpha_{\text{2D}}=45$ \AA, which provides an indirect gap of 43 meV. Up to $T=200$ K, the band structure (blue solid curves) is hardly sensitive to thermal fluctuations, but then the indirect many-body gap starts decreasing,
as $v$ states at $\Gamma$ quickcly raise in energy with $T$ (solid yellow and red curves correspond to $T=300$ and 350 K, respectively). At the critical temperature, which falls in the range between 350 and 400 K, the condensate melts, due to the thermal, incoherent excitation of $e$-$h$ pairs which do not contribute to \eqref{eq:gapsimple}.    
 
\begin{figure*}[t]
  \includegraphics[width=1\textwidth]{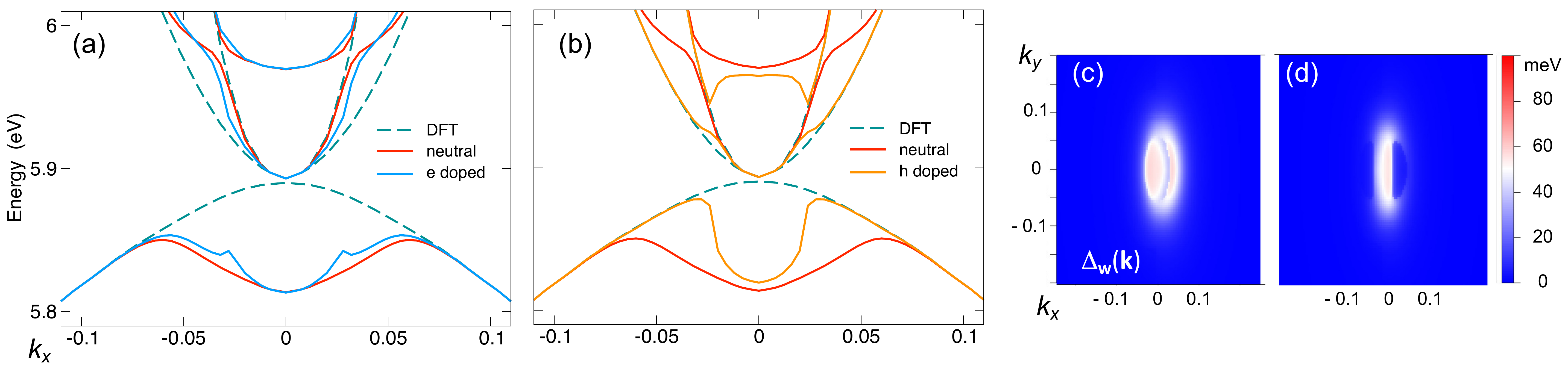} 
\caption{Doped EI. (a) Band structure for electron doping, $n_g=5\times 10^{12}$ cm$^{-2}$ (solid blue curve). The solid red curve is the undoped EI and the dashed curves are DFT energy bands ($c$ bands are folded at $\Gamma$).      
  (b) Band structure for hole doping, $n_g=-5\times 10^{12}$ cm$^{-2}$ (solid orange curve).
(c) Contour plot of gap function $\Delta_{\mathbf{w}}(\mathbf{k})$, resolved for exciton momentum $\mathbf{w}$, for electron doping, $n_g=5\times 10^{12}$ cm$^{-2}$. (d) Contour plot of gap function for hole doping, $n_g=-5\times 10^{12}$ cm$^{-2}$. 
}\label{Fig_doping}
\end{figure*}

The zero-temperature doping behaviour of the EI is illustrated in Fig.~\ref{Fig_doping} for electron [Fig.~\ref{Fig_doping}(a) and (c)] and hole [Fig.~\ref{Fig_doping}(b) and (d)] doping. As electrons (holes) are injected into the monolayer,  they fill in the $c$ valley bottom ($v$ band top), in the absence of excitonic effects. In the presence of exciton condensation, the states filled with the doped charge are removed from the condensate, as an effect of Fermi statistics (Pauli blockade). This behavior is most clearly seen in the contour map of the gap function 
$\Delta_{\mathbf{w}}(\mathbf{k})$ for electron doping [Fig.~\ref{Fig_doping}(c)], which exhibits a nodal line corresponding to the Fermi surface arc of the partially filled noninteracting $c$ band. Since the condensate population is suppressed by doping, the condensation energy decreases and the many-body gap shrinks, as seen in Figs.~\ref{Fig_doping}(a) and (b). The most significant changes of the EI band structure with respect to charge neutrality [solid red curves in Figs.~\ref{Fig_doping}(a) and (b)] occur for those $\mathbf{k}$ states filled with the injected charge.

\section{Possibility of a spin density wave}\label{s:SSB}

According to the self-consistent theory within the envelope function approximation, the ground state energy does not depend on the relative orientation of the spins of the two condensate components, $\mathbf{n_{\pm w}}$ (Appendix \ref{a:multi}). Therefore, the theory does not predict whether the broken translational symmetry is associated with spin order, as we show below. 

We extend---in an obvious way---the results of Sec.~\ref{s:EI_NatPhys} for one valley to the general case. The spatial density 
of the spin projected along the $\ell$ axis, $\varrho_{\sigma_{\ell}}(\mathbf{r})$, with $\ell = x,y,z$, is:  
\begin{eqnarray}
&& \varrho_{\sigma_{\ell}}(\mathbf{r}) \quad = \quad 
\left<\Psi_{\text{EI}}\right| \hat{\varrho}_{\sigma_{\ell}}(\mathbf{r}) \left|\Psi_{\text{EI}}\right>
\quad \cong
\nonumber \\
&&=\quad 2 \,\sum_{s_z,s_z'} \text{Re}\!\left\{ \phi^-(\mathbf{r},s_z;\mathbf{r},s_z')
\left[\boldsymbol{\sigma}_{\ell}\right]_{s_z',s_z}\right\}.
\label{eq:rho_sz_EI}
\end{eqnarray}
Here $\phi^-$ is the {\it total} macroscopic wave function resolved in real and spin space, and we neglect small $cc$ and $vv$
intraband contributions to $\varrho_{\sigma_{\ell}}$, while keeping
interband terms $cv$ only. The neglected $cc$ terms give rise to density waves modulations of momentum $\mathbf{\pm 2w}$, which are of second order in $\phi^-$. The wave function $\phi^-$ 
is the sum of two
independent valley contributions,
\begin{equation}\label{eq:totalmacrowf}
\phi^-(\mathbf{r},s_z;\mathbf{r},s_z')=\phi_{\mathbf{w}}^-(\mathbf{r},s_z;\mathbf{r},s_z')
+ \phi_{\mathbf{-w}}^-(\mathbf{r},s_z;\mathbf{r},s_z'),
\end{equation}
with the valley component,
\begin{eqnarray}\label{eq:macrospacespin}
&&  \phi_{\mathbf{\pm w}}^-(\mathbf{r},s_z;\mathbf{r},s_z')
   = 
e^{-i\theta_{\mathbf{\pm w}}}
\sum_{\zeta,\zeta'}\;[\mathbf{M(n_{\pm w})}]_{\zeta'\zeta}\;
 \quad \times \nonumber \\
&& 
\sum_{\mathbf{k}}  
\left|\phi^{-}_{\mathbf{\pm w}}(\mathbf{k})\right|\,
\varphi_{c,\mathbf{k\pm w},\zeta}(\mathbf{r},s_z)\,
\varphi^*_{v,\mathbf{k},\zeta'}(\mathbf{r},s_z'),
\end{eqnarray}
being the natural generalization of the expression \eqref{eq:macro_single}.
From \eqref{eq:rho_sz_EI}, \eqref{eq:totalmacrowf}, and \eqref{eq:macrospacespin}, one obtains that 
the spin density is
\begin{eqnarray}\label{eq:totspindens}
&& \left[ \varrho_{\sigma_{x}}(\mathbf{r})\,,\, \varrho_{\sigma_{y}}(\mathbf{r})\,,\,
\varrho_{\sigma_{z}}(\mathbf{r}) \right] \; = \;
 -2\sqrt{2} \, \cos{(\mathbf{w\cdot r} -\theta_{\mathbf{w}})}\nonumber \\
&& \times \quad \left[ (\mathbf{n_w})_z {\cal F}_x(\mathbf{r})\,, \,(\mathbf{n_w})_y {\cal F}_y(\mathbf{r}) \,, \,(\mathbf{n_w})_x {\cal F}_z(\mathbf{r}) \right]\nonumber \\
&&  -\quad 2\sqrt{2} \, \cos{(\mathbf{w\cdot r} +\theta_{\mathbf{-w}})}\quad\times\nonumber \\
&& \left[ (\mathbf{n_{-w}})_z {\cal F}_x(\mathbf{r})\,, \,(\mathbf{n_{-w}})_y {\cal F}_y(\mathbf{r}) \,, \,(\mathbf{n_{-w}})_x {\cal F}_z(\mathbf{r}) \right]
.
\end{eqnarray}
Here the functions ${\cal F}_{\ell}(\mathbf{r})$ are derived from
\eqref{eq:F_x}, \eqref{eq:F_y}, \eqref{eq:F_z} by means of replacing
the sublattice contact exciton wave functions,
$\left|F_{\text{W}}\right|$ and $\left|F_{\text{Te}}\right|$, with those appropriate for the condensate,
${\cal F}_{\text{W}}$ and ${\cal F}_{\text{Te}}$, according to
\begin{equation}
{\cal F}_{\text{Te}} =  
\sum_{\mathbf{k}}\left|\phi^-_{\mathbf{w}}(\mathbf{k})\right|\,\bar{u}(\mathbf{k})\,
\bar{v}(\mathbf{k+w})
\label{eq:calF_Te}
\end{equation}
and 
\begin{equation}
{\cal F}_{\text{W}} = 
\sum_{\mathbf{k}}\left|\phi_{\mathbf{w}}^-(\mathbf{k})\right|\,\bar{u}(\mathbf{k+w})\,
\bar{v}(\mathbf{k})
\label{eq:calF_W}.
\end{equation}
Since the system is centrosymmetric, one has that 
$\bar{u}(\mathbf{k})$ and $\bar{v}(\mathbf{k})$ are even in $\mathbf{k}$, and
$\left|\phi_{\mathbf{w}}^-(\mathbf{k})\right|=\left|\phi_{\mathbf{-w}}^-(\mathbf{-k})\right|$. Therefore, 
${\cal F}_{\text{W}}$ and ${\cal F}_{\text{Te}}$ are independent from the valley index.

As obvious from \eqref{eq:totspindens}, the total spin density $\varrho_{\sigma_{\ell}}(\mathbf{r})$ may take any value, depending on the gauges $\theta_{\mathbf{\pm w}}$ 
and spin orientations $\mathbf{n_{\pm w}}$, whose choices are all equivalent in terms of energy. In particular,
for the time-reversal invariant ground state (Appendix \ref{a:TRS}), the spins in the two valleys are antiparallel, $\mathbf{n_{w}}=-\mathbf{n_{-w}}$, and $\theta_{\mathbf{w}}=-\theta_{\mathbf{-w}}$, hence there is no SDW. This results from the destructive interference between
the two condensate components. Conversely, for complete spin alignement,
$\mathbf{n_{w}}=\mathbf{n_{-w}}$, the interference is fully constructive, and the SDW attains the maximum amplitude.

Therefore, it takes additional arguments to assess whether the EI exhibit a spin modulation.
One obvious approach\cite{Ando2006,Kwan2021} is to evaluate the effect of the small, residual terms of Coulomb interaction listed in Appendix \ref{a:V}, which are not included in the kernels of Bethe-Salpeter and gap equations within the envelope function approximation. By treating such terms as first-order corrections to the EI ground state energy, one easily finds that the only non vanishing contribution comes from the operator $\hat{W'}$, which favors the parallel alignment of the exciton spin in the two valleys,\cite{Kwan2021} i.e., the SDW [see equation \eqref{eq:Jinter}].
This exchange term, $J_{\text{inter}}$, has the same structure as the exchange integral discussed in Sec.~\ref{sec:validation}, but is screened.
For the polarizability value used to match the measured transport gap, $J_{\text{inter}}\sim$ 0.8 meV. This corresponds to the temperature scale of $T\sim$ 10 K for the putative SDW. 

The tendency to align the spins of the excitons in the two valleys is counteracted by exciton-exciton correlations, which become especially relevant at low exciton 
density.\cite{Brinkman1973a} These correlations, which are responsible for the binding of biexcitons, are absent at the mean-field level. A hint at the possible correction of our theory comes by projecting the EI ground state wave function in real space, after resolving the valley index:
\begin{eqnarray} 
   && \left<0\right|\hat{\psi}^{\dagger}_v(\mathbf{r}_{\text{h1}},s_{z\text{h1}})\,
    \hat{\psi}_{c,\mathbf{w}}(\mathbf{r}_{\text{e1}},s_{z\text{e1}})\,
    \hat{\psi}^{\dagger}_v(\mathbf{r}_{\text{h2}},s_{z\text{h2}})\,
    \hat{\psi}_{c,\mathbf{w}}(\mathbf{r}_{\text{e2}},s_{z\text{e2}}) 
    \nonumber \\
    &&\times \quad \ldots
    \hat{\psi}^{\dagger}_v(\mathbf{r}_{\text{h}N/2},s_{z\text{h}N/2})\,
    \hat{\psi}_{c,\mathbf{w}}(\mathbf{r}_{\text{e}N/2},s_{z\text{e}N/2})\quad\times\nonumber\\
    &&  \hat{\psi}^{\dagger}_v(\mathbf{r}_{\text{h}N/2+1},s_{z\text{h}N/2+1})\, 
    \hat{\psi}_{c,\mathbf{-w}}(\mathbf{r}_{\text{e}N/2+1},s_{z\text{e}N/2+1})\ldots\quad \times
    \nonumber \\
    && \hat{\psi}^{\dagger}_v(\mathbf{r}_{\text{h}N},s_{z\text{h}N})\,
    \hat{\psi}_{c,\mathbf{-w}}(\mathbf{r}_{\text{e}N},s_{z\text{e}N})\,
    \left|\Psi_{\text{EI}}\right>\quad =\nonumber \\
    && \tilde{C} \,{\cal{A}}\;\tilde{\phi}_{\mathbf{w}}(\mathbf{r}_{\text{e1}},s_{z\text{e1}};\mathbf{r}_{\text{h1}},
    s_{z\text{h1}}) \,
    \tilde{\phi}_{\mathbf{w}}(\mathbf{r}_{\text{e2}},s_{z\text{e2}};\mathbf{r}_{\text{h2}},
    s_{z\text{h2}}) \ldots\quad \times \nonumber \\
    && \tilde{\phi}_{\mathbf{w}}(\mathbf{r}_{\text{e}N/2},s_{z\text{e}N/2};\mathbf{r}_{\text{h}N/2},
    s_{z\text{h}N/2})\quad \times \nonumber \\
    && \tilde{\phi}_{\mathbf{-w}}(\mathbf{r}_{\text{e}N/2+1},s_{z\text{e}N/2+1};\mathbf{r}_{\text{h}N/2+1},
    s_{z\text{h}N/2+1})\ldots \quad \times \nonumber \\
    && \tilde{\phi}_{\mathbf{-w}}(\mathbf{r}_{\text{e}N},s_{z\text{e}N};\mathbf{r}_{\text{h}N},
    s_{z\text{h}N}).
     \label{eq:biexciton}
\end{eqnarray}
Here $\hat{\psi}_{c,\mathbf{\pm w}}$ is the $c$ band Fermi operator for valley $\mathbf{\pm w}$ (only momenta close to valley bottoms are relevant),  $\tilde{C}=2\prod_{\mathbf{k}}u_{\mathbf{k}}$ is a normalization factor, and $\tilde{\phi}_{\mathbf{\pm w}}$ is derived by the formula \eqref{eq:macrospacespin} for
$\phi_{\mathbf{\pm w}}$ by replacing $\left|\phi_{\mathbf{\pm w}}(\mathbf{k})\right|$ with $v_{\mathbf{k}}^{\mathbf{\pm w}}/u_{\mathbf{k}}$. 

The projection \eqref{eq:biexciton} may be regarded as the wave function of a biexciton, made of two excitons condensed in separate valleys, in the limit of uncorrelated motion, i.e., the exciton-exciton binding energy vanishes. Such limit corresponds to the absence of correlation factors in \eqref{eq:biexciton}, which---in a typical variational ansatz---would involve the hole coordinates $\mathbf{r}_{\text{h}i}$ and $\mathbf{r}_{\text{h}j}$ pairwise, with $i=1,\ldots,N/2$ and $j=N/2 +1,\ldots,N$. The rational is that 
holes are more massive then electrons and hence mainly affect the exciton-exciton relative motion.\cite{Brinkman1973b} 
We further elaborate on the biexciton in Sec.~\ref{s:biexciton}.

In order to bind the two excitons together, the part of the wave function that depends on the hole relative coordinate must be nodeless.\cite{Brinkman1973a} Therefore, Fermi exclusion principle requires that the holes of the two excitons have opposite spins when they overlap in space, as enforced by the antisymmetrization operator $\cal{A}$ in \eqref{eq:biexciton}. It follows that the binding of the two excitons is compatible with the time-reversal invariant ground state only (Appendix \ref{a:TRS}), and hence incompatible with the SDW. 

We assess the energy scale that protects the time-reversal invariance of the EI ground state as the biexciton binding energy, $B_{\text{XX}}$. We first estimate   $B_{\text{XX}}$ bulding on previous literature, which focuses on biexcitons whose
consitutent excitons have zero momentum. From quadratic regressions of DFT band edges we estimate the electron and hole effective masses along the cartesian axes,  as $m_{e,x}=0.182$, $m_{e,y}=0.230$, $m_{h,x}=1.26$, $m_{h,y}=0.480$,
in units of the free electron mass.
Since the $c$ band bottom is strongly anisotropic along $k_x$, we evaluated $m_{e,x}$ after symmetrizing the band edge. We then follow Kleinman,\cite{Kleinman1983} who derives $B_{\text{XX}}$ in two dimensions as 
a function of the ratio of the electron to hole (isotropic) masses, $\sigma$. We estimate $\sigma$ 
as a geometrical average, $\sigma=[(m_{e,x}m_{e,y})/(m_{h,x}m_{h,y})]^{1/2}$, after noting that
$B_{\text{XX}}$ depends weakly on the (bulk) anisotropy ratio, as long as the anisotropy exceeds 0.1
and $\sigma<$ 0.5.\cite{Brinkman1973b} From the estimate $\sigma\approx$ 0.26 we obtain 
$B_{\text{XX}}/B_{\text{X}}\approx$ 0.17, with $B_{\text{X}}=$ 111 meV being the exciton binding energy resulting from the polarizability value used to match the measured transport gap; hence $B_{\text{XX}}\approx 19$ meV.

Alternatively, in Section \ref{s:biexciton} we derive $B_{\text{XX}}$ from 
scratch, building on a variational approach that properly includes 
both the finite exciton momentum and the $c$ band edge anharmonicity. In brief,
we infer a lower bound of $B_{\text{XX}}=1.5$ meV, which is significantly
smaller than the former estimate. As detailed in Section \ref{s:biexciton}, we ascribe the discrepancy to the
finite momentum of the exciton constituents, and estimate the true value of $B_{\text{XX}}$
to fall in the range $1.5\, -\,10 $ meV.

The energy scale that protects time-reversal invariance and hence inhibits the SDW formation, $T\ge 20$~K, is at least twice the intervalley exchange energy that favors the SDW, $T\sim 10$~K. We conclude that the translational symmetry of monolayer WTe$_2$ is spontaneously broken by the EI phase in the {\it absence of charge and spin density waves}.  

\section{Biexciton binding}\label{s:biexciton}

The biexcitons studied in the literature are often composed of
excitons that have zero momentum, and whose $e$ and $h$ constituents populate bands with harmonic edges.\cite{Brinkman1973b,Kleinman1983} In monolayer WTe$_2$,
the lowest-energy excitons have finite momenta and the $c$ band edge is strongly anharmonic, which might lead to biexciton binding significantly departing from typical values. Therefore, in this Section we estimate $B_{\text{XX}}$ by building on the knowledge of the exciton wave function, $\psi^-(\mathbf{k})$, as derived in Section \ref{s:BSE} from the solution of the BSE \eqref{eq:BSE}. 

Classic
approaches\cite{Brinkman1973b,Kleinman1983} to the biexciton problem provide the ansatz wave function with at least two variational parameters, which are linear combinations of the four $e$-$h$ distances.\cite{Hylleraas1947} For the sake of simplicity, here we only vary the $h$-$h$ correlation function, $N(\mathbf{r}_{\text{h1}},\mathbf{r}_{\text{h2}})$, by
optimizing its size and anisotropy.

For vanishing $B_{\text{XX}}$, the biexciton wave function, $\psi_{\text{XX}}^0$, is the product of the two uncorrelated excitons, 
\begin{eqnarray}
&& \psi_{\text{XX}}^0(x_{\text{e1}},x_{\text{h1}};x_{\text{e2}},x_{\text{h2}})
= \psi^-_{\mathbf{w}\Uparrow}(x_{\text{e1}};x_{\text{h2}})\,
\psi^-_{\mathbf{-w}\Downarrow}(x_{\text{e2}};x_{\text{h1}})\nonumber \\
&&-\quad \psi^-_{\mathbf{w}\Uparrow}(x_{\text{e1}};x_{\text{h1}})\,
\psi^-_{\mathbf{-w}\Downarrow}(x_{\text{e2}};x_{\text{h2}}).
\label{eq:psixx_0}
\end{eqnarray}
Here we label excitons with the valley index $\mathbf{\pm w}$, use the
shorthand $x\equiv(\mathbf{r},s_z)$, and
take $\psi_{\text{XX}}^0$ to be antisymmetric 
with respect to the exchange of 
$h$ coordinates but not of $e$ positions. In fact, the tunneling between $c$ band edges is negligible, and hence electrons are distinguishable through the valley index.
Importantly, \eqref{eq:psixx_0} is analogous to the macroscopic wave function \eqref{eq:biexciton}, which becomes apparent   by making explicit the action of $\cal{A}$ and taking $\mathbf{n_{\pm w}}\equiv(1/\sqrt{2},\mp i/\sqrt{2},0)$ in \eqref{eq:biexciton}. 
At the uncorrelated level, different exciton spin polarizations provide degenerate biexciton wave functions, whose excitation energy is twice
the one of the single exciton.

It is useful to write $\psi_{\text{XX}}^0$ in
second quantized form, 
\begin{equation}
\left|\psi_{\text{XX}}^0\right> = \sum_{\mathbf{k},\mathbf{k'}}
\psi^-_{\mathbf{w}}(\mathbf{k})\,\psi^-_{\mathbf{-w}}(\mathbf{k'})\,
\hat{c}^+_{\mathbf{k+w},i}\hat{c}^+_{\mathbf{k'-w},-i}
\hat{v}_{\mathbf{k},-i}\hat{v}_{\mathbf{k'},i}
\left|0\right>,
\label{eq:psixx_0sec}
\end{equation}
from which $\psi_{\text{XX}}^0$ derives
through the projection of $\left|\psi_{\text{XX}}^0\right>$
into real space,
\begin{eqnarray}
&&\psi^0_{\text{XX}}
(x_{\text{e1}},x_{\text{h1}};x_{\text{e2}},x_{\text{h2}}) =
\nonumber\\
&&\left<0\right|
\hat{\psi}^{\dagger}_v(x_{\text{h1}})\,
    \hat{\psi}_{c,\mathbf{w}}(x_{\text{e1}})\,
    \hat{\psi}^{\dagger}_v(x_{\text{h2}})\,
    \hat{\psi}_{c,\mathbf{-w}}(x_{\text{e2}})
    \left|\psi_{\text{XX}}^0\right>.
    \label{eq:projection}
\end{eqnarray}
We remark that  $\left|\psi_{\text{XX}}^0\right>$ is not a spin singlet state for holes, due to the triplet contamination induced by the asymmetry of $\psi^-$ in $\mathbf{k}$ space (recall that, for a given sublattice, the index $\pm i$ points to spin polarization along $x$). 
 
In order to bound the two excitons together, we generalize 
$\left|\psi_{\text{XX}}^0\right>$ as
\begin{eqnarray}
&&\left|\psi_{\text{XX}}\right>=
\sum_{\mathbf{k},\mathbf{k'},\mathbf{q}}
\psi^-_{\mathbf{w}}(\mathbf{k})\,\psi^-_{\mathbf{-w}}(\mathbf{k'})\,
N(\mathbf{q})\, \hat{c}^+_{\mathbf{k+w},i}\hat{c}^+_{\mathbf{k'-w},-i}\nonumber\\
&&\times \quad \frac{1}{\sqrt{2}}
\Big[\hat{v}_{\mathbf{k-q},-i}\hat{v}_{\mathbf{k'+q},i}
\;+\; \hat{v}_{\mathbf{k'+q},-i}\hat{v}_{\mathbf{k-q},i}\Big]
\left|0\right> .
\label{eq:psixx_sec}
\end{eqnarray}
The ansatz $\left|\psi_{\text{XX}}\right>$ now includes $h$-$h$ correlation through the variational
function, $N(\mathbf{q})$. The occurence of two addenda in the square
bracket of \eqref{eq:psixx_sec} makes  
the $h$-$h$ wave function a pure spin singlet, and, more importantly,  allows for holes to exchange their $e$ partner in the exciton binding process.
It is this ``exciton exchange'' that is responsible for exciton-exciton binding.\cite{Brinkman1973b} 

The projection of $\left|\psi_{\text{XX}}\right>$ into real space,
analogous to \eqref{eq:projection}, provides further physical insight:
\begin{eqnarray}  
&& \psi_{\text{XX}}(x_{\text{e1}},x_{\text{h1}};x_{\text{e2}},x_{\text{h2}})
= \frac{1}{\sqrt{2}}
N(\mathbf{r}_{\text{h1}},\mathbf{r}_{\text{h2}})\quad\times
\nonumber \\
&&\Big[\quad
\psi^-_{\mathbf{w}\Uparrow}(x_{\text{e1}};x_{\text{h2}})
\,
\psi^-_{\mathbf{-w}\Downarrow}(x_{\text{e2}};x_{\text{h1}})
\nonumber\\
&&-\quad \psi^-_{\mathbf{w}\Uparrow}(x_{\text{e1}};x_{\text{h1}})\,
\psi^-_{\mathbf{-w}\Downarrow}(x_{\text{e2}};x_{\text{h2}})\nonumber \\
&& + \quad \psi^-_{\mathbf{w};i,i}(x_{\text{e1}};x_{\text{h1}})\,
\psi^-_{\mathbf{-w};-i,-i}(x_{\text{e2}};x_{\text{h2}})\nonumber \\
&&-\quad \psi^-_{\mathbf{w};i,i}(x_{\text{e1}};x_{\text{h2}})\,
\psi^-_{\mathbf{-w};-i,-i}(x_{\text{e2}};x_{\text{h1}})\quad\Big].
\label{eq:psixx}
\end{eqnarray}
The wave function $\psi_{\text{XX}}$ is the sum of four addenda,  modulated by the $h$-$h$
correlation factor,  
\begin{equation}
N(\mathbf{r}_{\text{h1}},\mathbf{r}_{\text{h2}})=
\sum_{\mathbf{q}}N(\mathbf{q})\,e^{i\mathbf{q\cdot(r_{\text{h1}}-r_{\text{h2}}})},
\end{equation}
which is the Fourier transform of $N(\mathbf{q})$.
The first two addenda are the same as in \eqref{eq:psixx_0}. The third and fourth terms are the excitons whose binding is allowed through $h$ exchange,  
\begin{equation}
\psi^-_{\mathbf{\pm w};\zeta_e,\zeta_h}(x_{\text{e}};x_{\text{h}})
=\sum_{\mathbf{k}}\psi^-_{\mathbf{\pm w}}(\mathbf{k})\,\varphi_{c,\mathbf{k\pm w},\zeta_e}\!(x_{\text{e}})\,
\varphi_{h,\mathbf{k},\zeta_h}^*\!(x_{\text{h}}).
\end{equation}
The factor $N(\mathbf{r}_{\text{h1}},\mathbf{r}_{\text{h2}})$
is the $h$-$h$ wave function in the center-of-mass frame.
In the uncorrelated limit, i.e., $N(\mathbf{q})=\delta_{\mathbf{q,0}}$ and
$N(\mathbf{r}_{\text{h1}},\mathbf{r}_{\text{h2}})=1$, 
$\psi_{\text{XX}}$ is the superposition of $\psi^0_{\text{XX}}$ and a second uncorrelated exciton wave function. For finite exciton-exciton binding, $B_{\text{XX}}>0$,  the $h$-$h$ wave function $N(\mathbf{q})$ has finite  extension in $\mathbf{q}$ space, which is inversely proportional to the biexciton radius according to Heisenberg uncertainty principle. 

We determine the (negative) biexciton binding energy, $-B_{\text{XX}}$, by minimizing the energy gain of $\psi_{\text{XX}}$ with respect to $\psi^0_{\text{XX}}$ that follows from the variation of size an shape of $N(\mathbf{q})$ in $\mathbf{q}$ space,
\begin{equation}
-B_{\text{XX}}=\min_{N({\mathbf{q}})} \left[
\left<\psi_{\text{XX}}\right|\hat{H}\left|\psi_{\text{XX}}\right> -
\left<\psi^0_{\text{XX}}\right|\hat{H}\left|\psi^0_{\text{XX}}\right>
\right].
\label{eq:variational}
\end{equation}
In order to evaluate \eqref{eq:variational}, we explicitly include in $\hat{H}$ the $e$-$e$ and $h$-$h$ interaction (the corresponding operators are straigthforward generalizations of $\hat{W}$). Furthermore, we ignore overlap matrix elements between
Bloch states, and neglect exchange 
matrix elements (a simple estimate shows the latter do not affect the magnitude of $B_{\text{XX}}$). Since the spread of $N(\mathbf{q})$ in $\mathbf{q}$ space is presumably small, we overlook the kinetic energy cost of biexciton binding,
and focus on the balance between Coulomb repulsion of 
like charges and $e$-$h$ binding.

The average of the Coulomb operator over \eqref{eq:psixx_sec} provides
\begin{equation}
-B_{\text{XX}}=\min_{N(\mathbf{q})}\left[ I_{\text{diag}} + I_{\text{cross}}  \right],
\end{equation} 
with 
\begin{equation}
I_{\text{diag}}=I_{\text{diag}}^{e-h}+I_{\text{diag}}^{\text{Hartree}}
\end{equation}
and
\begin{equation}
I_{\text{cross}}=I_{\text{cross}}^{e-h}+I_{\text{cross}}^{\text{Hartree}}
\end{equation}
being respectively the diagonal and off-diagonal terms:  
\begin{eqnarray}
&&I_{\text{diag}}^{e-h}=
-\sum_{\mathbf{k},\mathbf{q},\mathbf{q'}}
\frac{W(\mathbf{q'})}{2}\,N^*(\mathbf{q+q'})\,N(\mathbf{q})
\Big[\nonumber\\
&&\psi^-_{\mathbf{w}}(\mathbf{k})\,\psi^{-*}_{\mathbf{w}}(\mathbf{k+q'})+
\psi^-_{\mathbf{-w}}(\mathbf{k})\,\psi^{-*}_{\mathbf{-w}}(\mathbf{k+q'}) 
\Big] + \text{h.c.},
\label{eq:diageh}
\end{eqnarray}
\begin{eqnarray}
&&I_{\text{diag}}^{\text{Hartree}}=
\sum_{\mathbf{q},\mathbf{q'}}
\frac{W(\mathbf{q'})}{2} \,N^*(\mathbf{q+q'})\,N(\mathbf{q}) 
\;\Big[1 +\sum_{\mathbf{k},\mathbf{k'}} 
\nonumber\\
&&
 \psi^-_{\mathbf{w}}(\mathbf{k})\,\psi^{-*}_{\mathbf{w}}(\mathbf{k+q'})
\,
\psi^-_{\mathbf{-w}}(\mathbf{k'})\,\psi^{-*}_{\mathbf{-w}}(\mathbf{k'-q'})\Big]
  + \, \text{h.c.},
  \label{eq:diagHF}
\end{eqnarray}
\begin{eqnarray}
&&I_{\text{cross}}^{e-h}=
-\sum_{\mathbf{k},\mathbf{k'},\mathbf{q},\mathbf{q'}}
\frac{W(\mathbf{q'})}{2}\,N^*(\mathbf{k-k'-q})\,N(\mathbf{q})\nonumber\\
&&\times\quad\Big[\psi^-_{\mathbf{w}}(\mathbf{k})\,\psi^{-*}_{\mathbf{w}}(\mathbf{k+q'})\left|\psi^-_{\mathbf{-w}}(\mathbf{k'})\right|^2\quad+
\nonumber\\
&&\psi^-_{\mathbf{-w}}(\mathbf{k})\,\psi^{-*}_{\mathbf{-w}}(\mathbf{k+q'})\left|\psi^-_{\mathbf{w}}(\mathbf{k'})\right|^2
\Big] \quad + \quad \text{h.c.},
\label{eq:crosseh}
\end{eqnarray}
\begin{eqnarray}
&&I_{\text{cross}}^{\text{Hartree}}=
\sum_{\mathbf{k},\mathbf{k'},\mathbf{q},\mathbf{q'}}
\frac{W(\mathbf{q'})}{2} \,N^*(\mathbf{k-k'-q-q'})\,N(\mathbf{q}) 
\quad\times
\nonumber\\
&&\left|\psi^-_{\mathbf{w}}(\mathbf{k})\right|^2
\left|\psi^-_{\mathbf{-w}}(\mathbf{k'})\right|^2
  + \quad \text{h.c.}\nonumber\\
&& +\quad \sum_{\mathbf{k},\mathbf{k'},\mathbf{q},\mathbf{q'}}
\frac{W(\mathbf{q'})}{2} \,N^*(\mathbf{k-k'-q+q'})\,N(\mathbf{q}) 
\quad\times
\nonumber\\
&& \psi^-_{\mathbf{w}}(\mathbf{k})\,\psi^{-*}_{\mathbf{w}}(\mathbf{k+q'})
\,
\psi^-_{\mathbf{-w}}(\mathbf{k'})\,\psi^{-*}_{\mathbf{-w}}(\mathbf{k'-q'})
  + \quad \text{h.c.}
  \label{eq:crossHF}
\end{eqnarray}
As a simple variational wave function, 
we take $N(\mathbf{q})$ as a rectangular well potential,
\begin{equation}
    N(\mathbf{q})=A_{\text{norm}}\,\theta(q_{x,c}-\left|q_x\right|)\,
    \theta(q_{y,c}-\left|q_y\right|).
\end{equation}
Here $\mathbf{q}\equiv(q_x,q_y)$, $q_{x,c}$ and $q_{y,c}$ are 
variational parameters---the cutoffs along the $x$ and $y$ axis in $\mathbf{q}$ space, respectively---$\theta(\cdot)$ is Heaviside's step function,  and 
$A_{\text{norm}}$ is a constant evaluated numerically through the normalization condition, 
\begin{eqnarray}
&&\left<\psi_{\text{XX}}|\psi_{\text{XX}}\right>=1=
\sum_{\mathbf{q},\mathbf{k},\mathbf{k'}}
\left|\psi^-_{\mathbf{w}}(\mathbf{k})\right|^2
\left|\psi^-_{\mathbf{-w}}(\mathbf{k'})\right|^2\quad\times\nonumber\\
&&\left[\left|N(\mathbf{q})\right|^2+
N(\mathbf{q})N^*(\mathbf{k-k'-q})
\right].
\end{eqnarray}

\begin{figure}[t]
 \includegraphics[width=0.45\textwidth]{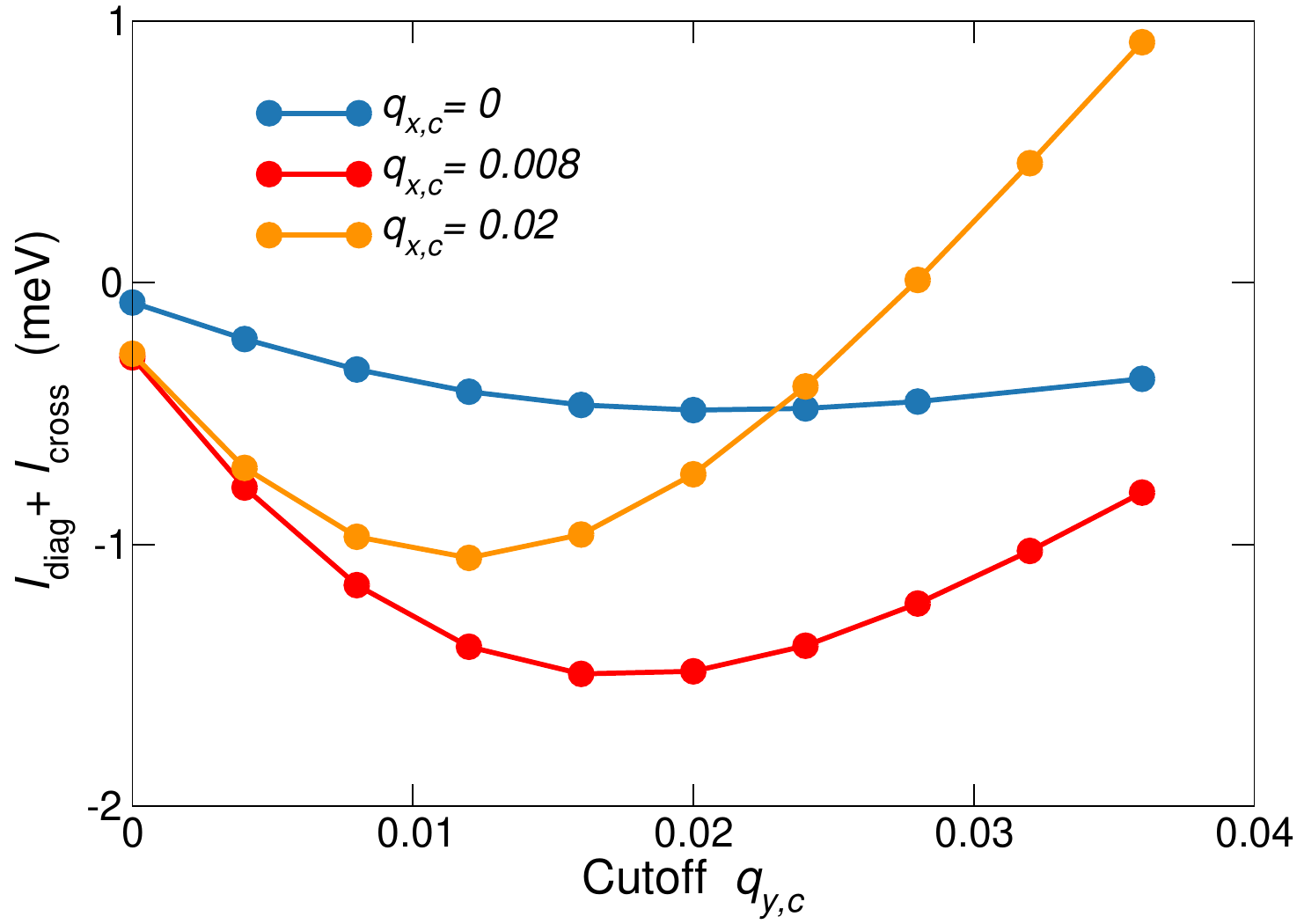} 
\caption{Average Coulomb energy of the biexciton state, 
$I_{\text{diag}}+I_{\text{cross}}$, as a function of the hole-hole wave function spread in reciprocal space, $(q_{x,c},q_{y,c})$. Lines are guides to the eye, and negative values point to exciton-exciton binding. The calculation builds on the exciton wave function inferred for the polarizability value used to match the measured transport gap.}\label{f:minimization}
\end{figure}

In Figure \ref{f:minimization} we plot 
$I_{\text{diag}}+I_{\text{cross}}$  along selected cuts of the
variational space, $(q_{x,c},q_{y,c})$,
as numerically evaluated through the sums (\ref{eq:diageh}--\ref{eq:crossHF}). We checked that 
the diagonal terms, $I_{\text{diag}}^{\text{Hartree}}$ and 
$I_{\text{diag}}^{e-h}$, cancel out for vanishing spread,
$(q_{x,c},q_{y,c})\rightarrow (0,0)$, whereas $I_{\text{diag}}$ is positive and overcomes $I_{\text{cross}}$ for large spread. The small finite negative value of $I_{\text{cross}}$ for $(q_{x,c},q_{y,c})=
(0,0)$ (blue dot)
is a numerical artifact due to the
finite sampling of momentum space. We find that the largest binding energy,
for the polarizability value used to match 
the measured transport gap, 
is $B_{\text{XX}}=1.499$~meV, corresponding to $(q_{x,c},q_{y,c})=(0.012,0.016)$. Therefore, the biexciton molecule is loosely bound, with a spatial extension of approximately 29~nm along $x$ and 39~nm along $y$.

Given the minimal size of the variational Hilbert space
investigated, the predicted value of $1.5$ meV should be regarded as a lower bound for $B_{\text{XX}}$.
Though, this value is one order of magnitude smaller than the estimate
of $\approx 19$ meV discussed in Section \ref{s:SSB}, based on previous studies of zero-momentum excitons. As already noticed, the finite momentum of the exciton constituents is 
responsible for the suppression of intervalley tunneling of electrons, which become distinguishable through the valley label. Therefore, the possible `exciton exchange' channels are halved with respect to the case of zero-momentum excitons,   
reducing the magnitude of $B_{\text{XX}}$. Likely, the true value of $B_{\text{XX}}$ falls in the 
range $1.5\, - 10 $ meV.

\vspace{10mm}

\section{Chances of observing exciton superfluidity}\label{s:discussion}

The superfluidity of the EI state has been elusive. Bulk candidate materials studied in the past, like TiSe$_2$\cite{DiSalvo1976,Kogar-Abbamonte_2017,Hedayat2019,Zhou2020}  and, more recently, Ta$_2$NiSe$_5$,\cite{Kono2017,Kaiser2018,Nakano2018,Yan2019,Windgaetter2021,Bretscher2021,Rosenberg2026} exhibited a concomitant lattice distortion that ruled out superfluid behavior. Systems presently studied are mostly bilayers, in which $e$ and $h$ are spatially separated to minimize recombination by interlayer tunneling that is detrimental to superfluidity.\cite{Spielman2000,Eisenstein2004,Fogler2014,Liu2017,Li2017,Du2017,Burg2018,Rickhaus2021,Ma2021,Liu2022,Shi2022,Amelio2023,Qi2025}
A drawback of the bilayer setup is that the condensate can hardly be accessed by external probes such as light:\cite{Osterkorn2025} 
since electrons and holes do not overlap, the dipole matrix element vanishes, and the condensate is optically dark.
Nevertheless, spatially indirect excitons in bilayers may, in principle, generate frictionless electric currents when oppositely circulating in the two
layers. Even if exciton gas and perfect Coulomb drag were detected in the ground state, the counterflow resistance of indirect excitons did not vanish.\cite{Qi2025}  

A necessary condition for superfluidity is the existence of an acoustic (Goldstone) mode
associated with the fluctuation of the phase of the macroscopic wave function, $\theta$ (exciton sound). The acoustic nature of this phase mode is fragile, as $\theta$ may be pinned by ubiquitous terms of the Hamiltonian, either intrinsic or extrinsic, which gap the mode and prevent excitons from flowing coherently.\cite{Halperin1968,Kohn1970,Guseinov1973,Littlewood2008,Cooper2020}

Here we propose monolayer WTe$_2$ as a novel exciton superfluid candidate, which carries a coherent bulk spin current.
According to both current experimental evidence and our theory,
there is no CDW and hence no lattice distortion. Therefore, no intrinsic pinning term may come from the electrostatic interaction with charge fluctuations. The strong SOC does not pin the phase, either (see Refs.~\onlinecite{Volkov1973,Varsano2020} for examples of phase pinning due to SOC).
In fact, SOC induces hopping between Te and W atomic sites but does not affect the orientation of the polarization axes $\mathbf{n}_{\mathbf{w}}$ and $\mathbf{n}_{\mathbf{-w}}$, which are arbitrary.
In principle, the phase might be pinned by the interband Coulomb matrix elements of Appendix \ref{a:V}, which were neglected at the mean-field level,\cite{Guseinov1973}    but we will show that this does not occur for the time-reversal invariant ground state (Subsection \ref{s:pinning}).

This Section reports the following results for the monolayer. An  
acoustic mode exists that, in the long wavelength limit, rigidly shifts the condensate with respect to the lattice frame, and hence is related to exciton superfluidity. This corresponds to the opposite oscillation of the phases of the two condensate components (out-of-phase mode), which is 
compatible with the time-reversal invariant ground state. In Subsection \ref{s:outofphase} we show that no such long-wavelength behaviour occurs for the SDW ground state and, in Subsection \ref{s:pinning} that, promisingly, the phase pinning terms due to Coulomb interaction do not gap the out-of-phase mode.    
The time-reversal invariant ground state might realize spin superfluidity, indeed. In fact, macroscopic spin current fluctuations break the crystal periodicity of the monolayer, while a travelling spin current wave is carried by the out-of-phase mode, as shown in Subsection \ref{s:spinsuperfluid}. Finally, in Subsection \ref{s:in-phase} we show that the collective in-phase mode of the EI is infrared active, which provides a THz optical signature of exciton condensation.

\subsection{Two-component phase oscillation}\label{s:outofphase}

To better understand the role of phase excitations, it is instructive to adapt the original argument\cite{Kohn1967b} by
W.~Kohn to the present case of a two-component exciton condensate.
For the sake of clarity, in the following we consider the time-reversal invariant ground
state having spin polarization 
$\mathbf{n_{w}}=-\mathbf{n_{-w}}\equiv(0,0,1)$,
as introduced in Section \ref{s:T} and Appendix \ref{a:TRS}. With this choice,
the EI ground state is a Slater determinant made of `distorted' Bloch states, 
\begin{equation}
    \gamma_{v,\mathbf{k},\zeta}(\mathbf{r},s_z)=
    \left<\text{vac}\right|\left[\hat{\psi}_c(\mathbf{r},s_z)+\hat{\psi}_v(\mathbf{r},s_z)\right]\hat{\gamma}^{\dagger}_{v,\zeta}(\mathbf{k})\left|\text{vac}\right>.
\end{equation}
Recall that the screw symmetry label of the orbital, $\zeta=\pm i$, identifies the alignment 
(or anti-alignment) of the physical spin to the $x$ axis for given sublattice 
[cf.~\eqref{eq:Slater}].
For example, for $\zeta=i$, the distorted $v$ orbitals read:
\begin{eqnarray}
&&\gamma_{v,\mathbf{k},i}(\mathbf{r},s_z;\theta)\;= \;
u_{\mathbf{k}}\;\varphi_{v,\mathbf{k},i}(\mathbf{r},s_z)
\quad+\nonumber\\
&& v^{\mathbf{w}}_{\mathbf{k}}\,e^{-i\theta}\varphi_{c,\mathbf{k+w},i}(\mathbf{r},s_z)\;
-\; v^{\mathbf{w}}_{\mathbf{-k}}\,e^{i\theta}\varphi_{c,\mathbf{k-w},i}(\mathbf{r},s_z).
\label{eq:orbitaltheta}
\end{eqnarray}
We have made explicit in \eqref{eq:orbitaltheta} the dependence of
$\gamma(\mathbf{r},s_z;\theta)$ on $\theta$. For any given $\theta$ and $\mathbf{w}$ incommensurate
with the lattice, there exists a lattice vector, $\mathbf{R}_{\ell}$, such that
\begin{equation}
    \left| e^{i(\mathbf{w\cdot R_{\ell}}\,+\,\theta)}\;-\;1\right|
    \approx 0
\end{equation}
with arbitrary accuracy. Therefore, we may write
\begin{eqnarray}
&&\gamma_{v,\mathbf{k},i}(\mathbf{r},s_z;\theta)\;= \;
u_{\mathbf{k}}\;\varphi_{v,\mathbf{k},i}(\mathbf{r},s_z)
\quad+\nonumber\\
&& v^{\mathbf{w}}_{\mathbf{k}}\,e^{i\mathbf{w\cdot R_{\ell}}}\varphi_{c,\mathbf{k+w},i}(\mathbf{r},s_z)\;
-\; v^{\mathbf{w}}_{\mathbf{-k}}\,e^{-i\mathbf{w\cdot R_{\ell}}}\varphi_{c,\mathbf{k-w},i}(\mathbf{r},s_z)\nonumber\\
&& =\quad e^{-i\mathbf{k\cdot R_{\ell}}}\Big[u_{\mathbf{k}}\;\varphi_{v,\mathbf{k},i}(\mathbf{r+R_{\ell}},s_z)
\quad+\nonumber\\
&&
v^{\mathbf{w}}_{\mathbf{k}}\,\varphi_{c,\mathbf{k+w},i}(\mathbf{r+R_{\ell}},s_z)\;
-\; v^{\mathbf{w}}_{\mathbf{-k}}\,\varphi_{c,\mathbf{k-w},i}(\mathbf{r+R_{\ell}},s_z)\Big]\nonumber\\
&&=\quad e^{-i\mathbf{k\cdot R_{\ell}}} \;
\gamma_{v,\mathbf{k},i}(\mathbf{r+R_{\ell}},s_z;0).
\label{eq:orbitaltheta2}
\end{eqnarray}
As the phase is unique for all $\mathbf{k}$'s, for each $\theta$, the ground state corresponds to the state  with $\theta=0$,
translated by the lattice vector $\mathbf{-R_{\ell}}$, apart from 
the physically meaningless phase factor $\prod_{\mathbf{k},\zeta}e^{-i\mathbf{k\cdot R_{\ell}}}$. 
This suggests that the
`rigid' (i.e., macroscopically coherent) flow of the condensate with respect to the lattice frame
is controlled by the phase gradient.\cite{AndersonBook,Kohn1967b} 
Since the transformation
\eqref{eq:orbitaltheta2} does no hold for $\theta_{\mathbf{w}}=
\theta_{\mathbf{-w}}$, as it is easy to check, say for $\mathbf{n_{w}}=\mathbf{n_{-w}}\equiv(0,0,1)$, we
rule out the frictionless translation of the condensate in the presence of
SDW order.

The occurrence of a continuum of degenerate states, labeled by
$\theta$ and obtainable from each other by a rigid translation,
points to the existence of a collective phase mode, the `exciton sound',
analogous to acoustic phonons in ordinary crystals. Quite generally,\cite{Gruner2000,Allender1974} for a smooth local variation of the phase,
i.e., $\mathbf{q}\sim\nabla\theta$, constant over many
wave lengths and short delay times $t$, we expect the oscillation of the phase to be 
$\delta \theta \approx
\mathbf{q\cdot r}-\omega(\mathbf{q})\, t$. The corresponding energy dispersion is $\omega(\mathbf{q})=c^{\text{X}}_x\left|q_x\right| + c^{\text{X}}_y\left|q_y\right|$, with 
$c^{\text{X}}_x$ and $c^{\text{X}}_y$ being the exciton sound velocities along $x$ and $y$, respectively. It follows that the phase mode of momentum $\mathbf{q}$ and energy
$\omega(\mathbf{q})$, $\left|\Psi_{\text{EI}}^{\mathbf{q}}\right>$, takes the form
\begin{eqnarray}
&&\left|\Psi_{\text{EI}}^{\mathbf{q}}\right> = \prod_{\mathbf{k}} \Big[u_{\mathbf{k}}  
+ v^{\mathbf{w}}_{\mathbf{k}}\,e^{-i{\theta}_0}
\,
\hat{c}^{\dagger}_{\mathbf{k+w+q},i} 
\,\hat{v}_{\mathbf{k},i}
\nonumber\\
&&- \quad v^{\mathbf{w}}_{\mathbf{-k}}\,
e^{i{\theta_0}}
\,
\hat{c}^{\dagger}_{\mathbf{k-w-q},i}
\,\hat{v}_{\mathbf{k},i}
\Big]\Big[u_{\mathbf{k}}
- v^{\mathbf{w}}_{\mathbf{k}}\,e^{-i{\theta}_0}
\,
\hat{c}^{\dagger}_{\mathbf{k+w+q},-i}
 \,\hat{v}_{\mathbf{k},-i} 
\nonumber \\
&&+\quad v^{\mathbf{w}}_{\mathbf{-k}}\,
e^{i{\theta_0}}
\,
\hat{c}^{\dagger}_{\mathbf{k-w-q},-i}
 \,\hat{v}_{\mathbf{k},-i} 
\Big]
\left|0\right>. 
\label{eq:Psi_q}
\end{eqnarray}
The state $\left|\Psi_{\text{EI}}^{\mathbf{q}}\right>$ accounts for the out-of-phase oscillation of the condensate wave functions in the two valleys,   
which are rigidly shifted by the   momentum $\mathbf{\pm q}$ with respect to the equilibrium 
configuration described by $\left|\Psi_{\text{EI}}\right>$. Here $\theta_0$ is a constant, and we neglect the variation of the coherence factors, $u$ and $v$, with the small values of $\mathbf{q}$.

The EI phase transition may be understood  
as the softening of the lowest-energy excitons of momentum $\mathbf{\pm w}$.\cite{Kohn1967b} At the transition, the states of the exciton lowest energy branch turn into acoustic collective phase modes,  and those states displaced in momentum space by $\mathbf{q}$ with respect to $\mathbf{w}$ (or by $\mathbf{-q}$ with respect to $\mathbf{-w}$)
may be identified as $\left|\Psi_{\text{EI}}^{\mathbf{q}}\right>$, the condensate of excitons with momentum $\mathbf{\pm (w+q)}$. 

\subsection{Phase pinning}\label{s:pinning}

We now discuss the effect of the interband Coulomb interaction matrix elements not accounted for by mean-field theory,\cite{Guseinov1973} which are detailed in Appendix \ref{a:pinn}.  
We find a residual intervalley exchange interaction [equation \eqref{eq:Jinter}], which at first order in the perturbation $\hat{W}'$ is 
\begin{displaymath}
\left<\Psi_{\text{EI}}
\right|\hat{W}'\left|\Psi_{\text{EI}}\right> =
-J_{\text{inter}}\,\mathbf{n_{\mathbf{w}}\cdot n_{\mathbf{-w}} }\,\cos{\left(\theta_{\mathbf{w}}
+ \theta_{\mathbf{-w}}\right)}. 
\end{displaymath}
Here
$J_{\text{inter}}$ is a small positive quantity,  
which is screened and whose bare magnitude is comparable to the exchange energy, $J$, separating singlet and triplet
excitons, which was discussed in Sec.~\ref{sec:validation}. Using the polarizability value $\alpha_{\text{2D}}=45$ \AA, which provides a many-body gap of 43 meV comparable to experiments, we obtain $J=6$~meV
and estimate $J_{\text{inter}}\sim$~0.8~meV. 

Importantly, the intervalley exchange \eqref{eq:Jinter} is compatible with the occurence of {\it unpinned} Goldstone modes that involve fluctuations of the phases 
$\theta_{\mathbf{\pm w}}$ (phase modes), and / or spin polarization axes 
$\mathbf{n}_{\mathbf{\pm w}}$ (spin density waves).

Namely, we expect an acoustic mode corresponding to the out-of-phase oscillation of the two valley phases, such 
that $\delta \theta_{\mathbf{w}} + \delta \theta_{\mathbf{-w}}=0$,
i.e., the state $\left|\Psi_{\text{EI}}^{\mathbf{q}}\right>$
introduced in Subsection \ref{s:outofphase}.  
Furthermore, we expect two linearly independent spin wave excitations with acoustic dispersion.
These modes correspond to those oscillations of the spin polarization axes that leave the relative alignement of the exciton spins in the two valleys invariant, i.e., $\delta (\mathbf{n_{\mathbf{w}}\cdot n_{\mathbf{-w}} })=0$. See the Letter\cite{short2026} for further discussion.

\subsection{Spin superfluidity}\label{s:spinsuperfluid}

In this Subsection we show that the EI time-reversal invariant ground state,
$\left|\Psi_{\text{EI}}\right>$, undergoes macroscopic fluctuations of the spin current, in the form of a stationary oscillation. This oscillation has a  microscopic period of $2\pi/\left|\mathbf{w}\right|$, dictated by the momentum of condensing excitons, which breaks the pristine crystal periodicity. Importantly,
the out-of-phase acoustic excitation,
$\left|\Psi_{\text{EI}}^{\mathbf{q}}\right>$,
carries a traveling, macroscopic 
spin current. Therefore, the exciton condensate is a spin superfluid, at least in the absence of extrinsic pinning mechanisms---not accounted for by the present theory.
To demonstrate the above, we rely on the expression \eqref{eq:Jspin} for the spin current operator, $\mathbf{\hat{J}}_{\sigma_{\ell}}(\mathbf{r})$, which we have derived in Appendix \ref{a:current} by invoking the continuity equation for the spin density. It easy to check, 
by using the results of Appendix \ref{a:current}, that neither $\left|\Psi_{\text{EI}}\right>$
nor $\left|\Psi_{\text{EI}}^{\mathbf{q}}\right>$ carry a charge current,
$e\,\mathbf{\hat{J}}(\mathbf{r})$, as expected.

As we are interested in the collective
motion of excitons, it is sufficient to consider the interband operator only,   
$\mathbf{\hat{J}}^{\text{inter}}_{\sigma_{\ell}}=\mathbf{\hat{J}}_{\sigma_{\ell}}^{cv}+\mathbf{\hat{J}}_{\sigma_{\ell}}^{vc}$.   
Among spin current fluctuations, the only components that give
rise to macroscopic contributions have momentum $\mathbf{p = \pm w}$ for
$\left|\Psi_{\text{EI}}\right>$ and $\mathbf{p = q\pm w}$ for
$\left|\Psi_{\text{EI}}^{\mathbf{q}}\right>$, with
\begin{equation}
\mathbf{\hat{J}}^{\text{inter}}_{\sigma_{\ell}}(\mathbf{p})=\int d\mathbf{r}\,e^{-i\mathbf{p}\mathbf{\cdot r}}\,\mathbf{\hat{J}}^{\text{inter}}_{\sigma_{\ell}}(\mathbf{r}),
\end{equation}
and $\left|\mathbf{q}\right|\ll \left|\mathbf{w}\right|$.
For the states $\left|\Psi_{\text{EI}}\right>$ and
$\left|\Psi_{\text{EI}}^{\mathbf{q}}\right>$, which we have explicitly written in Subsection \ref{s:outofphase}, only the spin polarization along $x$ matters. Also, we note that the major contribution to  $\mathbf{\hat{J}}^{\text{inter}}_{\sigma_{x}}$ is due to the spin flow on Te sublattice, which follows from similar arguments as those used for the spin density of Section \ref{s:EI_NatPhys}.

For the ground state $\left|\Psi_{\text{EI}}\right>$, the average spin current is:
\begin{equation}
\left<\Psi_{\text{EI}}\right|
\left[\mathbf{\hat{J}}^{\text{inter}}_{\sigma_{x}}(\mathbf{w})\right]_{\text{Te}}
\left|\Psi_{\text{EI}}\right>
=
\frac{\mathbf{w}}{\left|\mathbf{w}\right|^2}e^{-i\theta}
{\cal{J}}_{\text{Te}}(\mathbf{w}).
\label{eq:J_ordpar}
\end{equation}
Here ${\cal{J}}_{\text{Te}}(\mathbf{w})$ is a real quantity, odd in $\mathbf{w}$, 
${\cal{J}}_{\text{Te}}(\mathbf{w})=-{\cal{J}}_{\text{Te}}(\mathbf{-w})$,  
given by
\begin{eqnarray}
&& {\cal{J}}_{\text{Te}}(\mathbf{w})
 =
\sum_{\mathbf{k}}\left[\varepsilon_c(\mathbf{k+w})
- \varepsilon_v(\mathbf{k}) \right]\bar{u}(\mathbf{k})\,\bar{v}(\mathbf{k+w})\nonumber\\
&&\times\quad\left[ 
-2(\mathbf{n_w})_z\, u_{\mathbf{k}}v_{\mathbf{k}}^{\mathbf{w}}  
\right] \quad +\quad \sum_{\mathbf{k}}\left[\varepsilon_c(\mathbf{k-w})
- \varepsilon_v(\mathbf{k}) \right]
\nonumber \\
&&\times\quad \bar{u}(\mathbf{k})\,\bar{v}(\mathbf{k-w})
\left[  
2(\mathbf{n_{-w}})_z\, u_{\mathbf{k}}v_{\mathbf{k}}^{\mathbf{-w}}
\right] \quad + \quad 2(n_{\mathbf{w}})_z
\nonumber\\
&& \times \quad \sum_{\mathbf{k}}\left|\Delta_{\mathbf{w}}(\mathbf{k})
\right|\Big[
\bar{v}^2(\mathbf{k+w})\, (v_{\mathbf{k}}^{\mathbf{w}})^2
 - \bar{u}^2(\mathbf{k})\,  u_{\mathbf{k}}^2\Big] \nonumber \\
&&-\quad 2(n_{\mathbf{-w}})_z\sum_{\mathbf{k}}\left|\Delta_{\mathbf{-w}}(\mathbf{k})\right|
\Big[-\bar{u}^2(\mathbf{k})\,u_{\mathbf{k}}^2\nonumber\\
&&+ \quad \bar{v}^2(\mathbf{k-w})\,(v^{\mathbf{-w}}_{\mathbf{k}})^2
\Big].
\label{eq:Jspin_GS}
\end{eqnarray}
Recall that the squares of the quantities $\bar{u}$ and $\bar{v}$, defined in \eqref{eq:ubardef}, are the weights of the (opposite) spin polarizations on W and Te sublattices, respectively. 
The terms proportional to $\Delta$ in \eqref{eq:Jspin_GS}, 
resulting from the spin conservation, are absent in the classic treatment by Halperin and Rice.\cite{Halperin1968} The contribution of these terms is small, compared to the one
coming from the first three rows, since the addenda, roughly proportional to $u^2-v^2$, tend to cancel out once summed over $\mathbf{k}$. 

\begin{figure}[t]
 \includegraphics[width=0.45\textwidth]{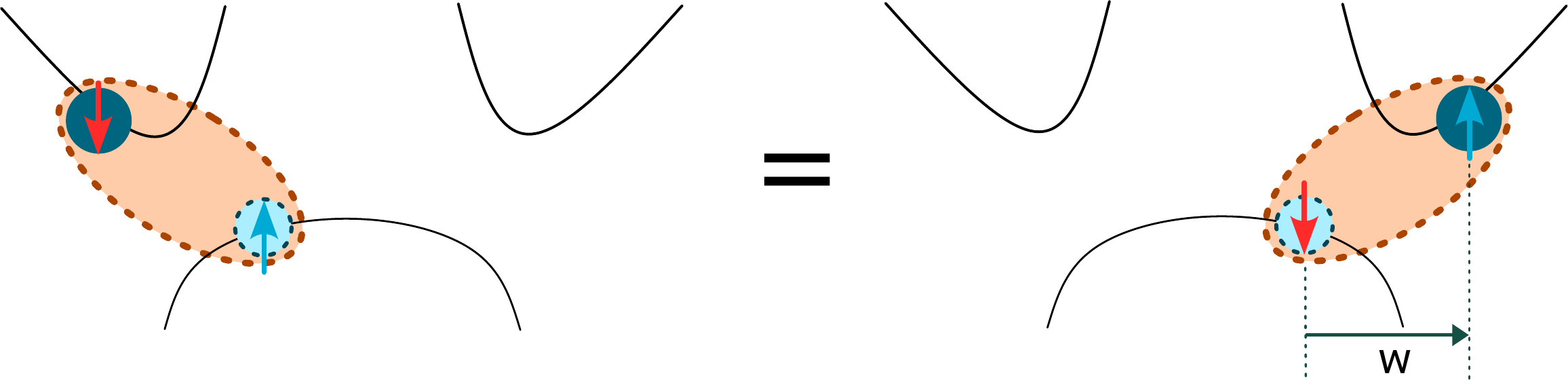} 
\caption{Time-reversal invariance and exciton spin current. The left and right panels sketch two electron-hole pair excitations that transform into each other under time reversal. Note that the exciton spin is flipped. The two excitons, which have opposite momenta $\mathbf{\pm w}$, carry opposite `exciton number' currents but the same spin current.}
\label{f:spin}
\end{figure}

The spin current fluctuation $\mathbf{J}_{\sigma_{x}}(\mathbf{w})$ has a  transparent physical interpretation, as it follows from neglecting in \eqref{eq:Jspin_GS} the small contributions proportional to $\Delta$, and taking the geometrical factors $\bar{u}\,\bar{v}\sim 1$ independent from $\mathbf{k}$. Replacing the first-principles band edge dispersion with the symmetrized effective-mass expansion, $\varepsilon_c(\mathbf{k\pm w})\approx k_x^2/(2m_{e,x}) + k_y^2/(2m_{e,y})$
and $\varepsilon_v(\mathbf{k})\approx -k_x^2/(2m_{h,x}) - k_y^2/(2m_{h,y})$, the resulting expression is:
\begin{eqnarray}
&&\left<\Psi_{\text{EI}}\right|
\mathbf{\hat{J}}^{\text{inter}}_{\sigma_{x}}(\mathbf{w})
\left|\Psi_{\text{EI}}\right>
\sim
\frac{\mathbf{w}}{\left|\mathbf{w}\right|}\sum_{\mathbf{k}}
\frac{k_x^2/2\mu_x + k_y^2/2\mu_y}{\left|\mathbf{w}\right|}
\nonumber\\
&&\times\quad \left[-2(\mathbf{n_w})_z\, \phi^-_{\mathbf{w}}(\mathbf{k})\;
+\;2(\mathbf{n_{-w}})_z\, \phi^{-*}_{\mathbf{-w}}(\mathbf{-k})\right].
\label{eq:J_simple}
\end{eqnarray}
In \eqref{eq:J_simple}, the spin current of momentum $\mathbf{w}$ coherently sums the contributions of
the $e-h$ pairs joining in the condensate, with amplitudes given by
the two macroscopic wave functions, $\phi^-_{\mathbf{w}}(\mathbf{k})$ and
$\phi^{-*}_{\mathbf{- w}}(\mathbf{-k})$ [cf.~equation \eqref{eq:SCMF1}].
The magnitude of the $e-h$ pair velocity is $K_{e-h}/\left|\mathbf{w}\right|$, where $K_{e-h}=k_x^2/2\mu_x + k_y^2/2\mu_y$ is the kinetic
energy of the $e-h$ pair, and $\mu_x=(m_{e,x}^{-1}+m_{h,x}^{-1})^{-1}$, 
$\mu_y=(m_{e,y}^{-1}+m_{h,y}^{-1})^{-1}$ are the exciton masses along $k_x$ and
$k_y$, respectively. 

The two valley contributions correspond to the exciton of momentum $\mathbf{w}$ and the {\it time-reversed} exciton of momentum $\mathbf{-w}$, respectively. In fact, the wave function for valley $\mathbf{-w}$ appears in the sum as a complex conjugated quantity, $\phi^{-*}_{\mathbf{- w}}(\mathbf{-k})$, with   opposite exciton spin compared to that of $\phi^-_{\mathbf{w}}(\mathbf{k})$, as time reversal inverts both momentum and spin.
As illustrated by Figure \ref{f:spin}, if the spin polarizations in the two valleys are opposite, $(\mathbf{n_{w}})_z = -(\mathbf{n_{-w}})_z$, the two excitons carry
the same spin current, and hence their contributions to $ \mathbf{J}^{\text{inter}}_{\sigma_{x}}(\mathbf{w})$ in \eqref{eq:J_simple} add up. Therefore, the time-reversal-invariant ground state supports a macroscopic spin current fluctuation of momentum $\mathbf{w}$,
which breaks the crystal periodicity. The momenta
$\mathbf{\pm w}$ may be regarded as the characteristic vectors of the reciprocal lattice of the distorted phase. On the contrary, in the SDW ground state there are no spin current fluctuations. 

The finite value of
\eqref{eq:J_simple} may be regarded as the EI order parameter, alternative to the gap function $\Delta$.   
Since $\mathbf{\hat{J}}_{\sigma_{x}}(\mathbf{-w})=\mathbf{\hat{J}}_{\sigma_{x}}^{\dagger}(\mathbf{w})$,
the total spin current (on the Te sublattice) is
\begin{equation}
\left<\Psi_{\text{EI}}\right| \mathbf{\hat{J}}_{\sigma_{x}}(\mathbf{r})\left|\Psi_{\text{EI}}\right>=   
\frac{2\mathbf{w}}{\left|\mathbf{w}\right|^2}
{\cal{J}}_{\text{Te}}(\mathbf{w})\cos{(\mathbf{w\cdot r - \theta})}.
\label{eq:current_GS}
\end{equation}
The spin current flows in the ground state as a macroscopic stationary wave, modulated with microscopic period $2\pi/\left|\mathbf{w}\right|$ characteristic of the distorted phase. The current is constant over time
and vanishes once
averaged over the sample, as expected for the ground state. 
This spin current wave is invariant under time reversal, as it is
easily confirmed by replacing $\theta$ with $-\theta$ and $\mathbf{w}$
with $\mathbf{-w}$ in \eqref{eq:current_GS}.
The change of the arbitrary phase $\theta$ rigidly shifts the wave with respect to the lattice frame. The values of $\theta$ correspond to orthogonal but degenerate ground 
state realizations.

In a completely analogous fashion, we  compute the spin current
carried by the out-of-phase mode of momentum $\mathbf{q}$,
$\left|\Psi_{\text{EI}}^{\mathbf{q}}\right>$. The main difference with respect to the previous analysis is that the phase of the collective mode now oscillates also in time.
We find that
\begin{eqnarray}
&& \left<\Psi_{\text{EI}}^{\mathbf{q}}\right| \mathbf{\hat{J}}_{\sigma_{x}}(\mathbf{r})\left|\Psi_{\text{EI}}^{\mathbf{q}}\right>\quad=\quad  
2\frac{\mathbf{w+q}}{\left|\mathbf{w+q}\right|^2}
{\cal{J}}_{\text{Te}}(\mathbf{w+q})
\nonumber\\
&&\times\quad \cos{\Big[\mathbf{(w+q)\cdot r - \omega(\mathbf{q})\,t - \theta_0}\Big]}.
\label{eq:current_phasemod}
\end{eqnarray}
The spin current is 
a traveling wave, with phase velocity
$\omega(\mathbf{q})/\left|\mathbf{w+q}\right|$, where $\omega(\mathbf{q})$ is the mode dispersion. Formally, one may build a
wave packet, $\sum_{\mathbf{q}}A(\mathbf{q})\left|\Psi_{\text{EI}}^{\mathbf{q}}\right>$, which represents a macroscopic exciton that moves in space carrying a spin excitation. 
This exciton is superposed to its time-reversed image, and has a (group) velocity equal to that of the `exciton sound'. The spin flow, in the long wave length limit, $\omega(\mathbf{q})\rightarrow 0$, 
proceeds frictionless as it does not carry entropy.

\subsection{In-phase infrared active mode}\label{s:in-phase}

We end this Section by discussing the in-phase mode,
$\delta \theta_{\mathbf{w}} = \delta \theta_{\mathbf{-w}}$, which
has a gap of the order $J_{\text{inter}}$. Below we show that this mode is infrared active, and hence provides a valuable handle for the experimental detection of macroscopic coherence through THz spectroscopy. The explicit
form of the mode, $\left|\Psi_{\text{in}}^{\mathbf{q}}\right>$,
may be immediately derived from $\left|\Psi_{\text{EI}}^{\mathbf{q}}\right>$ by replacing
the operator $\hat{c}^+_{\mathbf{k-w-q},\zeta}$ with
$\hat{c}^+_{\mathbf{k-w+q},\zeta}$ in \eqref{eq:Psi_q}.
\vspace{2mm}

We compute the coupling with the THz field by using Fermi golden rule. 
The linear perturbation operator, $\hat{H}_{\text{rad}}$, written within the radiation gauge, takes the form
\begin{equation}
\hat{H}_{\text{rad}}=-\frac{e}{c}\int d{\mathbf{r}}\, \mathbf{A(r)\cdot \hat{J}(r)},
\end{equation}
where $\mathbf{A}$ is the transverse vector potential, which we treat semiclassicaly,
and $\mathbf{\hat{J}}$ is the electron number current operator, whose expression is fully worked out in Appendix \ref{a:current}. Here we are concerned only with the mode of momentum $\mathbf{q}$ of the
vector potential,  $\mathbf{A}(\mathbf{r},t)=\mathbf{A_q}\,e^{-i\mathbf{q\cdot r}-ic\left|\mathbf{q}\right|t}$, which leads to the perturbation Hamiltonian
\begin{equation}
\hat{H}_{\text{rad}}=-\frac{e}{c}\mathbf{A_{\mathbf{q}}\cdot \hat{J}(\mathbf{q}}).
\end{equation}
The constant $\mathbf{A_q}$ has the form $\mathbf{A_q}=\mathbf{\hat{\epsilon}}\,E/(i\left|\mathbf{q}\right|)$, where $\mathbf{\hat{\epsilon}}$ and $E$ are respectively the polarization vector and modulus of the radiating field, which lies in the monolayer plane.  
Note that the usual dipole approximation of atomic physics, $\mathbf{q\approx 0}$,
is not allowed, since the size of the electron liquid responding to the field is larger than the light wave length.

In the remain of the Section we will be concerned with the evaluation of the
orbital part of the pertubation matrix element, ${\cal{M}}_{\mathbf{q}}$, which describes the transition from
the ground state to the in-phase mode induced by the radiating field: 
\begin{equation}
{\cal{M}}_{\mathbf{q}} \sim \left|\left< \Psi_{\text{EI}}\right|\mathbf{\hat{\epsilon}\cdot\hat{J}(q)}
\left|\Psi_{\text{in}}^{\mathbf{q}}\right>\right|.
\label{eq:MFermi}
\end{equation}
Though the condensed excitons have no orbital polarization, due to
their spin structure, the optical absorption matrix element, ${\cal{M}}_{\mathbf{q}}$, generically does not vanish. The reason is that 
both the ground state $\left| \Psi_{\text{EI}}\right>$ and
phase mode $\left|\Psi_{\text{in}}^{\mathbf{q}}\right>$ have the {\it same}
spin structure, which is not acted upon by the current operator, $
\mathbf{\hat{J}(q)}$. The latter induces a macroscopic {\it intraband} charge polarization, whereas interband transitions are forbidden, since both W and Te orbitals
are even under inversion.
A straightforward calculation leads to
\begin{eqnarray}
&&{\cal{M}}_{\mathbf{q}}=2 \frac{\mathbf{\hat{\epsilon}\cdot q}}{\left|\mathbf{q}\right|^2} 
\sum_{\mathbf{k}}\sum_{\mathbf{\pm w}}
\left|v_{\mathbf{k}}^{\mathbf{\pm w}}\right|^2
\Big\{\varepsilon_c(\mathbf{k+p\pm w})
\nonumber\\
&&-\quad \varepsilon_c(\mathbf{k\pm w})
+\varepsilon_v(\mathbf{k})
- \varepsilon_v(\mathbf{k-q})\Big\},
\label{eq:MFermi2}
\end{eqnarray}
where we have approximated $v_{\mathbf{k\pm q}}^{\mathbf{\pm w}}
\approx v_{\mathbf{k}}^{\mathbf{\pm w}}$.

Pivotal to the optical response is the
coherence of the condensate over a finite region in momentum space. To gain further insight, assume small values of $q=\left|\mathbf{q}\right|$, isotropic effective masses (say $m_e>0$ and $m_h>0$ for $c$ and $v$ bands, respectively), and measure the condensate coherence in momentum space through
a cutoff, $k_{\lambda}$, such that
$v_{\mathbf{k}}^{\mathbf{\pm w}}
\approx 2^{-1/2}\,\theta(k_{\lambda}-\left|\mathbf{k}\right|)$.  
Then, we approximate the addendum that occurs in
\eqref{eq:MFermi2} in
curly brackets as $(1/m_e-1/m_h)\,\mathbf{k\cdot q}$. Following Ref.~\onlinecite{Allender1974} as a guideline, we obtain, as an order-of-magnitude
estimate, ${\cal{M}}_{\mathbf{q}}\sim (4/q)(1/2)2k_{\lambda}\,q(1/m_e-1/m_h)(q/k_{\lambda})N_{\text{exc}}$. Hence,
\begin{equation}
{\cal{M}}_{\mathbf{q}}\sim 
q\, 
\left(\frac{1}{m_e}-\frac{1}{m_h}\right)\,N_{\text{exc}},
\end{equation}
where
$N_{\text{exc}}\sim\sum_{\mathbf{k}}
\left|v_{\mathbf{k}}^{\mathbf{\pm w}}\right|^2$ is roughly the number of $e-h$ pairs excited in the condensate of momentum $\mathbf{\pm w}$. In conclusion, the in-phase mode is optically active, and collectively responds to the radiating field, as the absorption intensity is proportional to $N_{\text{exc}}^2$.

Whereas we leave the detailed investigation of collective modes for the future, we believe our findings open a new path for the exploration of exciton spin superfluidity. 
\\

\section{Conclusion}\label{s:conclusion}
 
In conclusion, we have developed a theory of the excitonic insulator phase of monolayer WTe$_2$ that builds on first-principles results and quantitatively accounts for available experimental results. We have shown how the crystal periodicity is distorted with no charge or spin density wave order, which is consistent with current experiments. Importantly, we predict that 
a few collective excitations have acoustic dispersion, after considering all intrinsic terms of the Hamiltonian. This hints at the  
possibile spin superfluidity of an excitonic insulator monolayer, and calls for further tests.

\section*{Acknowledgements}

We thank Matteo D'Alessio for providing us with Figure 2.
\newline Access to high performance computing resources was provided by EuroHPC Joint Undertaking (JU) through the project EHPC-EXT-2022E01-022 and ISCRA, that granted access to the LEONARDO supercomputer, owned by the EuroHPC JU, hosted by CINECA (Italy). 
This work was supported in part by: 
the MaX -- MAterials design at the eXascale -- European Centre of Excellence, co-funded by the EuroHPC JU and Ministero delle Imprese e del Made in Italy (grant agreement No.~101093374); 
ICSC -- Centro Nazionale di Ricerca in High Performance Computing, Big Data and Quantum Computing -- funded by the European Union through the Italian Ministry of University and Research under PNRR M4C2I1.4 (grant No.~CN00000013).

\appendix

\section{Neglected Coulomb interaction matrix elements}\label{a:V}

The interband terms of Coulomb interaction neglected in the main text are of both screened and unscreened kind.\cite{Halperin1968} The bare terms are: 
\begin{eqnarray}
\hat{V'} &=&  \frac{1}{2}\sum_{\mathbf{q}}V(\mathbf{q})\sum_{\mathbf{k},\zeta}
(\varphi_{c,\mathbf{k+q}},\varphi_{v,\mathbf{k}})\;
\hat{c}^{\dagger}_{\mathbf{k+q},\zeta}\hat{v}_{\mathbf{k},\zeta}
\nonumber\\ &\times&
\sum_{\mathbf{k'},\zeta'}
(\varphi_{c,\mathbf{k'-q}},\varphi_{v,\mathbf{k'}})\;
\hat{c}^{\dagger}_{\mathbf{k'-q},\zeta'}\hat{v}_{\mathbf{k'},\zeta'} 
\quad +
\quad \text{h.c.},
\end{eqnarray}
\begin{eqnarray}
\hat{V''} &=&  \frac{1}{2}\sum_{\mathbf{q}}V(\mathbf{q})\sum_{\mathbf{k},\zeta}
(\varphi_{c,\mathbf{k+q}},\varphi_{v,\mathbf{k}})\;
\hat{c}^{\dagger}_{\mathbf{k+q},\zeta}\hat{v}_{\mathbf{k},\zeta}
\nonumber\\ &\times&
\sum_{\mathbf{k'},\zeta'}
(\varphi_{v,\mathbf{k'-q}},\varphi_{v,\mathbf{k'}})\;
\hat{v}^{\dagger}_{\mathbf{k'-q},\zeta'}\hat{v}_{\mathbf{k'},\zeta'} 
\quad +
\quad \text{h.c.},
\end{eqnarray}
and
\begin{eqnarray}
\hat{V'''} &=&  \frac{1}{2}\sum_{\mathbf{q}}V(\mathbf{q})\sum_{\mathbf{k},\zeta}
(\varphi_{c,\mathbf{k+q}},\varphi_{c,\mathbf{k}})\;
\hat{c}^{\dagger}_{\mathbf{k+q},\zeta}\hat{c}_{\mathbf{k},\zeta}
\nonumber\\ &\times&
\sum_{\mathbf{k'},\zeta'}
(\varphi_{v,\mathbf{k'-q}},\varphi_{c,\mathbf{k'}})\;
\hat{v}^{\dagger}_{\mathbf{k'-q},\zeta'}\hat{c}_{\mathbf{k'},\zeta'} 
\quad +
\quad \text{h.c.}.
\end{eqnarray}
The screened terms are:
\begin{eqnarray}
\hat{W'} &=&  -\;\frac{1}{2}\sum_{\mathbf{q}}W(\mathbf{q})\!\!\!\sum_{\mathbf{k},\mathbf{k'},\zeta,\zeta'}
(\varphi_{c,\mathbf{k+q}},\varphi_{v,\mathbf{k}})\;
\hat{c}^{\dagger}_{\mathbf{k+q},\zeta}\hat{v}_{\mathbf{k'},\zeta'}
\nonumber\\ &\times&
(\varphi_{c,\mathbf{k'-q}},\varphi_{v,\mathbf{k'}})\;
\hat{c}^{\dagger}_{\mathbf{k'-q},\zeta'}\hat{v}_{\mathbf{k},\zeta} 
\quad +
\quad \text{h.c.},
\end{eqnarray}
\begin{eqnarray}
\hat{W''} &=&  -\;\frac{1}{2}\sum_{\mathbf{q}}W(\mathbf{q})\!\!\!\sum_{\mathbf{k},\mathbf{k'},\zeta,\zeta'}
(\varphi_{c,\mathbf{k+q}},\varphi_{v,\mathbf{k}})\;
\hat{c}^{\dagger}_{\mathbf{k+q},\zeta}\hat{v}_{\mathbf{k'},\zeta'}
\nonumber\\ &\times&
(\varphi_{v,\mathbf{k'-q}},\varphi_{v,\mathbf{k'}})\;
\hat{v}^{\dagger}_{\mathbf{k'-q},\zeta'}\hat{v}_{\mathbf{k},\zeta} 
\quad +
\quad \text{h.c.},
\end{eqnarray}
and
\begin{eqnarray}
\hat{W'''} &=&  -\;\frac{1}{2}\sum_{\mathbf{q}}W(\mathbf{q})\!\!\!\sum_{\mathbf{k},\mathbf{k'},\zeta,\zeta'}
(\varphi_{c,\mathbf{k+q}},\varphi_{c,\mathbf{k}})\;
\hat{c}^{\dagger}_{\mathbf{k+q},\zeta}\hat{c}_{\mathbf{k'},\zeta'}
\nonumber\\ &\times&
(\varphi_{v,\mathbf{k'-q}},\varphi_{c,\mathbf{k'}})\;
\hat{v}^{\dagger}_{\mathbf{k'-q},\zeta'}\hat{c}_{\mathbf{k},\zeta} 
\quad +
\quad \text{h.c.}.
\end{eqnarray}
In spite of the singularity $\sim 1/\left|\mathbf{q}\right|$ of Coulomb potential at long wavelength, for $\mathbf{q}\rightarrow 0$ the above terms either vanish ($\hat{V'}$ and $\hat{W'}$) or are small ($\hat{V''}$, $\hat{V'''}$, $\hat{W''}$, $\hat{W'''}$), since $\mathbf{k}$ and $\mathbf{k'}$ are small as well and the overlap integrals $(\varphi_{c,\mathbf{k+q}},\varphi_{v,\mathbf{k}})$ go like $\sim \left|\mathbf{q}\right|$. For finite $\mathbf{q}$, the magnitudes of $\hat{V'}$, $\hat{V''}$, $\hat{V'''}$, $\hat{W'}$, $\hat{W''}$, $\hat{W'''}$ may reach the size of the exchange interaction, $\hat{V}$, which is much smaller than the dominant term, $\hat{W}$. For $\zeta=\zeta'$ dressed and bare terms tend to cancel out almost completely.

\section{Self-consistent mean-field theory of the EI for two valleys and spin-orbit coupling}\label{a:multi}

In this Appendix we derive the self-consistent mean-field theory of the EI for the case of two anharmonic valleys and SOC. Our development is conceptually similar to those of Refs.~\onlinecite{Kohn1967}, \onlinecite{Volkov1975}, \onlinecite{Monney2009}, and \onlinecite{Ataei2021}, which solve the system of equations for intra- and inter-band Green's functions, as obtained by combining the Heisenberg's equations of motions with the mean-field factorization of $\hat{W}$. Importantly, our method rigorously extends the study by Halperin and Rice of one $v$ band and two $c$ bands with harmonic edges and no SOC (Sec.~13 of Ref.~\onlinecite{Halperin1968}).

We start by introducing the one-particle time-ordered Green's functions at zero temperature.
The intraband $v$,
\begin{equation}
    i\,G_v(\mathbf{k},\zeta;t,t')=
    \left< T\!\left[\hat{v}_{\mathbf{k},\zeta}(t)\,
                \hat{v}^{\dagger}_{\mathbf{k},\zeta}(t') \right]\right>,
\end{equation}
and $c$ band Green's functions,
\begin{equation}
    i\,G_c(\mathbf{k\pm w},\zeta;t,t')=
    \left< T\!\left[\hat{c}_{\mathbf{k\pm w},\zeta}(t)\,
                \hat{c}^{\dagger}_{\mathbf{k\pm w},\zeta}(t') \right]\right>,
\end{equation}
are naturally diagonal in the $\zeta$ and $\mathbf{k}$ indexes. Here $T$ is the time order operator that acts on Fermi operators considered in the Heisenberg representation, $\left< \ldots\right>$ is the average over the ground state, possibly excitonic, and $\hbar = 1$.
The finite value of the ``anomalous'' 
interband Green's functions,
\begin{equation}\label{eq:F}
    i\,F_{\mathbf{\pm w}} (\mathbf{k},\zeta\zeta';t,t')=
    \left< T\!\left[\hat{c}_{\mathbf{k\pm w},\zeta}(t)\,
                \hat{v}^{\dagger}_{\mathbf{k},\zeta'}(t') \right]\right>,
\end{equation}
and
\begin{equation}\label{eq:Fdagger}
    i\,F^{\dagger}_{\mathbf{\pm w}} (\mathbf{k},\zeta'\zeta;t,t')=
    \left< T\!\left[\hat{v}_{\mathbf{k},\zeta'}(t)\,
                \hat{c}^{\dagger}_{\mathbf{k\pm w},\zeta}(t') \right]\right>,
\end{equation}
implies the EI phase with broken translational symmetry. The Green functions \eqref{eq:F} and \eqref{eq:Fdagger}
are related to the macroscopic wave functions $\phi$ when evaluated for $t=t'$, i.e.,
\begin{equation}\label{eq:cond_ampl}
    -i\,F^{\dagger}_{\mathbf{\pm w}} (\mathbf{k},\zeta'\zeta;t,t+0)=
     [\mathbf{M(n_{\mathbf{\pm w}})}]_{\zeta\zeta'}
\left[\phi^-_{\mathbf{\pm w}}(\mathbf{k})\right]^*
     .
\end{equation}
Note the occurrence of the exciton ``spin polarization'' axis, 
${\mathbf{n}}_{\mathbf{\pm w}}$, in \eqref{eq:cond_ampl},
consistently with \eqref{eq:ordparzeta} and \eqref{eq:Psi_EI_multi}. 
The intervalley $c$-band propagator, $H_{\mathbf{w'}\mathbf{w''}}$,  is an independent quantity for $\mathbf{w'}\neq \mathbf{w''} $ only:
\begin{equation}\label{eq:H}
    i\,H_{\mathbf{w'}\;\mathbf{w''}} (\mathbf{k},\zeta'\zeta;t,t')=
    \left< T\!\left[\hat{c}_{\mathbf{k+w'},\zeta'}(t)\,
                \hat{c}^{\dagger}_{\mathbf{k+ w''},\zeta}(t') \right]\right>,
\end{equation}
with $\mathbf{w'}= \mathbf{\pm w} $ and $\mathbf{w''}= \mathbf{\pm w} $. Specifically, for $\mathbf{w'}= \mathbf{w''} $, one recovers $H_{\mathbf{w'}\;\mathbf{w'}} = \delta_{\zeta\zeta'}\,G_c(\mathbf{k+ w'})$.

The next step is to derive the equations of motion for all Green functions in a closed form. 
This is a standard procedure, which extends in a straightforward manner the approach of Ref.~\onlinecite{Monney2009}, and relies on the mean-field factorization of the two-body operator $\hat{W}$, as defined by \eqref{eq:W}. Note that, in the calculation of the EI phase, we take the overlap matrix elements occurring in \eqref{eq:W} as unity, $(\varphi_{\alpha,\mathbf{k+q}},\varphi_{\alpha,\mathbf{k}})\approx 1$, since the major contributions to $e$-$h$ scattering come from
terms with $\mathbf{q}\approx 0$.   
Furthermore, we neglect the bare two-body term $\hat{V}$, which does not affect the spin-`triplet' excitons we are concerned of here. We obtain, by exploiting the definition \eqref{eq:SCMF5} of $\Delta$ and the 
fundamental relation \eqref{eq:cond_ampl}:
\begin{eqnarray}\label{eq:EOM_Gv}
    && \left[i\frac{\partial}{\partial t} - \varepsilon_v(\mathbf{k})\right]G_v(\mathbf{k},\zeta;t,t')\; = \; \delta(t-t')
     \\ \nonumber 
    && -\sum_{\zeta'}F_{\mathbf{w}} (\mathbf{k},\zeta'\zeta;t,t')\, [\mathbf{M(n_{\mathbf{w}})}]_{\zeta'\zeta}\,\Delta_{\mathbf{w}}(\mathbf{k}) \\ \nonumber
    && -\sum_{\zeta'}F_{\mathbf{-w}} (\mathbf{k},\zeta'\zeta;t,t')\, [\mathbf{M(n_{\mathbf{-w}})}]_{\zeta'\zeta}\,\Delta_{\mathbf{-w}}(\mathbf{k})
    ,
\end{eqnarray}

\begin{eqnarray}\label{eq:EOM_F}
    && \left[i\frac{\partial}{\partial t} - \varepsilon_c(\mathbf{k\pm w})\right] 
    F_{\mathbf{\pm w}} (\mathbf{k},\zeta\zeta';t,t')
    \; = \;  
     \\ \nonumber 
    && - \left\{[\mathbf{M(n_{\mathbf{\pm w}})}]_{\zeta\zeta'}\,\Delta_{\mathbf{\pm w}}(\mathbf{k})\right\}^*  \, G_v(\mathbf{k},\zeta';t,t')
    ,
\end{eqnarray}
\begin{eqnarray}\label{eq:EOM_Fdagger}
    && \left[i\frac{\partial}{\partial t} - \varepsilon_v(\mathbf{k})\right] 
    F^{\dagger}_{\mathbf{\pm w}} (\mathbf{k},\zeta'\zeta;t,t')
    \; = \;  
     \\ \nonumber 
    &&  - \sum_{\zeta''}\;[\mathbf{M(n_{\mathbf{\pm w}})}]_{\zeta''\zeta'}\,\Delta_{\mathbf{\pm w}}(\mathbf{k})  \, G_c(\mathbf{k\pm w},\zeta;t,t')\,\delta_{\zeta''\zeta}
    \\ \nonumber
    && - \sum_{\zeta''}\;[\mathbf{M(n_{\mathbf{\mp w}})}]_{\zeta''\zeta'}\,\Delta_{\mathbf{\mp w}}(\mathbf{k})  \, 
    H_{\mathbf{\mp w}\;\mathbf{\pm w}} (\mathbf{k},\zeta''\zeta;t,t') ,       
\end{eqnarray}

\begin{eqnarray}\label{eq:EOM_H}
    && \left[i\frac{\partial}{\partial t} - \varepsilon_c(\mathbf{k\pm w})\right] 
    H_{\mathbf{\pm w}\;\mathbf{w'}} (\mathbf{k},\zeta'\zeta;t,t') 
    \; = \;  
     \\ \nonumber 
    && - \Delta^*_{\mathbf{\pm w}}(\mathbf{k})\sum_{\zeta''}\;[\mathbf{M(n_{\mathbf{\pm w}})}]_{\zeta'\zeta''}^*  \;  F^{\dagger}_{\mathbf{w'}} (\mathbf{k},\zeta''\zeta;t,t')
    ,
\end{eqnarray}

\begin{eqnarray}\label{eq:EOM_Gc}
    && \left[i\frac{\partial}{\partial t} - \varepsilon_c(\mathbf{k\pm w})\right]G_c(\mathbf{k\pm w},\zeta;t,t')\; = \;  
     \\ \nonumber 
    && \delta(t-t')\; - \Delta^*_{\mathbf{\pm w}}(\mathbf{k})
    \sum_{\zeta''}F^{\dagger}_{\mathbf{\pm w}} (\mathbf{k},\zeta''\zeta;t,t')\, [\mathbf{M(n_{\mathbf{\pm w}})}]^*_{\zeta\zeta''}
    .
\end{eqnarray}
We proceed by Fourier transforming equations \eqref{eq:EOM_Gv}--\eqref{eq:EOM_Gc},
according to $f(\tau)=1/(2\pi)\int d\omega\, e^{-i\omega\tau}f(\omega)$ with $\tau=t-t'$,
which provides us with a system of linear equations for the unknown Green functions, for given energy, $\omega$. 

We may solve for $G_v$ by combining the 
Fourier transforms of \eqref{eq:EOM_Gv} and \eqref{eq:EOM_F}, 
respectively
\begin{eqnarray}\label{eq:EOMomega_Gv}
    && \left[\omega - \varepsilon_v(\mathbf{k})\right]G_v(\mathbf{k},\zeta;\omega)\; = \; 1
     \\ \nonumber 
    && -\sum_{\zeta'}F_{\mathbf{w}} (\mathbf{k},\zeta'\zeta;\omega)\, [\mathbf{M(n_{\mathbf{w}})}]_{\zeta'\zeta}\,\Delta_{\mathbf{w}}(\mathbf{k}) \\ \nonumber
    && -\sum_{\zeta'}F_{\mathbf{-w}} (\mathbf{k},\zeta'\zeta;\omega)\, [\mathbf{M(n_{\mathbf{-w}})}]_{\zeta'\zeta}\,\Delta_{\mathbf{-w}}(\mathbf{k})
\end{eqnarray}
and
\begin{eqnarray}\label{eq:EOMomega_F}
    && \left[\omega - \varepsilon_c(\mathbf{k\pm w})\right] 
    F_{\mathbf{\pm w}} (\mathbf{k},\zeta\zeta';\omega)
    \; = \;  
     \\ \nonumber 
    && - \left\{[\mathbf{M(n_{\mathbf{\pm w}})}]_{\zeta\zeta'}\,\Delta_{\mathbf{\pm w}}(\mathbf{k})\right\}^*  \, G_v(\mathbf{k},\zeta';\omega)
    ,
\end{eqnarray}
into
\begin{eqnarray}\label{eq:EOMomega_Gv_bis}
    && \left[\omega - \varepsilon_v(\mathbf{k})\right]G_v(\mathbf{k},\zeta;\omega)\; = \; 1
     \\ \nonumber 
    && +\frac{ \left|\Delta_{\mathbf{w}}(\mathbf{k})\right|^2}{ \omega - \varepsilon_c(\mathbf{k+w}) } \sum_{\zeta'} \, \left|[\mathbf{M(n_{\mathbf{w}})}]_{\zeta'\zeta}\right|^2G_v(\mathbf{k},\zeta;\omega)
    \, \\ \nonumber
&& +\frac{ \left|\Delta_{\mathbf{-w}}(\mathbf{k})\right|^2}{ \omega - \varepsilon_c(\mathbf{k-w}) } \sum_{\zeta'} \, \left|[\mathbf{M(n_{\mathbf{-w}})}]_{\zeta'\zeta}\right|^2G_v(\mathbf{k},\zeta;\omega)
    .
\end{eqnarray}
It is remarkable that, by using the definition \eqref{eq:M} of the unitary matrix $\mathbf{M}$, one obtains that the the final form of $G_v$
does not dependend on $\mathbf{n}_{\mathbf{\pm w}}$, $\theta_{\mathbf{\pm w}}$, and $\zeta$,
\begin{eqnarray}\label{eq:Gv}
&& G_v(\mathbf{k},\zeta;\omega) \quad =   \nonumber \\
&& 
\Bigg[\omega -  \varepsilon_v(\mathbf{k})
- \frac{ \left|\Delta_{\mathbf{w}}(\mathbf{k})\right|^2}{ \omega - \varepsilon_c(\mathbf{k+w}) }
- \frac{ \left|\Delta_{\mathbf{-w}}(\mathbf{k})\right|^2}{ \omega - \varepsilon_c(\mathbf{k-w}) }
\Bigg]^{-1} \\ \nonumber
&& =\quad \frac{\left[ \omega - \varepsilon_c(\mathbf{k+w})\right]
\left[\omega - \varepsilon_c(\mathbf{k-w}) \right]}{{\cal D}(\mathbf{k},\omega)},
\end{eqnarray}
with
\begin{eqnarray}\label{eq:D}
{\cal D}(\mathbf{k},\omega)&=&\left[ \omega - \varepsilon_c(\mathbf{k+w})\right]
\left[\omega - \varepsilon_c(\mathbf{k-w}) \right]
\left[\omega -  \varepsilon_v(\mathbf{k}) \right]\nonumber\\
&-&\left[\omega - \varepsilon_c(\mathbf{k-w}) \right]\left|\Delta_{\mathbf{w}}(\mathbf{k})\right|^2
\nonumber\\
&-&\left[ \omega - \varepsilon_c(\mathbf{k+w})\right]\left|\Delta_{\mathbf{-w}}(\mathbf{k})\right|^2. 
\end{eqnarray}

The poles of $G_v(\mathbf{k},\zeta;\omega)$, namely, the zeroes of the denominator, ${\cal D}(\mathbf{k},\omega)=0$, are the renormalized energy bands of the EI,
${\cal{E}}_v(\mathbf{k})$, ${\cal{E}}_{c1}(\mathbf{k})$, and ${\cal{E}}_{c2}(\mathbf{k})$, which are the roots of the secular equation \eqref{eq:SCMF4} of the main text as well. Each band is doubly degenerate with respect to the index $\zeta=\pm i$. 
Since these energy bands do not depend on $\mathbf{n}_{\mathbf{\pm w}}$, the EI ground state energy is independent from the mutual aligment of the spin polarizations of the excitons in the two valleys,
as stated in Sec.~\ref{s:EI_multi}.

Similarly, one may solve for all Green functions. In the following, we explicitly  compute $F^{\dagger}$ and derive the macroscopic wave function $\phi^-_{\mathbf{\pm w}}$ through \eqref{eq:cond_ampl}. We start by plugging the Fourier transform of \eqref{eq:EOM_H},
\begin{eqnarray}\label{eq:EOM+++}
    && H_{\mathbf{\mp w}\;\mathbf{\pm w}} (\zeta''\zeta)\quad = 
     - \quad \frac{ \Delta^*_{\mathbf{\mp w}} }{\omega-\varepsilon_c(\mathbf{k\mp w})} 
    \nonumber \\
    & & \times\quad \sum_{\zeta'''}\;[\mathbf{M(n_{\mathbf{\mp w}})}]_{\zeta''\zeta'''}^*  \;  F^{\dagger}_{\mathbf{\pm w}} (\zeta'''\zeta)
     ,
\end{eqnarray}
into \eqref{eq:EOM_Fdagger},
\begin{eqnarray}\label{eq:EOM++}
    && \left[\omega - \varepsilon_v\right] 
    F^{\dagger}_{\mathbf{\pm w}} (\zeta'\zeta)
    \; = \;  
      - [\mathbf{M(n_{\mathbf{\pm w}})}]_{\zeta\zeta'}\,\Delta_{\mathbf{\pm w}} \quad\times \nonumber \\
      && G_c(\mathbf{k\pm w},\zeta)\quad+\quad \frac{ \left|\Delta_{\mathbf{\mp w}}\right|^2}{\omega-\varepsilon_c(\mathbf{k\mp w})}  \sum_{\zeta''\zeta'''} \;[\mathbf{M(n_{\mathbf{\mp w}})}]_{\zeta''\zeta'}   \nonumber\\
   && \times \quad  
    \, 
    \left\{[\mathbf{M(n_{\mathbf{\mp w}})}]_{\zeta''\zeta'''}\right\}^*\,F^{\dagger}_{\mathbf{\pm w}} (\zeta'''\zeta)
    ,       
\end{eqnarray}
in which, whenever possible, we keep implicit the dependence of functions on $\omega$ and $\mathbf{k}$. 
It is easy to check, using the definition \eqref{eq:M}, that 
$\sum_{\zeta''}\mathbf{M}_{\zeta''\zeta'}\left\{\mathbf{M}_{\zeta''\zeta'''} \right\}^*
= \delta_{\zeta'''\zeta'}$. Therefore, \eqref{eq:EOM++} simplifies as
\begin{eqnarray}\label{eq:EOM++++}
    && \left\{\left[\omega - \varepsilon_v\right] 
    - \frac{ \left|\Delta_{\mathbf{\mp w}}\right|^2}{\omega-\varepsilon_c(\mathbf{k\mp w})}
    \right\}F^{\dagger}_{\mathbf{\pm w}} (\zeta'\zeta)\nonumber\\
    &&= \quad 
      - [\mathbf{M(n_{\mathbf{\pm w}})}]_{\zeta\zeta'}\,\Delta_{\mathbf{\pm w}}\, 
       G_c(\mathbf{k\pm w},\zeta). 
\end{eqnarray}
To make $F^{\dagger}$ explicit, we still need the closed form of $G_c$, which we derive by combining together the Fourier transform of \eqref{eq:EOM_Gc} and \eqref{eq:EOM++++}, as well as 
by using the property $\sum_{\zeta'}\left| \mathbf{M}_{\zeta\zeta'} \right|^2=1$,
\begin{eqnarray}\label{eq:Gc}
&& G_c(\mathbf{k\pm w},\zeta;\omega) \quad =   \nonumber \\
&& \frac{\left[ \omega - \varepsilon_c(\mathbf{k\mp w})\right]
\left[ \omega - \varepsilon_v(\mathbf{k})\right]
-\left|\Delta_{\mathbf{\mp w}}(\mathbf{k})\right|^2
}{{\cal D}(\mathbf{k},\omega)}
.
\end{eqnarray}
Note that \eqref{eq:Gv} and \eqref{eq:Gc} are formally identical to equations (14) and (15), respectively, of Ref.~\onlinecite{Monney2009}. The solution for $F^{\dagger}$ is:
\begin{eqnarray}\label{eq:Fdagger_solution}
&& F^{\dagger}_{\mathbf{\pm w}} (\mathbf{k},\zeta'\zeta;\omega) \quad =   \nonumber \\
&& - [\mathbf{M(n_{\mathbf{\pm w}})}]_{\zeta\zeta'}\,
\Delta_{\mathbf{\pm w}}(\mathbf{k})
\frac{\left[ \omega - \varepsilon_c(\mathbf{k\mp w})\right]
}{{\cal D}(\mathbf{k},\omega)}
,
\end{eqnarray}
which has the same structure as Eq.~(18) of Ref.~\onlinecite{Ataei2021}. From the definition
\eqref{eq:cond_ampl}, we have
\begin{equation}
    [\mathbf{M(n_{\mathbf{\pm w}})}]_{\zeta\zeta'}
\left[\phi^-_{\mathbf{\pm w}}(\mathbf{k})\right]^* = \frac{1}{2\pi i}\int_{-\infty}^{\infty}
\!\!\!d\omega \,e^{i\omega 0+}F^{\dagger}_{\mathbf{\pm w}} (\mathbf{k},\zeta'\zeta;\omega),
\end{equation}
which we solve through contour integration after adopting \eqref{eq:Fdagger_solution} as kernel, i.e.,
\begin{equation}\label{eq:phi_final}
\left[\phi^-_{\mathbf{\pm w}}(\mathbf{k})\right]^* = 
\frac{\Delta_{\mathbf{\pm w}}(\mathbf{k})\left[\varepsilon_c(\mathbf{k\mp w}) - {\cal{E}}_v(\mathbf{k}) \right]}
{\left[ {\cal{E}}_{c1}(\mathbf{k})-{\cal{E}}_v(\mathbf{k})  \right]
\left[  {\cal{E}}_{c2}(\mathbf{k})-{\cal{E}}_v(\mathbf{k})     \right]
}.
\end{equation}

The expression \eqref{eq:phi_final} is identical to \eqref{eq:SCMF1} of main text. In order to see this explicitly, we identify the (positive) coherence factors $u_{\mathbf{k}}$ and $v^{\mathbf{\pm w}}_{\mathbf{k}}$, 
respectively given by \eqref{eq:SCMF2} and \eqref{eq:SCMF3} of main text, as the square roots of $v$ and $c$ band spectral densities,  
\begin{equation}\label{eq:uk}
u^2_{\mathbf{k}}=\left<  
                \hat{v}^{\dagger}_{\mathbf{k},\zeta} \,\hat{v}_{\mathbf{k},\zeta} \right>
                = -i\,G_v(\mathbf{k},\zeta;t,t+0)
\end{equation}
and
\begin{equation}\label{eq:vk}
\left[v^{\mathbf{\pm w}}_{\mathbf{k}}\right]^2 =\left<  
                \hat{c}^{\dagger}_{\mathbf{k\pm w},\zeta} \,\hat{c}_{\mathbf{k\pm w},\zeta} \right>
                = -i\,G_c(\mathbf{k\pm w},\zeta;t,t+0).
\end{equation}
In agreement with the form \eqref{eq:Psi_EI_multi} for the EI ground state, $u^2_{\mathbf{k}}$ and
$\left[v^{\mathbf{\pm w}}_{\mathbf{k}}\right]^2$ are the occupation probabilities of the pristine $v$ 
and $c$ band states, respectively, in the distorted phase. As $G_v$ and $G_c$ are  solved in $\omega$ space 
through \eqref{eq:Gv} and \eqref{eq:Gc}, contour integration immediately leads to results \eqref{eq:SCMF2} and \eqref{eq:SCMF3} of main text. Then, we exploit the secular equation, ${\cal D}(\mathbf{k},{\cal{E}}_v(\mathbf{k}))=0$, which allows for a simple algebric manipulation that leads to the equivalence of \eqref{eq:phi_final} and \eqref{eq:SCMF1}.

\section{Time-reversal invariant ground state}\label{a:TRS}

In this Appendix we write explicitly the EI ground state wave function   that is invariant under time reversal. Since the two valley components, $\phi^-_{\mathbf{w}}$ and $\phi^-_{\mathbf{-w}}$, swap under time reversal, with $\phi^-_{\mathbf{w}}(\mathbf{k})
= [\phi^{-}_{\mathbf{-w}}(\mathbf{-k})]^*$, we may use a single, independent quantity, 
$\phi^-(\mathbf{k}) = \phi^-_{\mathbf{w}}(\mathbf{k})$. The 
resulting spin/valley structure of the EI is:
\begin{equation}
\left<\Psi_{\text{EI}}\right| \hat{c}^{\dagger}_{\mathbf{k\pm w},\zeta} \hat{v}_{\mathbf{k},\zeta'} \left|\Psi_{\text{EI}}\right> = \pm 
[\mathbf{M(n)}]_{\zeta\zeta'}
\left|\phi^-(\mathbf{\pm k})\right|e^{\pm i\theta}. 
\label{eq:ordparfull}
\end{equation}
The ground state wave function reads as
\begin{eqnarray}
\left|\Psi_{\text{EI}}\right> &=& \prod_{\mathbf{k},\zeta} \Big\{u_{\mathbf{k}} + v^{\mathbf{w}}_{\mathbf{k}}\,e^{-i\theta}
\sum_{\zeta'}\left[\mathbf{M(n)}\right]_{\zeta\zeta'}
\,
\hat{c}^+_{\mathbf{k+w},\zeta'}\hat{v}_{\mathbf{k},\zeta} 
\nonumber \\
&-& v^{\mathbf{w}}_{\mathbf{-k}}\,
e^{i\theta}
\sum_{\zeta'}\left[\mathbf{M(n)}\right]_{\zeta\zeta'}
\,
\hat{c}^+_{\mathbf{k-w},\zeta'}\hat{v}_{\mathbf{k},\zeta}
\Big\}\left|0\right>. 
\label{eq:Psi_EI_multiTRS}
\end{eqnarray}
The positive coherence factors, $u_{\mathbf{k}}\ge 0$, $v^{\mathbf{w}}_{\mathbf{k}}\ge 0$, are normalized to one according to $u^2_{\mathbf{k}}
+ [v^{\mathbf{w}}_{\mathbf{k}}]^2 
+ [v^{\mathbf{w}}_{\mathbf{-k}}]^2
= 1$, and related to the macroscopic wave function through 
\begin{equation}
\phi^-(\mathbf{k})= u_{\mathbf{k}}v^{\mathbf{w}}_{\mathbf{k}}e^{-i\theta}.
\label{eq:SCMFTRS1}
\end{equation}
These coherence factors are in turn related to gap function and energy bands 
by means of the expressions
\begin{equation}
    u^2_{\mathbf{k}} = 
    \frac{\left|{\cal{E}}_v(\mathbf{k})-\varepsilon_c(\mathbf{k+w})\right|
    \left|{\cal{E}}_v(\mathbf{k})-\varepsilon_c(\mathbf{k-w})\right|
    }{
    \left|{\cal{E}}_v(\mathbf{k})- {\cal{E}}_{c1}(\mathbf{k}) \right|
    \left|{\cal{E}}_v(\mathbf{k})- {\cal{E}}_{c2}(\mathbf{k}) \right|
    } 
    \label{eq:SCMFTRS2}
\end{equation}
and
\begin{equation}
    \left[v^{\mathbf{w}}_{\mathbf{k}}\right]^2 = 
    \frac{\left|\left[{\cal{E}}_v(\mathbf{k})-\varepsilon_v(\mathbf{k})\right]
    \left[{\cal{E}}_v(\mathbf{k})-\varepsilon_c(\mathbf{k-w})\right]-
    \left|\Delta_{\mathbf{-k}}\right|^2\right|
    }{
    \left|{\cal{E}}_v(\mathbf{k})- {\cal{E}}_{c1}(\mathbf{k}) \right|
    \left|{\cal{E}}_v(\mathbf{k})- {\cal{E}}_{c2}(\mathbf{k}) \right|
    }   .
    \label{eq:SCMFTRS3}
\end{equation}
Here ${\cal{E}}_v(\mathbf{k})$ and ${\cal{E}}_{c1}(\mathbf{k})$, ${\cal{E}}_{c2}(\mathbf{k})$ are
respectively the $v$ 
and the two $c$ bands of the EI. These bands, for given $\mathbf{k}$, are the roots of the third-order equation
\begin{eqnarray}
&& z^3 - \left[ \varepsilon_c(\mathbf{k+w})+\varepsilon_c(\mathbf{k-w})+\varepsilon_v(\mathbf{k})\right]z^2 
\quad+\nonumber \\
&&\Big[ \varepsilon_c(\mathbf{k+w})\, \varepsilon_c(\mathbf{k-w})
+ \varepsilon_c(\mathbf{k+w}) \, \varepsilon_v(\mathbf{k})\quad
+ \nonumber \\
&&\varepsilon_c(\mathbf{k-w})\, \varepsilon_v(\mathbf{k}) 
-\left|\Delta_{\mathbf{k}}\right|^2 -\left|\Delta_{\mathbf{-k}}\right|^2
\Big]z  \quad + \nonumber \\
&& \left|\Delta_{\mathbf{k}}\right|^2 \varepsilon_c(\mathbf{k-w})
 + \left|\Delta_{\mathbf{-k}}\right|^2 \varepsilon_c(\mathbf{k+w})\quad - \nonumber \\
 && \varepsilon_v(\mathbf{k})\, \varepsilon_c(\mathbf{k+w})\, \varepsilon_c(\mathbf{k-w})
\quad=\quad 0\;.
\label{eq:SCMFTRS4}
\end{eqnarray}
Finally, the gap function $\Delta_{\mathbf{k}}$ is related self-consistently to the macroscopic wave function,
according to
\begin{equation}
\Delta_{\mathbf{k}}=\sum_{\mathbf{k'}}W(\mathbf{k-k'})\left[\phi^-(\mathbf{k'})\right]^*,
\label{eq:SCMFTRS5}
\end{equation}
in which we ignore small corrections due to overlap matrix elements between Bloch states.

It is easy to check that $\left|\Psi_{\text{EI}}\right>$ in \eqref{eq:Psi_EI_multiTRS} is invariant under the time reversal operation, $\boldsymbol{\Theta}$. It is sufficient to 
observe that $\boldsymbol{\Theta}\,\hat{v}_{\mathbf{k},i}=\hat{v}_{\mathbf{-k},-i}$,
$\boldsymbol{\Theta}\,\hat{c}_{\mathbf{k+w},i}=\hat{c}_{\mathbf{-k-w},-i}$, 
$\boldsymbol{\Theta}\,\hat{v}_{\mathbf{k},-i}=-\hat{v}_{\mathbf{-k},i}$,
$\boldsymbol{\Theta}\,\hat{c}_{\mathbf{k+w},-i}=-\hat{c}_{\mathbf{-k-w},i}$,
$u_{\mathbf{k}}$ is an even function of $\mathbf{k}$, and $\boldsymbol{\Theta}\left|0\right>=\left|0\right>$. After exploiting the properties of 
Pauli matrices occurring in the definition of $[\mathbf{M(n)}]_{\zeta\zeta'}$, 
and renaming the dummy summation index in $\left|\Psi_{\text{EI}}\right>$ from $\mathbf{k}$ to $\mathbf{-k}$, one obtains at once
$\boldsymbol{\Theta}\left|\Psi_{\text{EI}}\right>=\left|\Psi_{\text{EI}}\right> $.

\section{Phase pinning due to Coulomb interaction}\label{a:pinn}

In this Appendix we evaluate the effect of residual terms of Coulomb interaction, listed in Appendix \ref{a:V}, on the EI ground state \eqref{eq:Psi_EI_multi}. We treat these terms, which are not included in the self-consistent mean-field treatment of the EI phase, as a first-order perturbation. 

The terms $\hat{V}''$, $\hat{V}'''$, $\hat{W}''$, $\hat{W}'''$ obviously average to zero, since they involve the creation or annihilation of intraband $e$-$h$ pairs of momentum $\mathbf{q}$, which are absent in $\left|\Psi_{\text{EI}}\right>$. The term $\hat{V}'$ averages to zero as well: after picking up the contributions $\mathbf{q=\pm w}$ to $\hat{V}'$, the sums over $\zeta$ cancel out due to the spin polarization of excitons of $\left|\Psi_{\text{EI}}\right>$ along the axes $\mathbf{n}_{\mathbf{\pm w}}$.

The only non vanishing contribution is $\left<\Psi_{\text{EI}}
\right|\hat{W}'\left|\Psi_{\text{EI}}\right>$, which may be computed explicitly, as
\begin{eqnarray}
&&\left<\Psi_{\text{EI}}
\right|\hat{W}'\left|\Psi_{\text{EI}}\right> \quad=\quad
-\sum_{\mathbf{k},\mathbf{k}'}W(\mathbf{k'-k+w})\quad\times\nonumber\\
&&(\varphi_{c,\mathbf{k'+w}},\varphi_{v,\mathbf{k}})
(\varphi_{c,\mathbf{-w+k}},\varphi_{v,\mathbf{k'}})\,u_{\mathbf{k'}}
v_{\mathbf{k'}}^{\mathbf{w}}\, u_{\mathbf{k}}v_{\mathbf{k}}^{\mathbf{-w}} \quad \times
\nonumber\\
&& e^{i(\theta_{\mathbf{w}}+\theta_{\mathbf{-w}})}
\sum_{\zeta\zeta'}[\mathbf{M(n_{\mathbf{w}})}]_{\zeta'\zeta}^*
[\mathbf{M(n_{\mathbf{-w}})}]_{\zeta\zeta'}^*\quad +\text{h.c.}
\end{eqnarray}
The sum over $\zeta,\zeta'$ in the last line gives Tr$\{[\mathbf{M(n_{\mathbf{w}})}
\mathbf{M(n_{\mathbf{-w}})}]^*\}$, which may be simplified through the identity
$(\mathbf{a\cdot}\boldsymbol{\sigma})(\mathbf{b\cdot}\boldsymbol{\sigma})=\mathbf{(a\cdot b)1_{\sigma}}+i
\mathbf{(a\times b)\cdot}\boldsymbol{\sigma}$. The final expression is
\begin{equation}\label{eq:Jinter}
\left<\Psi_{\text{EI}}
\right|\hat{W}'\left|\Psi_{\text{EI}}\right> =
-J_{\text{inter}}\,\mathbf{n_{\mathbf{w}}\cdot n_{\mathbf{-w}} }\,\cos{\left(\theta_{\mathbf{w}}
+ \theta_{\mathbf{-w}}\right)}, 
\end{equation}
with $J_{\text{inter}}$ being the intervalley exchange integral,
\begin{eqnarray}\label{eq:Jinterdef}
J_{\text{inter}}& = & 4 \sum_{\mathbf{k},\mathbf{k}'}W(\mathbf{k'-k+w})\,
(\varphi_{c,\mathbf{k'+w}},\varphi_{v,\mathbf{k}})\nonumber\\
&\times&(\varphi_{c,\mathbf{-w+k}},\varphi_{v,\mathbf{k'}})\,\,u_{\mathbf{k'}}
v_{\mathbf{k'}}^{\mathbf{w}}\,\, u_{\mathbf{k}}v_{\mathbf{k}}^{\mathbf{-w}}.
\end{eqnarray}
$J_{\text{inter}}$ is a small positive quantity,  
which is screened and whose bare magnitude is comparable to the exchange energy, $J$, separating singlet and triplet
excitons, which was discussed in Sec.~\ref{sec:validation}. Using the polarizability value $\alpha_{\text{2D}}=45$ \AA, which provides a many-body gap of 43 meV comparable to experiments, we obtain $J=6$ meV
and estimate $J_{\text{inter}}\sim$ 0.8 meV. 

The intervalley exchange interaction \eqref{eq:Jinter} lifts the degeneracy of the state
$\left|\Psi_{\text{EI}}\right>$ associated with the arbitrariness of 
both $\mathbf{n_{\mathbf{\pm w}}}$ and $\theta_{\mathbf{\pm w}}$,
and
favors the parallel alignement of the exciton spins in the two valleys (say $\theta_{\mathbf{\pm w}}=0$ and 
$\mathbf{n_{\mathbf{w}}= n_{\mathbf{-w}} }$).
Importantly, those low-energy collective modes that involve fluctuations of the values of the phases, 
$\delta \theta$, and / or of the spin axis orientations, 
$\delta \mathbf{n}$, such that $\delta \theta_{\mathbf{w}} + \delta \theta_{\mathbf{-w}}=0$ and $\delta (\mathbf{n_{\mathbf{w}}\cdot n_{\mathbf{-w}} })=0$, are not pinned by Coulomb interaction.
 
\section{Current operator from particle number conservation}\label{a:current}

In this Appendix we derive
gauge-invariant expressions for the electron number and spin current operators, $\mathbf{\hat{J}}(\mathbf{r})$ and $\mathbf{\hat{J}}_{\sigma_{\ell}}(\mathbf{r})$, by invoking the continuity equation
for the electron number and spin density, respectively.\cite{Pines2018} 
The operators have both intra- and interband contributions,
$\mathbf{\hat{J}}=\mathbf{\hat{J}}^{\text{intra}}
+ \mathbf{\hat{J}}^{\text{inter}}$ and
$\mathbf{\hat{J}}_{\sigma_{\ell}}=\mathbf{\hat{J}}^{\text{intra}}_{\sigma_{\ell}}
+ \mathbf{\hat{J}}^{\text{inter}}_{\sigma_{\ell}}$,
with $\mathbf{\hat{J}}^{\text{intra}}=\mathbf{\hat{J}}^{cc}+\mathbf{\hat{J}}^{vv}$, $\mathbf{\hat{J}}^{\text{inter}}=\mathbf{\hat{J}}^{cv}+\mathbf{\hat{J}}^{vc}$,
as well as
$\mathbf{\hat{J}}^{\text{intra}}_{\sigma_{\ell}}=\mathbf{\hat{J}}_{\sigma_{\ell}}^{cc}+\mathbf{\hat{J}}_{\sigma_{\ell}}^{vv}$,
$\mathbf{\hat{J}}^{\text{inter}}_{\sigma_{\ell}}=\mathbf{\hat{J}}_{\sigma_{\ell}}^{cv}+\mathbf{\hat{J}}_{\sigma_{\ell}}^{vc}$,
with obvious meaning.  We will work with the current fluctuations resolved in momentum $\mathbf{p}$, namely
\begin{equation}
\mathbf{\hat{J}}(\mathbf{p})=\int d\mathbf{r}\,e^{-i\mathbf{p \cdot r}}\,\mathbf{\hat{J}}(\mathbf{r}),
\end{equation}
and
\begin{equation}
\mathbf{\hat{J}}_{\sigma_{\ell}}(\mathbf{p})=\int d\mathbf{r}\,e^{-i\mathbf{p}\mathbf{\cdot r}}\,\mathbf{\hat{J}}_{\sigma_{\ell}}(\mathbf{r}),
\end{equation}
with obvious extensions for the band-resolved terms. The fundamental law
we rely on to derive the current operator is the  
continuity equation for the electron number density, $\hat{\varrho}_{\mathbf{p}}$,
\begin{equation}
i\frac{d\hat{\varrho}_{\mathbf{p}}}{dt}=\mathbf{p\cdot}
\mathbf{\hat{J}}(\mathbf{p}),
\label{eq:current}
\end{equation}
as well as for the spin density, $\hat{\varrho}_{\mathbf{p},\sigma_{\ell}}$,
\begin{equation}
i\frac{d\hat{\varrho}_{\mathbf{p},\sigma_{\ell}}}{dt}=\mathbf{p\cdot}
\mathbf{\hat{J}}_{\sigma_{\ell}}(\mathbf{p}).
\label{eq:spincurrent}
\end{equation}
Here we only consider the contributions to $\hat{\varrho}_{\sigma_{\ell}}$ within each sublattice, where the physical spin is conserved.
The continuity equations \eqref{eq:current} and \eqref{eq:spincurrent}
connect the time derivative of the (spin) density with the
(spin) current.\cite{Pines2018}  Below, we will solve $d\hat{\varrho}/dt$ in terms of Fermi operators, by means of applying 
the Heisenberg equation of motion to the self-consistent Hamiltonian $\hat{H}_{\text{EI}}$ of \eqref{eq:HMF}. Then, the form of 
the current operators follows at once.   

The density operator, $\hat{\varrho}=\hat{\varrho}^{\text{intra}}
+ \hat{\varrho}^{\text{inter}}$, takes the form
\begin{equation}
\hat{\varrho}_{\mathbf{p}}^{\text{intra}}=\sum_{\mathbf{k},\zeta}
\left[\hat{c}^{\dagger}_{\mathbf{k},\zeta}
\hat{c}_{\mathbf{k+p},\zeta} + \hat{v}^{\dagger}_{\mathbf{k},\zeta}
\hat{v}_{\mathbf{k+p},\zeta}
\right],
\end{equation}
and 
\begin{equation}
\hat{\varrho}_{\mathbf{p}}^{\text{inter}}=\sum_{\mathbf{k},\zeta}
\left[\hat{c}^{\dagger}_{\mathbf{k},\zeta}
\hat{v}_{\mathbf{k+p},\zeta} + \hat{v}^{\dagger}_{\mathbf{k},\zeta}
\hat{c}_{\mathbf{k+p},\zeta}
\right],
\end{equation}
where we neglect the corrections induced by the overlap of Bloch states. From the solution of the equation of motion, plus the assumption that the band populations are proportion to the unit matrix with respect to the $\zeta$ index, $\left<\hat{c}^{\dagger}_{\mathbf{k},\zeta}   \hat{c}_{\mathbf{k},\zeta'}\right>\propto \delta_{\zeta\zeta'}$ and $\left<\hat{v}^{\dagger}_{\mathbf{k},\zeta}   \hat{v}_{\mathbf{k},\zeta'}\right>
\propto \delta_{\zeta\zeta'}$,
follows that
\begin{eqnarray}
&&\mathbf{p\cdot} \mathbf{\hat{J}}^{\text{intra}}(\mathbf{p})=
\sum_{\mathbf{k},\zeta}\Big\{  \left[\varepsilon_c(\mathbf{k+p})
- \varepsilon_c(\mathbf{k}) \right]\hat{c}^{\dagger}_{\mathbf{k},\zeta}
\hat{c}_{\mathbf{k+p},\zeta}\nonumber\\
&&+\quad \left[\varepsilon_v(\mathbf{k+p})
- \varepsilon_v(\mathbf{k}) \right]\hat{v}^{\dagger}_{\mathbf{k},\zeta}
\hat{v}_{\mathbf{k+p},\zeta}
\Big\},
\end{eqnarray}
and
\begin{eqnarray}
&&\mathbf{p\cdot} \mathbf{\hat{J}}^{\text{inter}}(\mathbf{p})=
\sum_{\mathbf{k},\zeta}\Big\{  \left[\varepsilon_c(\mathbf{k+p})
- \varepsilon_v(\mathbf{k}) \right]\hat{v}^{\dagger}_{\mathbf{k},\zeta}
\hat{c}_{\mathbf{k+p},\zeta}\nonumber\\
&&-\quad \left[\varepsilon_c(\mathbf{k-p})
- \varepsilon_v(\mathbf{k}) \right]\hat{c}^{\dagger}_{\mathbf{k-p},\zeta}
\hat{v}_{\mathbf{k},\zeta}
\Big\}.
\end{eqnarray}
These expressions are equivalent to those given by Halperin and Rice.\cite{Halperin1968}
For small values of $\mathbf{p}$,
one recovers   
the familiar formulas that express the currents in terms of group velocities of Bloch states: 
$\mathbf{\hat{J}}^{\text{intra}}(\mathbf{p})\approx \sum_{\mathbf{k},\zeta}\nabla_{\mathbf{k}} \varepsilon_c(\mathbf{k})\;\hat{c}^{\dagger}_{\mathbf{k},\zeta}
\hat{c}_{\mathbf{k+p},\zeta}
+\nabla_{\mathbf{k}} \varepsilon_v(\mathbf{k})\;\hat{v}^{\dagger}_{\mathbf{k},\zeta}
\hat{v}_{\mathbf{k+p},\zeta} $.   

In order to derive $\mathbf{\hat{J}}_{\sigma_{\ell}}(\mathbf{p})$, we first resolve 
the physical spin of Bloch states by projecting the corresponding Fermi operators onto the sublattices. For
example, for Te sublattice, the projected operators take the form:
\begin{equation}
\hat{v}_{\mathbf{k},\zeta}(s_z)=\int d\mathbf{r}\,e^{-i\mathbf{k\cdot r}}
\chi^*_{\text{Te}}(\mathbf{r})\,\hat{\psi}_{v,\zeta}(\mathbf{r},s_z),
\end{equation}
\begin{equation}
\hat{c}_{\mathbf{k},\zeta}(s_z)=\int d\mathbf{r}\,e^{-i\mathbf{k\cdot r}}
\chi^*_{\text{Te}}(\mathbf{r})\,\hat{\psi}_{c,\zeta}(\mathbf{r},s_z),
\end{equation}
where we have resolved the $\zeta$ index in the field operators $\hat{\psi}_c$ and
$\hat{\psi}_v$.  As we are interested in spin currents arising from the collective
motion of excitons, it is sufficient to consider the interband operator only,  $\mathbf{\hat{J}}^{\text{inter}}_{\sigma_{\ell}}=\mathbf{\hat{J}}_{\sigma_{\ell}}^{cv}+\mathbf{\hat{J}}_{\sigma_{\ell}}^{vc}$. 
We compute the spin density by tracing out the spin degrees of freedom,
\begin{equation}
\hat{\varrho}_{\mathbf{p},\sigma_{\ell}}=\sum_{s_z,s_z'}
\left[\boldsymbol{\sigma}_{\ell}\right]_{s_z',s_z}
\hat{\varrho}_{\mathbf{p},\sigma_{\ell}}(s_z',s_z),
\end{equation}
with
\begin{eqnarray}
&& \hat{\varrho}_{\mathbf{p},\sigma_{\ell}}^{\text{intra}}(s_z',s_z)=
\sum_{\mathbf{k},\zeta,\zeta'}
\Big[\hat{c}^{\dagger}_{\mathbf{k},\zeta'}(s_z')\,
\hat{c}_{\mathbf{k+p},\zeta}(s_z) \nonumber\\ 
&& +\quad \hat{v}^{\dagger}_{\mathbf{k},\zeta'}(s_z')\,
\hat{v}_{\mathbf{k+p},\zeta}(s_z)
\Big],
\end{eqnarray}
and
\begin{eqnarray}
&& \hat{\varrho}_{\mathbf{p},\sigma_{\ell}}^{\text{inter}}(s_z',s_z)=
\sum_{\mathbf{k},\zeta,\zeta'}
\Big[\hat{c}^{\dagger}_{\mathbf{k},\zeta'}(s_z')\,
\hat{v}_{\mathbf{k+p},\zeta}(s_z) \nonumber\\ 
&& +\quad \hat{v}^{\dagger}_{\mathbf{k},\zeta'}(s_z')\,
\hat{c}_{\mathbf{k+p},\zeta}(s_z)
\Big].
\end{eqnarray}
Here we report the resulting form of $\mathbf{\hat{J}}^{\text{inter}}_{\sigma_{\ell}}$ only for spin polarization along $x$, as discussed in the main text. The operator, for large momentum of magnitude comparable to $\mathbf{w}$ (say $\mathbf{p=q + w}$ with $\left|\mathbf{q}\right|\ll 
\left|\mathbf{w}\right|$) and projection on Te sublattice, is:
\begin{eqnarray}
&&
\mathbf{(q+w)\cdot}\left[\mathbf{\hat{J}}^{\text{inter}}_{\sigma_{x}}(\mathbf{q+w})\right]_{\text{Te}} =
\sum_{\mathbf{k}}\left[\varepsilon_c(\mathbf{k+q+w})
- \varepsilon_v(\mathbf{k}) \right]\nonumber\\
&&\times\quad\bar{u}(\mathbf{k})\,\bar{v}(\mathbf{k+q+w})\left[ -\hat{v}^{\dagger}_{\mathbf{k},i}\hat{c}_{\mathbf{k+q+w},i}  
+ 
\hat{v}^{\dagger}_{\mathbf{k},-i}\hat{c}_{\mathbf{k+q+w},-i}
\right]\nonumber\\
&& -\quad \sum_{\mathbf{k}}\left[\varepsilon_c(\mathbf{k-q-w})
- \varepsilon_v(\mathbf{k}) \right]\bar{u}(\mathbf{k})\,\bar{v}(\mathbf{k-q-w})
\nonumber \\
&&\times\quad
\left[ -\hat{c}^{\dagger}_{\mathbf{k-q-w},i}\hat{v}_{\mathbf{k},i}  
+ 
\hat{c}^{\dagger}_{\mathbf{k-q-w},-i}\hat{v}_{\mathbf{k},-i}
\right]\quad+\nonumber\\
&& (n_{\mathbf{w}})_z\sum_{\mathbf{k},\zeta}\Delta^*_{\mathbf{w}}(\mathbf{q+k})
\Big[
\bar{v}^2(\mathbf{k+q+w})\,\hat{c}^{\dagger}_{\mathbf{k+q+w},\zeta}
\hat{c}_{\mathbf{k+q+w},\zeta}\nonumber \\
&& -\quad \bar{u}^2(\mathbf{k})\, \hat{v}^{\dagger}_{\mathbf{k},\zeta}
\hat{v}_{\mathbf{k},\zeta}\Big] \quad+ \quad
(n_{\mathbf{-w}})_z\sum_{\mathbf{k},\zeta}\Delta_{\mathbf{-w}}(\mathbf{-q+k})
\quad\times
\nonumber\\
&&\Big[\bar{u}^2(\mathbf{k})\,\hat{v}^{\dagger}_{\mathbf{k},\zeta}
\hat{v}_{\mathbf{k},\zeta}\,
-\, \bar{v}^2(\mathbf{k-q-w})\,\hat{c}^{\dagger}_{\mathbf{k-q-w},\zeta}
\hat{c}_{\mathbf{k-q-w},\zeta}\Big].
\label{eq:Jspin}
\end{eqnarray}
Recall that the squares of the quantities $\bar{u}$ and $\bar{v}$, defined in \eqref{eq:ubardef}, are the weights of the (opposite) spin polarizations on W and Te sublattices, respectively.
Whereas the first four rows correspond to the spin current operator as defined by
Halperin and Rice,\cite{Halperin1968} the last three rows arise
from the conservation of spin in the presence of the self-consistent gap function, $\Delta(\mathbf{k})$. These terms were missing in Ref.~\onlinecite{Halperin1968}.

\bibliographystyle{./biblio/myrevtex}
 
\bibliography{./biblio/ei,./biblio/biblio}

\end{document}